\documentclass[reprint,aps,prd,amsmath,amssymb,superscriptaddress,nofloatfix]{revtex4-2}

\usepackage{graphicx,bm,booktabs,microtype,mathtools}
\usepackage[hidelinks]{hyperref}
\usepackage{xcolor}
\usepackage{capt-of}
\usepackage{needspace}


\graphicspath{{figures/}}


\newcommand{\dd}{\mathrm d}
\newcommand{\ii}{\mathrm i}
\newcommand{\Res}{\operatorname*{Res}}

\newcommand{\RR}{\mathcal R}

\newcommand{\tPhi}{\widetilde\Phi}
\newcommand{\rvar}{\widehat\varphi}
\hypersetup{
  pdftitle={A Biorthogonal Pseudospectral Approach to Green's Function Reconstruction for Late-Time Tails},
  pdfauthor={Young-Hwan Hyun and Miok Park}
}

\begin{document}
\raggedbottom
\title{A Biorthogonal Pseudospectral Approach to Green’s Function Reconstruction for Late-Time Tails}
\author{Young-Hwan Hyun}
\email{younghwan.hyun@gmail.com}
\affiliation{Department of Physics, Chung-Ang University, Seoul 06974, Republic of Korea}
\author{Miok Park}
\email{miokpark76@gmail.com}
\affiliation{Department of Physics Education, Pusan National University, Busan 46241, Republic of Korea}
\date{December 31, 2026}

\begin{abstract}
We reconstruct the physically normalized continuum
branch-cut spectral measure of scalar Schwarzschild
perturbations from discrete Chebyshev pseudospectral
eigenpairs.
Previous studies have demonstrated that discrete pole
sums can reproduce Price-law tails for prescribed
initial data over resolved time intervals.
These time-domain results, however, do not establish
whether the eigenpairs themselves encode the underlying
two-point spectral measure.
We show that this spectral information can be recovered
even when the spatial factors of the original eigenpairs
do not accurately satisfy the continuous radial equation.
We identify the finite-resolution effects that obscure
this information, including endpoint leakage, collocation
aliasing, and departures from the physical boundary-solution
structure.
Two independent and complementary reconstructions are
developed: one directly regularizes the finite point-source
representation without requiring continuum boundary
solutions, while the other uses physical boundary solutions
to reconstruct both spatial factors of the branch-cut kernel.
Both extract the spectral weights from the original eigenpairs
without prescribing initial data or fitting a target exponent
or continuum spectral amplitude. Independent comparisons show sub-percent agreement
in complex density at selected fixed-radius frequencies.
Both methods agree on finite-radius radiation-normalized
timelike--null transitions, testing the original right
eigenfunctions. The boundary-informed approach
extends the low-frequency range and recovers both
Price-law powers and the time-domain branch-cut
Green function. These results establish a quantitative
connection between the discrete pseudospectral eigenpairs
and the physical continuum spectral measure, providing
a systematic basis for studying black-hole tails directly
through their underlying spectral structure rather than
solely through mode summation.
\end{abstract}

\maketitle

\section{Introduction}

The late-time decay of black-hole perturbations
is governed by the low-frequency branch-cut
contribution to the retarded Green function.
For asymptotically flat Schwarzschild spacetime,
this contribution produces the Price-law tail,
complementing the quasinormal-mode (QNM) response
~\cite{Price1972,Leaver1986,Ching1995}.
Analytical studies have established the
branch-cut structure, its low-frequency behavior,
and subleading corrections to the late-time
expansion~\cite{Casals2013,Casals2015}.
These results provide a basis for evaluating numerical
spectral methods: reproducing the decay exponent
is important, but recovering the physical
branch-cut contribution also requires its
correct complex spectral weights and spatial
dependence.

Spectral representations of black-hole tails
have been investigated through several approaches.
Ansorg and Macedo developed hyperboloidal spectral
decompositions incorporating QNMs
and the continuous branch-cut contribution
~\cite{Ansorg2016}. Besson and Jaramillo
subsequently demonstrated that Chebyshev--Keldysh
expansions based on modes and comodes can reproduce
Schwarzschild Price-law tails for prescribed
initial data~\cite{Besson2025}. Their construction
applies the Keldysh prescription to discrete
eigenvalues approximating the continuum branch
cut, extending beyond its usual theoretical
setting of isolated spectral modes.
Although the underlying resolvent is independent
of initial data, their numerical tests focus on
the resulting time-domain waveforms.
Whether the corresponding discrete residues
recover the physically normalized continuum
two-point spectral measure remains a separate
question.

This question involves three connected aspects
of the pseudospectral representation.
First, \emph{spectral information}: the discrete
pole frequencies and biorthogonal residues
contain information about the frequency
distribution and spectral weights of the
continuum branch cut.
Second, \emph{eigenfunction structure}: the
original eigenfunctions need not accurately
represent the continuous radial solutions,
even when they satisfy the finite-dimensional
eigenvalue equations. Endpoint leakage,
collocation aliasing, and departures from
the physical boundary-solution structure
can obscure this information. Moreover,
discrete poles associated with the branch
cut need not correspond to individual
continuum resonances~\cite{Batic2026}.
Third, \emph{physical reconstruction}:
identifying and correcting these numerical
effects can recover the continuum spectral
measure and its two-point spatial dependence.
The central objective is to extract this
information from the original eigenpairs,
without prescribing a continuum spectral
amplitude or selecting initial data.

In this work, we develop two independent
and complementary approaches to reconstructing
the physical branch-cut spectral measure
from the same pseudospectral eigenpairs.
The first directly regularizes the numerical
representation of the point source, recovering
physical spectral information without
requiring continuum boundary solutions.
The second, termed the left--right (LR)
reconstruction, uses the physical solution space
of the radial equation to reconstruct the
two-point spatial structure, while determining
the spectral weights from the original
biorthogonal eigenvectors. Both approaches
retain the original pole frequencies and
recover the spectral weights without fitting
an initial waveform, a prescribed Price-law
exponent, or a continuum spectral amplitude.

Our numerical analysis examines the recovery
of the continuum branch-cut spectral measure
at several complementary levels.
Both approaches are tested through fixed-radius
spectral slopes and independent complex-density
calculations. Comparisons at common frequencies
test the absolute amplitude and phase of the
spectral weights, beyond the expected power laws.
Resolution and reconstruction-parameter studies
examine the stability of effective slopes
and the extent of the resolved frequency bands.
The boundary-informed reconstruction extends
the accessible low-frequency range and enables
fixed-radius and null-infinity Price-law tests
across multiple multipoles. Finally, direct pole
sums are compared with continuum Green-function
integrals to examine the collective time-domain
contribution of the reconstructed spectral masses.

We also examine the timelike--null transition
as a test of radial information in the original
right eigenfunctions, comparing radiation-normalized
effective spectral slopes from both approaches at finite radii.
The distinct Price-law powers and intermediate
behavior at distant finite radii are established
features of black-hole perturbations
~\cite{Gundlach1994,Zenginoglu2008,
ZenginogluTiglio2009,Angelopoulos2018,Hintz2022}.
Our analysis concerns the branch-cut contribution
to the Green function rather than the complete
causal response, a distinction relevant to recent
studies~\cite{Arnaudo2026,Su2026,Rosato2026}.

More broadly, these results establish a new role
for pseudospectral methods beyond reproducing
late-time power laws through mode summation.
By distinguishing the physical spectral information
encoded in the eigenpairs from finite-resolution
errors in their spatial structure, we demonstrate
how the continuum spectral measure can be
reconstructed and quantitatively tested.
This provides a systematic framework for
investigating the branch-cut Green function,
its spectral structure, and the associated
late-time behavior directly through pseudospectral
eigenpairs, with potential applications to other
black-hole backgrounds and gravitational theories
~\cite{Hyun2024EsGB}.

The paper is organized as follows.
Section~\ref{sec:physical} introduces the physical
Green function and imaginary-axis poles, while
Sec.~\ref{sec:kernel} develops the discrete
spectral residue measure.
Sections~\ref{sec:smooth} and \ref{sec:filter}
develop the coefficient-space and
boundary-solution-based reconstructions, respectively.
Section~\ref{sec:numerics} describes the numerical
setup and validation and establishes the raw residual
and spectral-slope baseline. Section~\ref{sec:results}
presents the Smooth6 and LR results, testing the
reconstructed spectral densities and Price-law powers.
Section~\ref{sec:radiation} examines the timelike--null
transition, while Sec.~\ref{sec:green} presents
Green-function tests and cutoff dependence.
Section~\ref{sec:discussion} concludes the paper.

\section{Branch-cut Green function and the imaginary-axis poles}
\label{sec:physical}
\subsection{Field conventions and the continuum cut}

For the static metric
$\dd s^2=-A(r)\dd t^2+B(r)^{-1}\dd r^2+r^2\dd\Omega_2^2$,
set $F=\sqrt{AB}$ and $\dd x/\dd r=F^{-1}$. Separating a
massless scalar as
$\Psi=e^{-\ii\omega t}\rvar(r)Y_{\ell m}/r$ removes the first
radial derivative and gives
\begin{align}
 [\partial_x^2+\omega^2-V_{\rm eff}]\rvar&=0,\nonumber\\
 V_{\rm eff}(r)&=A(r)\frac{\ell(\ell+1)}{r^2}
                    +\frac{F(r)F'(r)}{r},
 \label{eq:scalar-radial-potential}
\end{align}
where $F'=\dd F/\dd r$. For Schwarzschild,
$V_{\rm eff}\to0$ at both ends, giving the leading waves
$e^{\pm\ii\omega x}$ at fixed nonzero real frequency.
The physical radial Laplace kernel is normalized in $\dd x'$:
\begin{equation}
 [\partial_x^2-s^2-V_{\rm eff}]\widehat G(s;x,x')
 =\delta(x-x'),\qquad s=-\ii\omega .
 \label{eq:physical}
\end{equation}
The retarded horizon-ingoing and infinity-outgoing families
$\rvar_-$ and $\rvar_+$ are fixed first for $\operatorname{Re}s>0$
and then continued in frequency. With
$x_<=\min(x,x')$, $x_>=\max(x,x')$, and
$\mathcal W_x(f,g)=f\partial_xg-(\partial_xf)g$,
\begin{equation}
 \widehat G(s;x,x')=
 \frac{\rvar_-(s,x_<)\rvar_+(s,x_>)}
 {\mathcal W_x(\rvar_-,\rvar_+)} .
 \label{eq:wronskian}
\end{equation}
The denominator enforces the unit derivative jump at $x=x'$;
no linear dependence is imposed there. At a regular cut frequency
the two boundary solutions are independent. Isolated zeros of their
Wronskian identify resonances, with the appropriate normalization
limits at exceptional frequencies.

For the lower-minus-upper discontinuity on the
negative real $s$ axis,
\begin{align}
 \rho_\ell(\sigma;x,x')
 &=\frac{\Delta\widehat G(-\sigma;x,x')}{2\pi\ii},
 \nonumber\\
 G_B(t;x,x')
 &=\int_0^\infty e^{-\sigma t}
 \rho_\ell(\sigma;x,x')\,\dd\sigma.
 \label{eq:cut}
\end{align}
The integral representation is understood in its
time domain of convergence, which includes the
late-time regime considered here.

If $\rho\sim C\sigma^p$, $p>-1$, with nonzero $C$ and a controlled
remainder, then $G_B\sim C\Gamma(p+1)t^{-p-1}$. The scalar
Schwarzschild references are $p=2\ell+2$ at fixed radii and
$p=\ell+1$ for the radiation field at fixed retarded time
$u=t-x$, with the source held fixed~\cite{Price1972,Ching1995,Casals2015}.
For compactly
supported initial velocity $I(x')$ and zero initial displacement,
the leading waveform coefficient is proportional to
$\int C(x,x')I(x')\,\dd x'$, provided the expansion can be
integrated over the data support. This coefficient can vanish, so
a kernel exponent need not describe every evolved waveform.

\paragraph{Field transformation.}
In ingoing Eddington--Finkelstein (EF) coordinates
$v=t+x$, the horizon-ingoing wave factor is absorbed
into the time dependence. With $z=1/r$, we write
\begin{equation}
 \Psi=e^{-\ii\omega v}\Phi(z)Y_{\ell m},\qquad
 \Phi=z e^{\ii\omega x}\rvar.
 \label{eq:ef-physical-amplitude}
\end{equation}
An outgoing wave $\rvar\sim e^{\ii\omega x}$
gives $\Phi\sim z e^{2\ii\omega x}$.
We extract its singular factor at infinity for Chebyshev
expansion. If
$A=1+A_1/r+O(r^{-2})$ and $B=1+B_1/r+O(r^{-2})$, then
$x=r-(A_1+B_1)\log r/2+O(1)$. For $A_1=B_1$, define
\begin{equation}
 \begin{gathered}
 \Phi=S(z,\omega)\tPhi,\qquad
 S(z,\omega)=e^{2\ii\omega/z}z^{2\ii A_1\omega},\\
 Q(\omega)\tPhi=0,\qquad
 Q(\omega)=\alpha+\omega\beta_1+\omega^2\beta_2 .
 \end{gathered}
 \label{eq:regularized}
\end{equation}
A reference scale is implicit in the logarithm and complex power.
For unequal $A_1,B_1$, the power in $S$ is
$\ii(A_1+B_1)\omega$. For Schwarzschild, $A_1=B_1=-2M$, and
\begin{align}
 \alpha&=z^3(2Mz-1)\partial_z^2+2Mz^3\partial_z+\ell(\ell+1)z,
 \nonumber\\
 \beta_1&=-2\ii z(8M^2z^2-1)\partial_z-2\ii,
 \nonumber\\
 \beta_2&=-16M^2z(2Mz+1).
 \label{eq:operators}
\end{align}
Set $2M=1$ henceforth. The inverse transformation is
\begin{equation}
 \begin{gathered}
 \Phi=z e^{\ii\omega x}\rvar,\qquad
 \rvar=D_\omega\tPhi,\\
 D_\omega=\frac{e^{\ii\omega h_0}}{z},\\
 x=z^{-1}-\log z+\log(1-z),\\
 h_0=z^{-1}-\log z-\log(1-z).
 \end{gathered}
 \label{eq:dressing}
\end{equation}
Infinity and the horizon are $z=0$ and $z=1$.
On $0<z<1$, this invertible rescaling preserves
both solution branches; it does not impose a physical
boundary condition. For the Green function, the
source-measure conversion in
Eq.~\eqref{eq:transformed-source} is required to preserve
the unit point-source normalization.

\paragraph{Endpoint regularity and physical boundary conditions.}

We examine which wave directions endpoint
regularity permits. Let $\epsilon=1-z$ and write
the physical horizon solutions as
$f_{\rm in/out}=e^{\mp\ii\omega x}\bar f_{\rm in/out}$.
The barred amplitudes have the horizon wave factors
removed. Away from exceptional frequencies, the local
factorizations are
\begin{align}
 \tPhi_{\infty,\mathrm{out}}
 &=z(1-z)^{2\ii\omega}a_{\mathrm{out}}(z,\omega),
 \nonumber\\
 \tPhi_{\infty,\mathrm{in}}
 &=z^{1+2\ii\omega}e^{-2\ii\omega/z}
   a_{\mathrm{in}}(z,\omega),
 \nonumber\\
 \tPhi_{H,\mathrm{in}}
 &=\frac{z}{S}\bar f_{\rm in}(\epsilon,\omega),
 \nonumber\\
 \tPhi_{H,\mathrm{out}}
 &=z\epsilon^{2\ii\omega}\bar f_{\rm out}(\epsilon,\omega).
 \label{eq:ef-local-branches}
\end{align}
The amplitudes satisfy
$a_{\mathrm{out/in}}\to1$ as $z\to0$ and
$\bar f_{\rm in/out}\to1$ as $\epsilon\to0$,
fixing the wave normalization at each endpoint.
The bar does not denote complex conjugation.
At nonresonant frequencies, $2\ii\omega\notin\mathbb Z$,
the horizon amplitudes are analytic in $\epsilon$.
Since $S$ is analytic and nonzero near $z=1$,
division by $S$ preserves horizon regularity.
The remaining wave factors show the frequency
dependence of endpoint regularity.

\smallskip
\noindent\emph{(i) Nonzero real frequency:
endpoint regularity selects the physical branches.}

For comparison, consider real scattering frequencies. At infinity, assume $a_{\mathrm{out}}\in C^1$
and $\partial_z a_{\mathrm{in}}=O(1)$ near $z=0$.
Both branches vanish there, but their derivatives satisfy
\begin{align}
 \partial_z\tPhi_{\infty,\mathrm{out}}&=O(1),~~~~
 |\partial_z\tPhi_{\infty,\mathrm{in}}|
 \sim\frac{2|\omega|}{z}\longrightarrow\infty.
\end{align}
Thus $C^1$ regularity, but not continuity,
excludes the incoming branch.

At the horizon, the ingoing field approaches
$e^{-2\ii\omega}$, whereas the outgoing field
contains $\epsilon^{2\ii\omega}$.
For real $\omega\ne0$, this factor has unit
magnitude but no limit as $\epsilon\to0$.
Continuity therefore excludes the outgoing branch.

\smallskip
\noindent\emph{(ii) Damped complex frequency: limits of endpoint regularity.}

Let $\omega=\omega_R-\ii\sigma$, with $\sigma>0$.

\begin{figure*}[tp]
\centering
\includegraphics[width=0.96\textwidth]{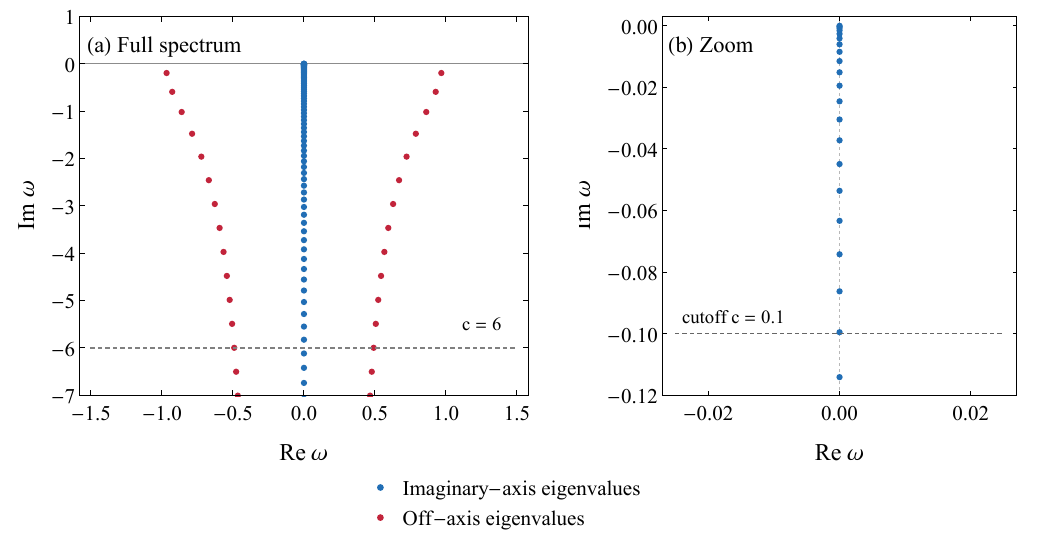}
\caption{Pseudospectral eigenvalues in the complex
$\omega$-plane for $\ell=2$ and $N=300$.
Panel (a) shows the full spectrum and panel (b) enlarges
the low-frequency band. Blue and red markers denote
imaginary-axis and off-axis eigenvalues, respectively.
The solid horizontal line in (a) marks
$\operatorname{Im}\omega=0$; dashed horizontal lines
mark the cutoffs $c=6$ in (a) and $c=0.1$ in (b).
At finite $N$, these poles provide a discrete
representation rather than a genuine branch cut.}
\label{fig:omega-plane}
\end{figure*}

\begin{figure*}[tp]
\centering
\includegraphics[width=0.96\textwidth]{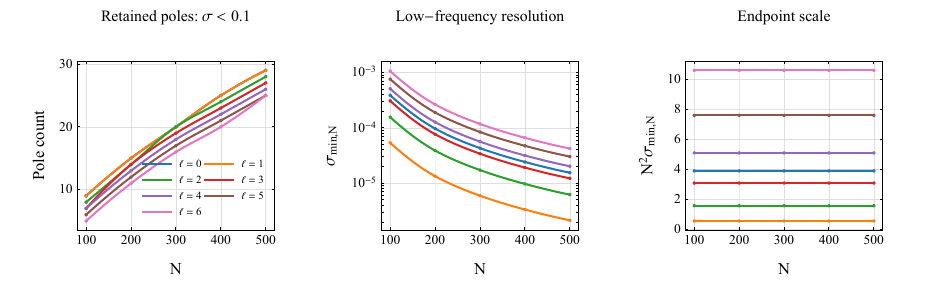}
\caption{Imaginary-axis pole geometry for all 35 pairs $\ell=0,\ldots,6$ and $N=100,200,300,400,500$, computed from the original eigenpair files. Counts refer to the stated fixed band. The first decay rate moves with $N$; its scaled value $N^2\sigma_{\min,N}$ tests the endpoint-layer explanation. Neither pole counts nor fixed-rank scaling establish convergence of the weighted cut measure.}
\label{fig:poles}
\end{figure*}

\emph{At infinity}, the incoming field becomes
\begin{equation}
 \tPhi_{\infty,\mathrm{in}}
 =z^{1+2\sigma}e^{-2\sigma/z}
  e^{2\ii\omega_R(\log z-1/z)}
  a_{\mathrm{in}}.
\end{equation}
The exponential decay suppresses every inverse power
arising from differentiation. If the derivatives of
$a_{\mathrm{in}}$ grow at most algebraically, the
incoming field is flat:
$\partial_z^n\tPhi_{\infty,\mathrm{in}}(0)=0$
for all $n\geq0$.
Thus even $C^\infty$ regularity cannot exclude an
incoming contribution to the outgoing field.

\emph{At the horizon}, the outgoing factor becomes
$\epsilon^{2\sigma}e^{2\ii\omega_R\log\epsilon}$.
Its magnitude vanishes, so continuity no longer
excludes it, but each derivative lowers the real
power of $\epsilon$ by one. At nonresonant frequencies,
\begin{equation}
 \tPhi_{H,\mathrm{out}}\in C^{k-1}\setminus C^k,
 \qquad k=\lceil2\sigma\rceil.
\end{equation}
The $k$th derivative diverges for noninteger
$2\sigma$, or oscillates without a limit when
$2\sigma=k$ and $\omega_R\ne0$.
Sufficient differentiability therefore excludes
the outgoing horizon branch.
Resonant frequencies, $2\ii\omega\in\mathbb Z$,
require separate Frobenius and normalization limits.

\smallskip

\smallskip
\noindent\emph{(iii) Coefficient decay and QNM identification.}

A flat incoming contribution leaves all derivatives at
infinity unchanged but modifies the interior field and
its Chebyshev coefficients. Thus, fields that are both
$C^\infty$ at infinity can have different coefficient
decay rates. At finite resolution, collocation enforces
the equation at the grid points while allowing a
continuous residual between them. Faster coefficient
decay helps reduce the associated truncation defect.

Hyperboloidal calculations provide examples of physical
QNM fields with faster coefficient decay than non-QNM
fields~\cite{MacedoZenginoglu2025}. This difference favors more accurate finite-resolution
representations and motivates checking QNM candidates
for stability under increasing resolution and precision.
Field-redefinition methods, as adopted in
Eq.~\eqref{eq:regularized}, have produced convergent QNM
frequencies~\cite{Jansen:2017oag,Hyun2024EsGB}.
Such stability provides a practical diagnostic for QNM
identification, although endpoint smoothness alone does
not enforce the physical outgoing condition.

\smallskip
\noindent\emph{(iv) On the branch cut: boundary conditions
and reconstruction.}

Set $\omega=-\ii\sigma$ with $\sigma>0$.
In the regularized EF representation, the horizon
branches behave as
\begin{align}
 \tPhi_{H,\mathrm{in}}&\longrightarrow e^{-2\sigma},\nonumber\\
 \tPhi_{H,\mathrm{out}}&\sim\epsilon^{2\sigma},
 \qquad \epsilon=1-z\to0.
\end{align}
Away from resonant values $2\sigma\in\mathbb N$,
the outgoing branch has divergent higher derivatives.
For an exact homogeneous solution, sufficient regularity
therefore selects the horizon-ingoing branch.

At infinity,
\begin{align}
 \tPhi_{\infty,\mathrm{out}}&\sim z,\nonumber\\
 \tPhi_{\infty,\mathrm{in}}
 &\sim z^{1+2\sigma}e^{-2\sigma/z},
 \qquad z\to0.
\end{align}
Under the stated amplitude assumptions, the incoming
branch is flat, so endpoint regularity cannot exclude
it even in the exact continuum problem.

In Eq.~\eqref{eq:wronskian}, the horizon-ingoing solution
$f_{\rm in}$ is denoted by $\rvar_-$. Continuing the
retarded infinity-outgoing family $\rvar_+$ to either
side of the cut fixes the Wronskian-normalized lateral
kernels, with no independent incoming addition.
Their jump defines the cut density, proportional to
$f_{\rm in}(x)f_{\rm in}(x')$ (See Sec.~\ref{sec:filter}).

Chebyshev discretization seeks a global field regular
at both endpoints.
For QNMs, $f_{\rm in}\propto\rvar_+$ is required
to satisfy both physical boundary conditions.
Flat incoming content remains regular at infinity,
so regularity alone cannot isolate these resonances;
coefficient decay and refinement help identify them,
although finite-$N$ errors also affect their frequencies
and eigenfunctions.
For the cut, however, this allowance is advantageous.
At a generic cut frequency, $f_{\rm in}$ contains
both growing and decaying components at infinity.
The decaying component is flat after regularization,
so endpoint regularity admits the complete
$f_{\rm in}$ solution required by the cut density,
rather than excluding part of its physical structure.
At finite $N$, however, off-grid residuals and
additional components in interior homogeneous fits
can still distort this structure.
We therefore reconstruct the collective pole contribution.

Section~\ref{sec:smooth} regularizes the finite delta
representation in coefficient space while retaining
the right field; Sec.~\ref{sec:filter} reconstructs both
factors along $f_{\rm in}$ using numerically computed
solutions of the continuous radial equation.
Both retain the original pole frequencies and extract
spectral weights from biorthogonal eigenvectors with
unit point-source normalization.

\subsection{Imaginary-axis poles and spectral resolution}

At small $\sigma$, the factor $e^{-2\sigma/z}$
varies rapidly near infinity over a characteristic
scale $z\sim\sigma$.
The closest Chebyshev--Gauss node is located at
\begin{equation}
 z_{\min}=\sin^2\left(\frac{\pi}{4N}\right)
 \sim\frac{\pi^2}{16N^2}.
\end{equation}
Comparing these scales shows that $N^2\sigma$ controls
whether the grid resolves this endpoint region.

Figure~\ref{fig:omega-plane} shows the pseudospectral
eigenvalues for $\ell=2$ and $N=300$.
In addition to the off-axis QNM frequencies,
discrete poles appear along the negative imaginary
axis, where the continuum Green function has a branch cut.
Figure~\ref{fig:poles} shows that increasing $N$
introduces additional near-axis poles and decreases
the smallest decay rate.

At finite $N$, the discrete matrix resolvent is a
rational function with finitely many poles and no genuine
branch cut. The resolution dependence of these poles
suggests a collective approximation to the continuum
branch cut rather than convergence to individual
physical resonances. Establishing this connection,
however, requires examining the convergence of their
weighted residues, rather than the pole locations alone.

\section{Chebyshev residues and the discrete cut measure}
\label{sec:kernel}

We rewrite the regularized radial eigenvalue problem
in companion form:
\begin{equation}
 \begin{gathered}
 \mathcal L\mathbf y=\omega\mathbf y,
 \qquad
 \mathcal L=
 \widetilde\beta^{-1}\widetilde\alpha,\\
 \mathbf y=
 \begin{pmatrix}
 \tPhi\\
 \omega\tPhi
 \end{pmatrix},\\
 \widetilde\alpha=
 \begin{pmatrix}
 \alpha&\beta_1\\
 0&I
 \end{pmatrix},
 \qquad
 \widetilde\beta=
 \begin{pmatrix}
 0&-\beta_2\\
 I&0
 \end{pmatrix}.
 \end{gathered}
 \label{eq:companion}
\end{equation}

For the $N$ Chebyshev--Gauss points
\begin{equation}
 z_i=
 \frac{1+\cos[(i+1/2)\pi/N]}{2},
 \qquad i=0,\ldots,N-1,
\end{equation}
collocation of the differential operators
$\alpha$, $\beta_1$, and $\beta_2$ yields the
$N\times N$ matrices
$\alpha_N$, $\beta_{1,N}$, and $\beta_{2,N}$.
These matrices define the quadratic matrix polynomial
\begin{equation}
 Q_N(\omega)
 =\alpha_N+\omega\beta_{1,N}
 +\omega^2\beta_{2,N},
 \label{eq:discrete-polynomial}
\end{equation}
which maps Chebyshev coefficients to residual
values at the collocation points.

The corresponding $2N\times2N$ companion matrix is
\begin{equation}
 \begin{aligned}
 \mathcal L_N
 &=\widetilde\beta_N^{-1}\widetilde\alpha_N\\
 &=
 \begin{pmatrix}
 0&I\\
 -\beta_{2,N}^{-1}\alpha_N&
 -\beta_{2,N}^{-1}\beta_{1,N}
 \end{pmatrix},
 \end{aligned}
 \label{eq:discrete-companion}
\end{equation}
where $\widetilde\alpha_N$ and
$\widetilde\beta_N$ are obtained from
Eq.~\eqref{eq:companion} by replacing the
differential operators with their discrete matrices.

\paragraph{Right eigenvectors.}

The regularized radial eigenfunction is expanded as
\begin{equation}
 \tPhi_{p,N}(z)
 =\sum_{j=0}^{N-1}C_{jp}T_j(2z-1),
 \label{eq:cheb-expansion}
\end{equation}
where
$\mathbf C_p=(C_{0p},\ldots,C_{N-1,p})^T$
is the $N$-component column vector of Chebyshev
coefficients.

The corresponding right eigenvector satisfies
\begin{equation}
 \mathcal L_N\mathbf v_p
 =\omega_p\mathbf v_p,
 \qquad
 \mathbf v_p=
 \begin{pmatrix}
 \mathbf C_p\\
 \omega_p\mathbf C_p
 \end{pmatrix}.
 \label{eq:cheb}
\end{equation}
Using
$\mathcal L_N
=\widetilde\beta_N^{-1}\widetilde\alpha_N$,
we obtain the generalized right eigenvalue equation,
\begin{equation}
 \widetilde\alpha_N\mathbf v_p
 =\omega_p\widetilde\beta_N\mathbf v_p.
 \label{eq:right-generalized}
\end{equation}
Its first block is equivalent to
$Q_N(\omega_p)\mathbf C_p=0$.

\paragraph{Left eigenvectors.}

For a simple eigenvalue $\omega_p$, we define
the corresponding left eigenvector by
\begin{equation}
 \mathbf d_p^\dagger\mathcal L_N
 =\omega_p\mathbf d_p^\dagger,
 \qquad
 \mathbf d_p^\dagger\mathbf v_p=1.
 \label{eq:left-normalization}
\end{equation}
Here $\mathbf d_p^\dagger$ is a
$1\times2N$ row vector, biorthogonally
normalized to the right eigenvector.

The corresponding generalized left eigenvector satisfies
\begin{equation}
 \mathbf u_p^\dagger
 =\mathbf d_p^\dagger\widetilde\beta_N^{-1},
 \qquad
 \mathbf u_p^\dagger\widetilde\alpha_N
 =\omega_p\mathbf u_p^\dagger\widetilde\beta_N.
 \label{eq:left-generalized}
\end{equation}

We denote the last $N$ components of
$\mathbf d_p^\dagger$ by
\begin{equation}
 \mathbf U_p^\dagger
 =(\mathbf d_p^\dagger)_{\mathrm{last}\,N},
 \label{eq:left-dual}
\end{equation}
where $\mathbf U_p^\dagger$ is a
$1\times N$ row vector.

\paragraph{Matrix residues.}

The matrix Green function is $Q_N(\omega)^{-1}$.
Its relation to the companion resolvent follows directly
from the block identity
\begin{equation}
 (\mathcal L_N-\omega I)
 \begin{pmatrix}
 Q_N(\omega)^{-1}\beta_{2,N}\\
 \omega Q_N(\omega)^{-1}\beta_{2,N}
 \end{pmatrix}
 =\begin{pmatrix}0\\-I\end{pmatrix}.
\end{equation}
Taking the upper block after multiplication by the
companion resolvent gives
\begin{equation}
 \left[(\mathcal L_N-\omega I)^{-1}\right]_{12}
 =-Q_N(\omega)^{-1}\beta_{2,N}.
 \label{eq:resolvent-block}
\end{equation}
At a simple eigenvalue, the normalization in
Eq.~\eqref{eq:left-normalization} gives
\begin{align}
 \Res_{\omega=\omega_p}(\mathcal L_N-\omega I)^{-1}
 &=-\mathbf v_p\mathbf d_p^\dagger,\nonumber\\
 \Res_{\omega=\omega_p}
 \left[(\mathcal L_N-\omega I)^{-1}\right]_{12}
 &=-\mathbf C_p\mathbf U_p^\dagger.
\end{align}
Hence
\begin{equation}
 \Res_{\omega=\omega_p}Q_N(\omega)^{-1}
 =\mathbf C_p\mathbf U_p^\dagger\beta_{2,N}^{-1}.
 \label{eq:scalarresidue}
\end{equation}
This rank-one matrix residue is determined by the original
eigenpairs. The normalized left row is used directly,
without another complex conjugation. We next convert this
matrix expression into a physical two-point kernel.

\paragraph{Unit point-source normalization.}

In the frequency variable $\omega$, the physical kernel obeys
\begin{align}
 G_\omega(x,x')&=\widehat G(-\ii\omega;x,x'),\nonumber\\
 [\partial_x^2+\omega^2-V_{\rm eff}]G_\omega(x,x')
 &=\delta(x-x').
\end{align}

For comparison, define the Green function of the regularized
operator by
\begin{equation}
 Q_z(\omega)G_Q(\omega;z,z')=\delta(z-z'),
 \label{eq:regularized-green}
\end{equation}
with the boundary prescription inherited from the physical
retarded problem. The kernels $G_\omega$ and $G_Q$ act with
the measures $\dd x'$ and $\dd z'$, respectively.
The field transformation in Eq.~\eqref{eq:dressing} gives
\begin{equation}
 \begin{aligned}
 &[\partial_x^2+\omega^2-V_{\rm eff}](D_\omega\tPhi)\\
 &\qquad=-(1-z)e^{\ii\omega h_0(z)}Q(\omega)\tPhi.
 \end{aligned}
 \label{eq:operator-conjugation}
\end{equation}
Since $\delta(x-x')=z'^2(1-z')\delta(z-z')$, the
regularized response to the unit physical delta satisfies
\begin{equation}
 Q(\omega)\tPhi(z)
 =-z'^2e^{-\ii\omega h_0(z')}\delta(z-z').
 \label{eq:transformed-source}
\end{equation}
Thus $\tPhi(z)=-z'^2e^{-\ii\omega h_0(z')}G_Q(\omega;z,z')$,
and restoring the physical field gives
\begin{equation}
 \begin{aligned}
 G_\omega(x(z),x(z'))
 &=-D_\omega(z)z'^2e^{-\ii\omega h_0(z')}\\
 &\qquad\times G_Q(\omega;z,z').
 \end{aligned}
 \label{eq:green-transformation}
\end{equation}
The factor at $z$ restores the observed field; the factor
at $z'$ converts the unit-delta normalization.

\paragraph{Chebyshev representation of the point source.}

The collocation matrices map coefficients to nodal residuals.
In particular,
\begin{equation}
 \begin{gathered}
 \beta_{2,N}=\operatorname{diag}[\beta_2(z_i)]V_N,\\
 \beta_2(z)=-4z(1+z),\qquad
 (V_N)_{ij}=T_j(2z_i-1).
 \end{gathered}
\end{equation}
Therefore $\beta_{2,N}^{-1}$ first divides nodal data by
$\beta_2(z_i)$ and then converts them to Chebyshev
coefficients. To extend this representation to a delta
at any interior point, we project the right-hand side
\emph{after division by $\beta_2$}, and then multiply by
$\beta_{2,N}$ to return to nodal residual coordinates.
This specifies the finite projection used below.

Define the weighted evaluation vector
\begin{equation}
 \mathbf t_N(z)=
 \begin{pmatrix}
 \kappa_0T_0(2z-1)\\
 \vdots\\
 \kappa_{N-1}T_{N-1}(2z-1)
 \end{pmatrix},\qquad
 \kappa_j=2-\delta_{j0},
 \label{eq:cheb-evaluation}
\end{equation}
and let $\boldsymbol\tau_N(z)$ have components $T_j(2z-1)$.
The Chebyshev weight and reproducing kernel are
\begin{equation}
 \begin{aligned}
 w_C(z)&=\frac{1}{\pi\sqrt{z(1-z)}},\\
 K_N(z,z')&=\boldsymbol\tau_N(z)^T\mathbf t_N(z')\\
 &=\sum_{j=0}^{N-1}\kappa_jT_j(2z-1)T_j(2z'-1).
 \end{aligned}
 \label{eq:sourcekernel}
\end{equation}
Chebyshev orthogonality gives, for any polynomial $f$
of degree less than $N$~\cite{DLMFChebyshev},
\begin{equation}
 \int_0^1 K_N(z,z')f(z)w_C(z)\,\dd z=f(z').
\end{equation}
This identity explains how the finite kernel represents
point evaluation. It does not make $K_N$ a physical
Green function or an exact delta at finite $N$.

For $0<z'<1$, the first $N$ coefficients of
$\delta(z-z')/\beta_2(z)$ follow by integration:
\begin{equation}
 \int_0^1\mathbf t_N(\zeta)
 \frac{\delta(\zeta-z')}{\beta_2(\zeta)}
 w_C(\zeta)\,\dd\zeta
 =\frac{w_C(z')}{\beta_2(z')}\mathbf t_N(z').
 \label{eq:normalized-source-coefficients}
\end{equation}
Multiplying by $\beta_{2,N}$, applying $Q_N^{-1}$,
and evaluating the resulting polynomial gives
\begin{equation}
 \begin{aligned}
 G_{Q,N}(\omega;z,z')
 &=\frac{w_C(z')}{\beta_2(z')}\,
   \boldsymbol\tau_N(z)^T\\
 &\qquad\times Q_N(\omega)^{-1}\beta_{2,N}\mathbf t_N(z').
 \end{aligned}
 \label{eq:discrete-regularized-green}
\end{equation}
The operator is still collocated. The integral in
Eq.~\eqref{eq:normalized-source-coefficients} defines its
continuous delta projection; a Dirac distribution is not
sampled as ordinary nodal data. For a general smooth
right-hand side, coefficient projection and nodal
interpolation need not agree at finite $N$.

Including the physical conversion in
Eq.~\eqref{eq:transformed-source}, define the
\emph{point-source normalization factor}
\begin{equation}
 \begin{aligned}
 b_\omega(z')
 &:=-\frac{z'^2e^{-\ii\omega h_0(z')}w_C(z')}{\beta_2(z')}\\
 &=\frac{e^{-\ii\omega h_0(z')}\sqrt{z'}}
 {4\pi(1+z')\sqrt{1-z'}}.
 \end{aligned}
 \label{eq:source-normalization}
\end{equation}
It contains the field and measure conversion together
with the chosen Chebyshev projection. It is fixed by these
conventions and contains no prescribed source function.
The corresponding projected nodal right-hand side is
\begin{equation}
 \boldsymbol\delta^{\rm reg}_{N,\omega}(z')
 :=b_\omega(z')\beta_{2,N}\mathbf t_N(z').
 \label{eq:discrete-source}
\end{equation}
Here ``reg'' denotes the representation in the regularized
equation: the original delta is unit-normalized in $x$,
while its transformed target is the right-hand side of
Eq.~\eqref{eq:transformed-source}. Its continuous finite
representative is
\begin{equation}
 \delta^{\rm reg}_{N,\omega}(z;z')
 :=b_\omega(z')\beta_2(z)K_N(z,z').
 \label{eq:finite-delta-kernel}
\end{equation}
Evaluating this function at $z_i$ gives the components of
$\boldsymbol\delta^{\rm reg}_{N,\omega}(z')$.

\paragraph{Physical kernel and its two residue factors.}

Solving the discrete equation for this unit-delta
representation and restoring the physical field yields
\begin{equation}
 \begin{aligned}
 G_{\omega,N}(x(z),x(z'))
 &=D_\omega(z)\boldsymbol\tau_N(z)^T
   Q_N(\omega)^{-1}\boldsymbol\delta^{\rm reg}_{N,\omega}(z')\\
 &=D_\omega(z)b_\omega(z')\boldsymbol\tau_N(z)^T\\
 &\qquad\times Q_N(\omega)^{-1}\beta_{2,N}\mathbf t_N(z').
 \end{aligned}
 \label{eq:finite-physical-green}
\end{equation}
At fixed interior $z,z'$, the factors outside $Q_N^{-1}$
are analytic in $\omega$. Substituting the matrix residue
from Eq.~\eqref{eq:scalarresidue} therefore gives
\begin{equation}
 \begin{aligned}
 \Res_{\omega=\omega_p}G_{\omega,N}(x,x')
 &=D_{\omega_p}(z)\boldsymbol\tau_N(z)^T\mathbf C_p\\
 &\quad\times b_{\omega_p}(z')\mathbf U_p^\dagger\mathbf t_N(z')\\
 &=\rvar_{p,N}(x)\Lambda_{p,N}(x').
 \end{aligned}
 \label{eq:physical-frequency-residue}
\end{equation}
The matrix factors $\beta_{2,N}^{-1}$ and $\beta_{2,N}$
cancel in this substitution. The first remaining factor
is the physical right field from Eq.~\eqref{eq:dressing};
the second defines the continuous left factor directly:
\begin{align}
 \Lambda_{p,N}(x(z'))
 &:=b_{\omega_p}(z')\mathbf U_p^\dagger\mathbf t_N(z')
 \nonumber\\
 &=b_{\omega_p}(z')\sum_{j=0}^{N-1}
 \kappa_j(\mathbf U_p^\dagger)_jT_j(2z'-1).
 \label{eq:left}
\end{align}
Thus $\Lambda_{p,N}$ describes the source-coordinate
dependence of the two-point residue. The coordinate $x'$
labels the location of the unit impulse; no initial data
are specified. Initial data enter only when the
kernel is subsequently integrated over that coordinate.
Equations~\eqref{eq:finite-physical-green}--\eqref{eq:left}
are exact for the stated finite delta projection.
Convergence to the physical continuum kernel remains
a separate requirement.

In the Laplace variable $s=-\ii\omega$, let
$\widehat G_N(s;x,x')=G_{\omega,N}(x,x')|_{\omega=\ii s}$.
Since $\omega-\omega_p=\ii(s+\ii\omega_p)$,
\begin{equation}
 \begin{aligned}
 \RR_{p,N}(x,x')
 &:=\Res_{s=-\ii\omega_p}\widehat G_N(s;x,x')\\
 &=-\ii\,\rvar_{p,N}(x)\Lambda_{p,N}(x').
 \end{aligned}
 \label{eq:mass}
\end{equation}
The factor $-\ii$ comes solely from the change of spectral
variable. Each residue is a scalar function of both spatial
coordinates, determined before any initial data are chosen.

\paragraph{Continuous equation for the left factor.}

The continuum radial Green function is reciprocal,
$G_\omega(x,x')=G_\omega(x',x)$, and satisfies the radial
equation in either argument. Its residue at an isolated
simple pole obeys the corresponding homogeneous equation.
The cut jump also obeys the homogeneous equation in both
arguments: subtraction cancels the identical unit deltas
in the two Green functions.

The discrete left eigenvalue equation does not guarantee
that $\Lambda_{p,N}$ has this continuous property. We
therefore evaluate the independent residual
\begin{equation}
 \mathcal E_{p,N}(x')
 =\left[\frac{\dd^2}{\dd x'^2}
       +\omega_p^2-V_{\rm eff}(x')\right]\Lambda_{p,N}(x').
 \label{eq:left-continuous}
\end{equation}
This tests the continuous reconstruction without identifying
the finite cut-associated poles with isolated resonances of
the continuum Green function.

\paragraph{Discrete cut measure.}

We treat the retained near-imaginary-axis poles
as $\omega_{k,N}=-\ii\sigma_{k,N}$, ordered
by increasing $\sigma_{k,N}$, and denote
their index set in the band $0<\sigma_{k,N}<c$
by $\mathcal P_N(c)$.
Their Laplace- and time-domain contributions are
\begin{equation}
 \begin{aligned}
 \widehat G_{\mathrm P,N}(s;x,x')
 &=
 \sum_{k\in\mathcal P_N(c)}
 \frac{\RR_{k,N}(x,x')}{s+\sigma_{k,N}},\\
 G_{\mathrm P,N}(t;x,x')
 &=
 \sum_{k\in\mathcal P_N(c)}
 e^{-\sigma_{k,N}t}\RR_{k,N}(x,x'),
 \qquad t>0.
 \end{aligned}
 \label{eq:GB}
\end{equation}
The first expression retains the principal
parts of the selected poles; the second is
its inverse Laplace transform.
We suppress the spatial arguments below.

With the lower-minus-upper convention of
Eq.~\eqref{eq:cut}, the Sokhotski--Plemelj
formula identifies the distributional jump
with the discrete residue measure:
\begin{equation}
 \begin{aligned}
 \dd\mu_N(\sigma)
 &=
 \frac{\Delta\widehat G_{\mathrm P,N}(-\sigma)}
 {2\pi\ii}\,\dd\sigma\\
 &=
 \sum_{k\in\mathcal P_N(c)}
 \RR_{k,N}\delta(\sigma-\sigma_{k,N})
 \,\dd\sigma,\\
 G_{\mathrm P,N}(t)
 &=
 \int_0^c e^{-\sigma t}\dd\mu_N(\sigma).
 \end{aligned}
 \label{eq:bridge}
\end{equation}
At finite $N$, this jump is supported at
the isolated poles of the rational function
$\widehat G_{\mathrm P,N}$.

The connection to the continuum cut requires
\begin{equation}
 \dd\mu_N(\sigma)
 \rightharpoonup
 \rho_\ell(\sigma)\,\dd\sigma
 \qquad\text{on }[0,c],
 \label{eq:cut-convergence}
\end{equation}
where $\rho_\ell=\Delta\widehat G/(2\pi\ii)$
is the physical cut density defined in
Eq.~\eqref{eq:cut}.
In terms of the residues, this weak convergence
means
\begin{equation}
 \lim_{N\to\infty}
 \sum_{k\in\mathcal P_N(c)}
 \RR_{k,N}f(\sigma_{k,N})
 =
 \int_0^c f(\sigma)\rho_\ell(\sigma)\,\dd\sigma
 \label{eq:residue-density}
\end{equation}
for every continuous test function $f$ on
$[0,c]$.

Each residue is therefore a discrete spectral
mass. To estimate the corresponding density,
we define
\begin{equation}
 \rho_{\ell,N}^{\mathrm{est}}(\sigma_{k,N})
 =
 \frac{\RR_{k,N}}{\Delta_{k,N}},
 \label{eq:discrete-density}
\end{equation}
where $\Delta_{k,N}$ is the assigned local
quadrature-cell width. For brevity, we also write $\rho_{\ell,N}$ or $\rho_N$
for the discrete density estimate and $\rho_{\rm cont}$
for the corresponding continuum density.
Interpreting this estimate as an approximation
to $\rho_\ell$ requires local quadrature
convergence beyond
Eq.~\eqref{eq:cut-convergence}.

Under the weak-convergence assumption in
Eq.~\eqref{eq:cut-convergence}, choosing
$f(\sigma)=e^{-\sigma t}$ in
Eq.~\eqref{eq:residue-density} gives, for every
fixed $t>0$,
\begin{equation}
 \lim_{N\to\infty}G_{\mathrm P,N}(t)
 =
 \int_0^c e^{-\sigma t}
 \rho_\ell(\sigma)\,\dd\sigma.
 \label{eq:cut-limit}
\end{equation}
Thus, the pole sum converges to the continuum
branch-cut contribution over the retained
frequency band.

At fixed observation and source radii, the
frequency-domain signature of the timelike
Price law is
\begin{equation}
 \rho_\ell(\sigma)
 \sim A_\ell\sigma^{2\ell+2},
 \qquad \sigma\to0^+,
 \qquad A_\ell\ne0.
 \label{eq:cut-power}
\end{equation}
The numerical analysis tests this density
exponent using
Eq.~\eqref{eq:discrete-density}.
Provided the remaining cut contribution is
subleading at late times, the same
low-frequency behavior yields
\begin{equation}
 G_B(t)\sim
 A_\ell\Gamma(2\ell+3)t^{-(2\ell+3)},
 \qquad t\to\infty.
 \label{eq:price-from-measure}
\end{equation}
Recovering this asymptotic law from the
numerical poles requires convergence of
the complex residue measure, with its
phase information retained and sufficient
control near $\sigma=0$.

\section{Spectral reconstruction by coefficient-space regularization}
\label{sec:smooth}

The kernel formula in Sec.~\ref{sec:kernel} gives exact
spectral masses for the specified finite projection of
the unit point source. Their convergence to the physical
cut density also depends on the continuous reconstruction
of this projection. A finite Chebyshev representation of
the delta has oscillations away from its location, which
can affect the reconstructed left factor.
Our first reconstruction therefore acts directly on the finite
delta coefficients, retaining the original pole frequencies and
right eigenfunctions. It needs only the stored biorthogonal
eigenpairs, the point-source normalization, and a diagonal
filter; no independently computed continuum boundary solutions
or connection coefficients are required to construct the residues.
This route tests whether regularizing the numerical representation
itself suffices to recover the physical cut weights. Below we
identify the finite-resolution effects that motivate the filter
and examine the resulting improvement.

\subsection{Gauss aliasing and endpoint leakage}

Two finite-resolution effects should be distinguished.
First, collocation enforces the differential equation only
at the collocation points.

Consider a finite Chebyshev expansion
\begin{equation}
 f_N(z)=\sum_{j=0}^{N-1}C_jT_j(2z-1).
\end{equation}
For notational simplicity, we write $T_j$ for $T_j(2z-1)$
in the following derivation.
Applying the differential operator in Eq.~\eqref{eq:operators}
to a monomial $z^j$ gives
\begin{equation}
 Q(\omega)z^j
 =(j-2\ii\omega)^2z^{j+2}
 +\text{lower-degree terms}.
\end{equation}
Thus, $Q(\omega)$ increases the polynomial degree by at
most two. Since the leading coefficient of $T_j$ is
$2^{2j-1}$ for $j\geq1$, we obtain
\begin{equation}
 Q(\omega)T_j
 =\frac{(j-2\ii\omega)^2}{16}T_{j+2}
 +\text{lower-degree terms}.
\end{equation}
Although $f_N$ contains only degrees up to $N-1$,
its continuous residual therefore takes the form
\begin{equation}
 g_N(z):=Q(\omega)f_N(z)
 =\sum_{j=0}^{N-1}a_jT_j
  +a_NT_N+a_{N+1}T_{N+1}.
\end{equation}

Let $\mathcal I_Ng_N$ be the polynomial of degree at
most $N-1$ that interpolates $g_N$ at the $N$
Chebyshev--Gauss points $z_i$.
Since these points are the roots of $T_N(2z-1)$,
\begin{equation}
 T_N(2z_i-1)=0,\qquad
 T_{N+1}(2z_i-1)=-T_{N-1}(2z_i-1).
\end{equation}
The second identity follows from the Chebyshev
recurrence relation~\cite{DLMFChebyshev}.
Consequently, the interpolated residual is
\begin{equation}
 \mathcal I_Ng_N
 =\sum_{j=0}^{N-1}a_jT_j-a_{N+1}T_{N-1}.
\end{equation}
The degree-$N$ term is invisible at the collocation
points, while the degree-$(N+1)$ term is represented
as a degree-$(N-1)$ term. This is the Gauss aliasing
effect.

Subtracting the interpolated residual from the
continuous residual gives
\begin{align}
 g_N-\mathcal I_Ng_N
 &=a_NT_N+a_{N+1}(T_{N+1}+T_{N-1})
 \nonumber\\
 &=\bigl[a_N+2(2z-1)a_{N+1}\bigr]T_N,
 \label{eq:smooth-gauss-defect}
\end{align}
where the last equality follows from the recurrence
relation $T_{N+1}+T_{N-1}=2(2z-1)T_N$.

For an exact collocation eigenpair,
$g_N(z_i)=0$ at every collocation point, and hence
$\mathcal I_Ng_N=0$.
Nevertheless, Eq.~\eqref{eq:smooth-gauss-defect} shows that
the continuous residual $g_N=Q(\omega)f_N$ need not vanish
between the collocation points.
In particular, the highest-degree coefficient is
$a_{N+1}=(N-1-2\ii\omega)^2C_{N-1}/16$ for $N\geq2$.
Thus, satisfying the discrete eigenvalue equation exactly
does not guarantee that the reconstructed eigenfunction
satisfies the continuous differential equation.

This residual arises from the right eigenfunction.
Its effect on the retained right amplitude is analyzed in
Sec.~\ref{sec:lr-right-residual}, after the radiation-preserving
reconstruction is defined in Sec.~\ref{sec:lr-right}.
The left factor, however, is reconstructed from the
discrete left eigenvector rather than the right
eigenfunction. Its continuous residual, defined in
Eq.~\eqref{eq:left-continuous}, must therefore be
examined separately.

Second, a finite delta kernel has spatial sidelobes. Put
$\theta=\arccos(2z-1)$, $\theta'=\arccos(2z'-1)$, and introduce
\begin{equation}
 K_{N,F}(\theta,\theta')
 =1+2\sum_{j=1}^{N-1}F_{N,j}\cos(j\theta)\cos(j\theta').
 \label{eq:smooth-cosine-kernel}
\end{equation}
It acts with the measure $\dd\theta'/\pi$, equivalently
$w_C(z')\dd z'$. With no filter, $F_{N,j}=1$, its value at the infinity endpoint
is a Dirichlet kernel:
\begin{equation}
 K_{N,1}(\pi,\theta')
 =\frac{\sin[(N-\tfrac12)\delta]}{\sin(\delta/2)},
 \qquad \delta=\pi-\theta'>0.
 \label{eq:smooth-dirichlet}
\end{equation}
At a fixed interior source point, the kernel oscillates
as $N$ increases and generally does not converge to zero.
Simply truncating the Chebyshev expansion at a lower
degree produces another Dirichlet kernel of lower order,
without eliminating the endpoint oscillations.

The endpoint leakage can be directly related to the
regularity of solutions to the continuous differential
equation. In the following compatibility argument only,
let $J$ denote a general right-hand side in $Q(\omega)f=J$.
For a sufficiently smooth $f$ at $z=0$, direct evaluation
of the operator and its
first derivative gives
\begin{align}
 (Qf)(0)&=-2\ii\omega f(0),\nonumber\\
 (Qf)'(0)&=[\ell(\ell+1)-4\omega^2]f(0).
\end{align}
The terms proportional to $f'(0)$ cancel in the
second expression. Eliminating $f(0)$ for $\omega\neq0$
gives the endpoint compatibility condition
\begin{align}
 \mathcal B_\omega[g]&:=
 g'(0)+\frac{\ell(\ell+1)-4\omega^2}{2\ii\omega}g(0),
 \nonumber\\
 &\mathcal B_\omega[Qf]=0.
 \label{eq:smooth-endpoint-compatibility}
\end{align}
Therefore, a necessary condition for the existence of
a regular solution to $Q(\omega)f=J$ is
$\mathcal B_\omega[J]=0$. In particular, if $J(0)=0$, then
\begin{equation}
 J(0)=0
 \quad\Longrightarrow\quad
 f(0)=0
 \quad\Longrightarrow\quad
 J'(0)=0.
\end{equation}
The transformed unit point source at an interior point
satisfies this condition because it vanishes in a
neighborhood of the endpoint.

For its finite representation, Eq.~\eqref{eq:finite-delta-kernel}
instead gives
\begin{equation}
 \delta^{\rm reg}_{N,\omega}(z;z')
 =b_\omega(z')\beta_2(z)K_{N,1}(\theta,\theta').
\end{equation}
Since $\beta_2(0)=0$ and $\beta_2'(0)=-4$,
\begin{align}
 \delta^{\rm reg}_{N,\omega}(0;z')&=0,\nonumber\\
 \partial_z\delta^{\rm reg}_{N,\omega}(0;z')
 &=-4b_\omega(z')K_{N,1}(\pi,\theta').
\end{align}
Consequently,
\begin{equation}
 \mathcal B_\omega[\delta^{\rm reg}_{N,\omega}(\cdot;z')]
 =-4b_\omega(z')K_{N,1}(\pi,\theta').
 \label{eq:smooth-source-leakage}
\end{equation}
Whenever this endpoint leakage is nonzero, the finite
delta representation violates the necessary compatibility
condition. No regular solution can then satisfy
$Q(\omega)f=\delta^{\rm reg}_{N,\omega}(\cdot;z')$ exactly
as a continuous equation. The nodal equations can still
be solved at frequencies where $Q_N(\omega)$ is invertible,
because Gauss collocation does not enforce the endpoint
compatibility condition.

Gauss aliasing produces an off-grid residual in the
right eigenfunction, whereas endpoint leakage violates
the compatibility condition of the finite point source.
Since the source coefficients enter the residue through
Eq.~\eqref{eq:left}, we introduce a smooth filter to
suppress endpoint leakage without modifying the right factor.
The reconstruction of both spatial factors is addressed
in Sec.~\ref{sec:filter}.

\subsection{Smooth coefficient filtering}

The endpoint oscillations discussed above motivate
the use of spectral filters that smoothly suppress
high-degree Chebyshev coefficients, rather than
abruptly truncating the expansion.
Various spectral filters can be constructed for
this purpose~\cite{Vandeven1991}.

In the angular coordinate $\theta$, the Chebyshev
basis corresponds to the cosine eigenfunctions of
the operator
\begin{equation}
 \mathcal A=-\partial_\theta^2,\qquad
 \mathcal A\cos(j\theta)=j^2\cos(j\theta),
\end{equation}
with Neumann boundary conditions.
Ordinary heat-kernel smoothing, $e^{-\tau\mathcal A}$,
therefore gives the spectral multiplier $e^{-\tau j^2}$.
More generally, the operator $e^{-\tau\mathcal A^m}$
gives $e^{-\tau j^{2m}}$.
Examples of spectral filters include
\begin{equation}
 F_{N,j}=
 \begin{cases}
  1-j/N,
  &\text{Fej\'er},\\
  e^{-\tau j^2},
  &\text{heat kernel},\\
  e^{-\tau j^{2m}},
  &\text{generalized heat kernel}.
 \end{cases}
\end{equation}
Here $\tau>0$ determines the smoothing strength.
For the exponential family, increasing $m$ at a
fixed normalized filter strength preserves the
low-degree coefficients more closely while
suppressing high-degree contributions.

The suppression of high-degree coefficients is
also motivated by the derivative amplification
of Chebyshev polynomials:
\begin{equation}
 \bigl\|\partial_z^2T_j(2z-1)\bigr\|_\infty
 =\frac43j^2(j^2-1).
\end{equation}
Thus, even small errors in high-degree coefficients
can produce large errors in spatial derivatives.
Spectral filtering reduces such contributions,
although it also modifies genuine high-degree
components of the expansion.

Among the possible filters, we consider
\begin{equation}
 \begin{gathered}
 F_{N,j}=\exp\!\left[-\alpha_{\rm f}
       \left(\frac{j}{N-1}\right)^6\right],
 \qquad 0\leq j<N,\\
 \alpha_{\rm f}=120.
 \end{gathered}
 \label{eq:smooth-multiplier}
\end{equation}
We refer to this filter as \emph{Smooth6}.
It corresponds to the generalized heat operator
$e^{-j_{\rm eff}^{-6}\mathcal A^3}$, where
\begin{equation}
 j_{\rm eff}=(N-1)\alpha_{\rm f}^{-1/6}.
\end{equation}
For the chosen strength,
$j_{\rm eff}\simeq0.450(N-1)$.
The sixth-power dependence is a filter choice,
rather than a unique consequence of the $j^4$
derivative amplification.
Other filter strengths are considered to examine
the sensitivity of the reconstruction.

Let $F_N$ be the diagonal matrix with entries $F_{N,j}$.
Applying it to the normalized point-source coefficients gives
\begin{align}
 \Lambda^F_{k,N}(x(z'))
 &=b_{\omega_k}(z')\,
    \mathbf U_k^\dagger F_N\mathbf t_N(z'),\nonumber\\
 \RR^F_{k,N}(x,x')
 &=-\ii\rvar^{\rm raw}_{k,N}(x)\Lambda^F_{k,N}(x').
 \label{eq:smooth-physical-residue}
\end{align}
The pole frequencies, right factors, and $b_\omega$
remain unchanged. The filter modifies only
Eq.~\eqref{eq:discrete-source}, giving
\begin{equation}
 \boldsymbol\delta^{\rm reg,F}_{N,\omega}(z')
 =b_\omega(z')\beta_{2,N}F_N\mathbf t_N(z').
\end{equation}

The suppression of high-degree coefficients reduces
spatial sidelobes while broadening the central kernel
on the angular scale $j_{\rm eff}^{-1}$.
It therefore improves localization away from the
source without improving the central spatial resolution.
No positivity of the generalized heat kernel is assumed.

For example, at $N=500$ and $z'=0.9$,
Eq.~\eqref{eq:smooth-cosine-kernel} gives
\begin{align}
 K_{N,1}(\pi,\theta')&=-0.5815798\ldots,\nonumber\\
 K_{N,F}(\pi,\theta')&=-1.1171\times10^{-53}
 \qquad \text{(Smooth6)}.
\end{align}
This demonstrates the suppression of endpoint
leakage in the finite delta representation.
Its effect on the physical spectral density
is examined in Sec.~\ref{sec:smooth-benchmark}, with
resolution and filter-strength tests in Sec.~\ref{sec:smooth-resolution}.

A simple exact example separates this localization argument from a
physical convergence claim. For the Fej\'er weights
$F_{N,j}=1-j/N$, summing the finite geometric series gives
\begin{align}
 K_{N,F}(\pi,\theta')
 &=\frac{\sin^2(N\delta/2)}{N\sin^2(\delta/2)}\nonumber\\
 &\leq\frac{1}{N\sin^2(\delta_0/2)}
 \quad (\delta\geq\delta_0>0).
 \label{eq:smooth-fejer}
\end{align}
The endpoint sidelobe therefore vanishes uniformly
for source points separated from the endpoint.
This bound is specific to the Fej\'er filter and
does not directly apply to Smooth6, whose highest-degree
multiplier remains $e^{-\alpha_{\rm f}}$.

Nevertheless, both filters preserve convergence to
a fixed function $f(\theta)=\sum_{j=0}^{\infty}
c_j\cos(j\theta)$ with absolutely summable coefficients.
Integrating against the filtered delta kernel gives
\begin{align}
 S_{N,F}f(\theta')
 &:=\sum_{j=0}^{N-1}F_{N,j}c_j\cos(j\theta').
\end{align}
The resulting approximation error satisfies
\begin{equation}
 \|S_{N,F}f-f\|_\infty
 \leq
 \underbrace{\sum_{j<N}|1-F_{N,j}|\,|c_j|}
 _{\mathclap{\text{Filtering error}}}
 +
 \underbrace{\sum_{j\geq N}|c_j|}
 _{\mathclap{\text{Truncation error}}}
 \longrightarrow0.
 \label{eq:smooth-fixed-test}
\end{equation}
Both errors vanish by absolute summability,
$|F_{N,j}|\leq1$, and $F_{N,j}\to1$ for each
fixed $j$.
However, since the left eigenvectors themselves
depend on $N$, this result does not guarantee
convergence of the reconstructed physical residues.
Their accuracy must therefore be tested separately.

\begin{table}[htbp]
 \centering
\caption{Relative ODE residual $\epsilon_{L,I}$ of the
physical left factor before and after Smooth6 filtering
with $\alpha_{\rm f}=60$, for $\ell=3$, $N=200$, and
$\sigma_p=0.005254850022\ldots$.
The residual is evaluated over $z'\in[0.82,0.98]$
using Eq.~\eqref{eq:smooth-historical-residual}.}
 \label{tab:smooth-local-residual}
 \begin{tabular}{lc}
 \hline\hline
 Reconstruction & $\epsilon_{L,I}$\\
 \hline
 Raw & $0.9999995893$\\
 Smooth6 ($\alpha_{\rm f}=60$) & $9.3387033\times10^{-7}$\\
 \hline\hline
 \end{tabular}
\end{table}

To examine the effect of smooth filtering independently
of the Price-law exponent, we evaluate the continuous
ODE residual of the reconstructed physical left factor.  For an interval $I$ in the source
tortoise coordinate, define
\begin{equation}
 \begin{aligned}
 \mathcal E_L&=\partial_{x'}^2\Lambda
                 +(\omega_p^2-V_\ell)\Lambda,\\
 \epsilon_{L,I}&=
 \frac{\|\mathcal E_L\|_I}
 {\|\partial_{x'}^2\Lambda\|_I+
  \|(\omega_p^2-V_\ell)\Lambda\|_I},\\
 \|u\|_I^2&=\int_I |u(x')|^2\,\mathrm{d}x',
 \qquad |\mathrm{d}x'|=\frac{\mathrm{d}z'}{z'^2(1-z')}.
 \end{aligned}
 \label{eq:smooth-historical-residual}
\end{equation}
The denominator is the sum of the separate physical $L^2$ norms.
The integration interval is restricted to the interior
to avoid the singular measure at the boundaries.
Table~\ref{tab:smooth-local-residual} shows that
Smooth6 reduces the integrated ODE residual by
approximately six orders of magnitude, indicating
improved consistency with the continuous radial equation.

Smooth6 thus improves the continuous left-factor
residual without imposing a homogeneous boundary
solution. It leaves the right Gauss-aliasing
residual unchanged.

\subsection{Formal spectral mass at null infinity}
\label{sec:smooth-null}

The same coefficient-space reconstruction also permits a
formal observation at the infinity endpoint.
To identify the asymptotic amplitude of the right field,
we express the observed field at fixed retarded time
$u=t-x$, keeping the source coordinate fixed. Equation~\eqref{eq:dressing} gives
\begin{equation}
 e^{-\ii\omega x(z)}\rvar(x(z))
 =(1-z)^{-2\ii\omega}\frac{\tPhi(z)}{z}.
 \label{eq:smooth-radiation-readout}
\end{equation}
For a regular homogeneous solution at fixed nonzero
frequency, the endpoint equation
$(Q\tPhi)(0)=-2\ii\omega\tPhi(0)=0$
implies $\tPhi(0)=0$. If $\tPhi$ is differentiable there,
\begin{equation}
 \lim_{z\to0^+}e^{-\ii\omega x(z)}\rvar(x(z))
 =\partial_z\tPhi(0).
 \label{eq:smooth-endpoint-limit}
\end{equation}
On the cut, this is the growing physical amplitude after
removal of $e^{\sigma x}$. The decaying branch is flat in
the regularized variable and contributes zero to this
derivative, as discussed in Sec.~\ref{sec:physical}.
The limit is taken at fixed $\sigma>0$, without
interchanging it with the low-frequency limit.

For the finite polynomial in Eq.~\eqref{eq:cheb-expansion},
the corresponding endpoint amplitude is given exactly by
\begin{equation}
 A^{\rm end}_{k,N}
 :=\partial_z\tPhi_{k,N}(0)
 =2\sum_{j=1}^{N-1}(-1)^{j-1}j^2 C_{jk}.
 \label{eq:smooth-endpoint-amplitude}
\end{equation}
Combining this scalar with the filtered source factor in
Eq.~\eqref{eq:smooth-physical-residue} defines
\begin{equation}
 \begin{aligned}
 \RR^{F,\rm end}_{k,N}(x')
 &:=-\ii A^{\rm end}_{k,N}\Lambda^F_{k,N}(x'),\\
 \rho^{F,\rm end}_{k,N}(x')
 &:=\frac{\RR^{F,\rm end}_{k,N}(x')}{\Delta_{k,N}}.
 \end{aligned}
 \label{eq:smooth-formal-null-mass}
\end{equation}
The unfiltered formal endpoint mass is obtained by setting $F_N=I$.
In both cases, the original right coefficients are retained;
Smooth6 acts only on the source factor. Neither a limit in
the source coordinate nor a fitted spectral power enters
this definition.

The finite-degree diagnostic must be distinguished from
the continuum identity in Eq.~\eqref{eq:smooth-endpoint-limit}.
Gauss collocation does not impose $\tPhi_{k,N}(0)=0$,
and a nonzero endpoint value produces a $1/z$ term in
Eq.~\eqref{eq:smooth-radiation-readout}.
Moreover, Eq.~\eqref{eq:smooth-endpoint-amplitude} amplifies
errors in the right coefficients by a factor of $j^2$,
while source filtering does not correct the continuous
residual of the right field.
We therefore refer to Eq.~\eqref{eq:smooth-formal-null-mass}
as the \emph{formal null spectral mass} obtained from
the endpoint derivative.
Its spectral slope provides a useful diagnostic of the
original eigenpairs, but agreement with the reference
power $\ell+1$ alone does not establish the accuracy
of the physical radiation-normalized density.
This distinction is maintained in the numerical
analysis in Sec.~\ref{sec:smooth-benchmark}.

The boundary-solution reconstruction of Sec.~\ref{sec:filter}
addresses the remaining spatial and normalization questions
through an independent reconstruction from the original eigenpairs,
rather than a second filter applied to the Smooth6 result.

\section{Boundary-informed spectral reconstruction}
\label{sec:filter}

The second reconstruction uses the radial solution space to
interpret the numerical eigenfunctions and extract physically
normalized cut masses. It is a separate reconstruction from the original
biorthogonal data, not a refinement of the filtered eigenvectors
of Sec.~\ref{sec:smooth}.

\subsection{Continuum structure of the branch cut}
\label{sec:lr-continuum}

The residue formula in Sec.~\ref{sec:kernel} is exact
for the specified finite projection of the unit point source.
The right and left eigenvectors satisfy the discrete
relations
\begin{align}
 Q_N(\omega_k)\mathbf C_k&=0,\nonumber\\
 \mathbf U_k^\dagger\beta_{2,N}^{-1}Q_N(\omega_k)&=0.
\end{align}
However, these relations do not necessarily imply
that the corresponding spatial factors satisfy
the continuous equations,
\begin{align}
 Q(\omega_k)f_N&=0,\nonumber\\
 \left[\partial_{x'}^2+\omega_k^2-V_\ell(x')\right]
 \Lambda_{k,N}&=0.
\end{align}
Conversely, even if an exact continuum solution
satisfies $Q(\omega_k)f=0$, its finite Chebyshev
representation does not generally satisfy the discrete
equation because of truncation or interpolation errors.

Unlike direct coefficient filtering, the objective of this route
is to recover the physical continuum cut structure and its spectral
weights by using the known solution space of the radial equation,
rather than preserving the original discrete eigenvalue relations.
As shown below, both spatial factors of the continuum
cut kernel are proportional to the horizon-ingoing
solution.
We reconstruct both the left and right factors using
this solution, with their amplitudes extracted from
the original biorthogonal eigenvectors.
This defines the \emph{LR reconstruction}.

The continuum cut determines the appropriate spatial structure without
specifying initial data or a tail exponent. Write
$f_{\rm in}(x,\omega)$ for the horizon-ingoing solution and
$g_{\rm out}(\omega,x)=\rvar_+(-\ii\omega,x)$ for the retarded
infinity-outgoing family. At fixed $\sigma>0$, define
\begin{equation}
 g_\pm(x):=\lim_{\delta\to0^+}
       g_{\rm out}(\pm\delta-\ii\sigma,x).
\end{equation}
The signs label approach from the right and left sides
of the branch cut in the $\omega$ plane, respectively.
Both are values of the infinity-outgoing family $\rvar_+$;
the signs do not denote different boundary conditions.
Since $s=-\ii\omega$, $g_+$ and $g_-$ correspond to the
lower and upper sides of the branch cut in the $s$ plane,
respectively, preserving the discontinuity convention
of Eq.~\eqref{eq:cut}.
At $\omega=-\ii\sigma$, we define
$W^\pm:=\mathcal W_x(f_{\rm in},g_\pm)$.
We consider regular points of the branch cut
where $W^\pm\ne0$, so that both lateral Green
functions are well defined. Then
\begin{equation}
 \mathcal W_x\!\left(f_{\rm in},
   \frac{g_+}{W^+}-
   \frac{g_-}{W^-}\right)=0.
 \label{eq:lr-jump-wronskian}
\end{equation}
The bracket is consequently proportional to $f_{\rm in}$. Applying this identity
to Eq.~\eqref{eq:wronskian} gives
\begin{equation}
 \rho_\ell(\sigma;x,x')=
 C_\ell(\sigma) f_{\rm in}(x,-\ii\sigma)
                         f_{\rm in}(x',-\ii\sigma).
 \label{eq:lr-continuum-factorization}
\end{equation}
The coefficient follows from the same Wronskian identity. In fact,
\begin{equation}
 \frac{g_+}{W^+}-\frac{g_-}{W^-}
 =\frac{\mathcal W_x(g_+,g_-)}{W^+W^-}\,f_{\rm in}.
\end{equation}
With the lower-minus-upper discontinuity convention of
Eq.~\eqref{eq:cut}, this gives
\begin{equation}
 C_\ell(\sigma)=
 \frac{\mathcal W_x(g_+,g_-)}
 {2\pi\ii\,\mathcal W_x(f_{\rm in},g_+)
                 \mathcal W_x(f_{\rm in},g_-)}.
 \label{eq:lr-continuum-coefficient}
\end{equation}
The prescribed lateral continuations determine this continuum
coefficient, including its complex normalization. It is used as an
independent reference below; the LR spectral masses are instead
reconstructed from the original biorthogonal eigenvectors.
Individual cut-associated discrete poles need not correspond to
isolated continuum resonances.

For the LR reconstruction, we define the left polynomial
\begin{equation}
 \widetilde{\Lambda}_{k,N}(z)
 :=\mathbf U_k^\dagger\mathbf t_N(z).
 \label{eq:lr-undressed}
\end{equation}
The original physical right and left factors are then
expressed as
\begin{align}
 \rvar^{\rm raw}_{k,N}(x(z))
 &=D_{\omega_k}(z)\tPhi_{k,N}(z),\nonumber\\
 \Lambda^{\rm raw}_{k,N}(x(z'))
 &=b_{\omega_k}(z')\widetilde{\Lambda}_{k,N}(z'),
\end{align}
where $b_\omega$ is the point-source normalization factor
of Eq.~\eqref{eq:source-normalization}.
These factors retain both spatial coordinates without
selecting initial data.
The LR reconstruction modifies these two spatial factors
and their corresponding residue weights while retaining
the original pole frequencies.
The resulting pole sum approximates the physical continuum
cut rather than the original finite-matrix resolvent.
Both Smooth6 and LR are applied independently to the original
eigenpairs. The continuum boundary solutions supply the spatial
dependence; the left and right amplitudes, and hence the spectral
masses, are still determined by the original spectral data.
The factorization in Eq.~\eqref{eq:lr-continuum-factorization}
does not supply their numerical values.

We specify the boundary bases and their numerical evaluation,
introduce common weighted measurements, and then derive the left
and right projections and their distinct error mechanisms before combining
them into the spectral mass.

\subsection{Boundary solutions and the decaying direction}
\label{sec:lr-boundary-basis}
To extract the physical amplitudes from the numerical
fields, we first establish the boundary-solution bases
of the radial equation and identify a decaying direction
whose removal preserves the growing amplitude at infinity.

\subsubsection{Horizon and infinity solutions}

Consider a regular, nonresonant point
$\omega=-\ii\sigma$, $\sigma>0$, on the branch cut.
Let $f_{\rm in}$ and $f_{\rm out}$ denote the
unit-normalized horizon-ingoing and horizon-outgoing
solutions, respectively, and let $g_d$ be the
infinity-decaying solution normalized by
$g_d\sim e^{-\sigma x}$ as $x\to+\infty$.
All three are global solutions of the same homogeneous
radial equation, specified by their respective endpoint
conditions. They can be constructed from endpoint expansions,
with continuation when needed. The horizon-outgoing solution
is a valid homogeneous solution, but it does not satisfy the
retarded ingoing condition at the horizon.

The two lateral infinity-outgoing solutions
$g_\pm$ satisfy~\cite{Casals2013}
\begin{equation}
 g_+-g_-=\ii q(\sigma)g_d,
\end{equation}
where $q(\sigma)$ is the branch-cut strength.
Thus, their discontinuity lies in the decaying
direction, although each lateral solution is defined
by the prescribed outgoing continuation.
After Wronskian normalization, however,
Eq.~\eqref{eq:lr-jump-wronskian} shows that the
difference is proportional to $f_{\rm in}$.

The horizon solutions can be expanded in either
lateral infinity basis:
\begin{align}
 f_{\rm in}
 &=A_g^{\rm in}g_\pm+A_d^{{\rm in},\pm}g_d,
 \nonumber\\
 f_{\rm out}
 &=A_g^{\rm out}g_\pm+A_d^{{\rm out},\pm}g_d.
 \label{eq:lr-physical-infinity-mixture}
\end{align}
Here the superscripts ${\rm in}$ and ${\rm out}$ label the
horizon boundary condition, and the subscripts $g$ and $d$
label the growing and decaying directions at infinity.
The additional sign on $A_d^{{\rm in},\pm}$ or
$A_d^{{\rm out},\pm}$ labels the lateral continuation.
The growing coefficients $A_g^{\rm in}$ and
$A_g^{\rm out}$ are common to both lateral
representations, since $g_+-g_-\propto g_d$.

\subsubsection{The additional decaying direction}

The exact cut factor is proportional to $f_{\rm in}$, as
shown in Eq.~\eqref{eq:lr-continuum-factorization}. In a
finite-resolution calculation, however, the continuous radial
equation is not enforced between the collocation points.
To characterize the homogeneous part of the numerical field,
we allow both horizon solutions in its interior fit.
A nonzero fitted coefficient of $f_{\rm out}$ measures
a departure from the prescribed horizon-ingoing shape,
rather than establishing an outgoing horizon condition.
The fit diagnoses a possible admixture rather than
introducing one into the original eigenfunction.

Our aim is to extract the physical amplitude in a way
that is less sensitive to finite-resolution errors.
Simply removing the fitted $f_{\rm out}$ term may not
serve this purpose, since
Eq.~\eqref{eq:lr-physical-infinity-mixture} shows that
$f_{\rm out}$ generally carries a growing infinity component.
Removing it directly would therefore alter the growing
amplitude of the homogeneous fit.
We instead seek an additional direction whose removal
preserves this amplitude. To this end, we subtract a
multiple of $f_{\rm in}$ from $f_{\rm out}$ so that the
resulting direction is purely decaying. This requires
$\mathcal W_x(f_{\rm out}-\gamma f_{\rm in},g_d)=0$.
Assuming $\mathcal W_x(f_{\rm in},g_d)\ne0$, we obtain
\begin{equation}
 \begin{aligned}
 \gamma(\omega)=
 \frac{\mathcal W_x(f_{\rm out},g_d)}
      {\mathcal W_x(f_{\rm in},g_d)},~~~~
 \widetilde g_d=f_{\rm out}-\gamma f_{\rm in}.
 \end{aligned}
 \label{eq:lr-decaying-direction}
\end{equation}
The Wronskians are independent of $x$. In terms of the
connection coefficients in
Eq.~\eqref{eq:lr-physical-infinity-mixture},
this is equivalent to
\begin{align}
 \gamma=\frac{A_g^{\rm out}}{A_g^{\rm in}},~~~~~~
 \widetilde g_d=
 (A_d^{{\rm out},\pm}-\gamma A_d^{{\rm in},\pm})g_d.
 \label{eq:lr-decaying-connection}
\end{align}
The coefficient of $g_\pm$ has canceled, so the resulting
solution is independent of the lateral representation.
Because $A_g^{\rm in}\ne0$, the pair
$\{f_{\rm in},\widetilde g_d\}$ forms an independent
mixed basis.

This choice not only preserves the fitted growing amplitude
but also suppresses the sensitivity of the extracted
physical amplitude to the continuous residual in the
asymptotic regimes examined in
Sec.~\ref{sec:lr-right-residual}.
The additional decaying direction thus isolates a
fitted departure from the required $f_{\rm in}$
structure. Its fitted contribution,
$a_d^R\widetilde g_d$, must be distinguished from the
physical decaying component already contained in
$f_{\rm in}$. The reconstruction removes only the former
while preserving the complete $f_{\rm in}$ solution.

\subsection{Boundary-solution construction and connection coefficient}
\label{sec:lr-gamma}

The coefficient $\gamma$ can be evaluated in two equivalent
ways: by matching the horizon solutions to the infinity-decaying
solution through Wronskians, or by taking the asymptotic ratio
of the two horizon solutions.

Using the horizon amplitudes defined in
Eq.~\eqref{eq:ef-local-branches}, we write
\begin{align}
 f_{\rm in}(x,\omega)
 &=e^{-\sigma x}\bar f_{\rm in}(1-z,\omega),\nonumber\\
 f_{\rm out}(x,\omega)
 &=e^{\sigma x}\bar f_{\rm out}(1-z,\omega),
\end{align}
where $\omega=-\ii\sigma$.
At nonresonant frequencies, the amplitude functions admit
Frobenius expansions about the horizon,
\begin{equation}
 \bar f_{\rm in/out}(\epsilon,\omega)
 =\sum_{n=0}^{\infty}
 \bar f_{{\rm in/out},n}(\omega)\epsilon^n,
 \qquad \epsilon=1-z,
\end{equation}
with $\bar f_{{\rm in/out},0}=1$.
The expansion coefficients are determined by substituting
these series into the corresponding phase-removed radial
equations.

\subsubsection{Radial continuation and Wronskian matching}

The infinity-decaying solution is constructed from its
asymptotic expansion at $z=0$,
\begin{equation}
 g_d(x,\omega)=e^{-\sigma x}a_{\rm in}(z,\omega),
 \qquad
 a_{\rm in}(z,\omega)\sim
 \sum_{n=0}^{\infty}c_n(\omega)z^n,
\end{equation}
with $c_0=1$.
Unlike the horizon Frobenius expansions, this is generally
an asymptotic rather than a convergent power series,
because infinity is an irregular singular point of the
radial equation.

We initialize $f_{\rm in}$ and $f_{\rm out}$
at a finite point near the horizon using their truncated
Frobenius expansions, and initialize $g_d$ at a sufficiently
large radius using its truncated asymptotic expansion.
The solutions and their first derivatives are then
numerically continued from their respective starting
points to a common interior matching point $x_*$.

Equation~\eqref{eq:lr-decaying-direction} gives
\begin{equation}
 \gamma(\omega)=
 \left.
 \frac{
 f_{\rm out}\partial_x g_d
 -g_d\partial_x f_{\rm out}
 }{
 f_{\rm in}\partial_x g_d
 -g_d\partial_x f_{\rm in}
 }
 \right|_{x=x_*}.
\end{equation}
Since the Wronskians of exact homogeneous solutions are
independent of position, the matching point does not affect
the exact value of $\gamma$.
The normalization of $g_d$ also cancels from the ratio.

For the infinity expansion, increasing the truncation
order alone does not necessarily improve accuracy;
the initialization radius and truncation order must
be chosen consistently.

\subsubsection{Horizon-series-based evaluation}

An alternative follows directly from the connection
coefficients in Eq.~\eqref{eq:lr-physical-infinity-mixture}.
At fixed $\sigma>0$, the infinity solutions satisfy
\begin{equation}
 g_\pm\sim e^{\sigma x},
 \qquad
 g_d\sim e^{-\sigma x},
 \qquad x\to+\infty.
\end{equation}
Dividing the horizon-solution expansions by $g_\pm$ gives
\begin{align}
 \frac{f_{\rm out}}{f_{\rm in}}
 &=
 \frac{
 A_g^{\rm out}
 +A_d^{{\rm out},\pm}g_d/g_\pm
 }{
 A_g^{\rm in}
 +A_d^{{\rm in},\pm}g_d/g_\pm
 },\nonumber\\
 \frac{g_d}{g_\pm}&\longrightarrow0.
\end{align}
Hence, provided $A_g^{\rm in}\ne0$,
\begin{equation}
 \begin{aligned}
 \gamma(\omega)
 &=\frac{A_g^{\rm out}}{A_g^{\rm in}}\\
 &=\lim_{x\to+\infty}
 \frac{f_{\rm out}(x,\omega)}{f_{\rm in}(x,\omega)}\\
 &=\lim_{z\to0^+}
 \frac{f_{\rm out}(z,\omega)}{f_{\rm in}(z,\omega)}.
 \end{aligned}
 \label{eq:lr-gamma-ratio}
\end{equation}
Thus, the same basis-transformation coefficient can be
determined using only the two horizon solutions,
without separately constructing or numerically
continuing $g_d$.

For Schwarzschild, the phase-removed radial equations
have no additional singularities inside the disk
$|1-z|<1$.
At nonresonant frequencies, the horizon Frobenius
expansions therefore converge at every fixed
$0<z<1$.
The two horizon solutions can consequently be evaluated
directly at a finite radius without stepwise radial
continuation, provided sufficiently many expansion
coefficients are retained.

In particular, their ratio can be written as
\begin{equation}
 \frac{f_{\rm out}}{f_{\rm in}}
 =
 \frac{\bar f_{\rm out}(1-z,\omega)}
 {e^{-2\sigma x}\bar f_{\rm in}(1-z,\omega)}.
\end{equation}
This scaled representation avoids explicitly forming
the common growing exponential of the physical fields
at large radius.

The ratio evaluated at a finite point $x_m=x(z_m)$,
\begin{equation}
 \gamma_m(\omega):=
 \frac{f_{\rm out}(x_m,\omega)}
 {f_{\rm in}(x_m,\omega)},
\end{equation}
is, however, only an approximation to $\gamma$.
From the definition of $\widetilde g_d$ in
Eq.~\eqref{eq:lr-decaying-direction}, its exact
finite-radius error, for exact reference solutions, is
\begin{equation}
 \gamma_m-\gamma
 =\frac{\widetilde g_d(x_m,\omega)}
 {f_{\rm in}(x_m,\omega)}.
\end{equation}
Since $\widetilde g_d$ is purely decaying whereas
$f_{\rm in}$ has a nonzero growing component,
this error vanishes as $x_m\to+\infty$.

More explicitly, differentiating the ratio gives
\begin{equation}
 \partial_x\left(\frac{f_{\rm out}}{f_{\rm in}}\right)
 =\frac{W_0}{f_{\rm in}^2},
 \qquad
 W_0=\mathcal W_x(f_{\rm in},f_{\rm out})=2\sigma.
\end{equation}
For sufficiently large $x_m$, such that $f_{\rm in}$ has
no zeros on $[x_m,\infty)$, integration yields
\begin{align}
 \gamma-\gamma_m
 &=W_0\int_{x_m}^{\infty}
 \frac{\dd x}{f_{\rm in}(x,\omega)^2}
 \nonumber\\
 &\sim
 \frac{W_0 e^{-2\sigma x_m}}
 {2\sigma(A_g^{\rm in})^2},
 \qquad x_m\to+\infty.
 \label{eq:lr-gamma-finite-radius}
\end{align}
This exponential convergence holds at fixed positive
$\sigma$ and is not uniform as $\sigma\to0^+$.

For both procedures, numerical convergence is tested
by varying the evaluation points, series truncation
orders, and working precision, and by examining
the stability of the reconstructed amplitudes and
complex spectral masses.

The ratio identity is not restricted to Schwarzschild
and remains valid for radial scattering problems
admitting the same growing and decaying infinity structure.
In other backgrounds, however, additional singularities
may restrict the convergence radius of the horizon
expansions, in which case local series continuation
or a radial ODE solver may still be required.

The two procedures are mathematically equivalent.
Numerical cross-checks confirm that they yield essentially
identical reconstructed spectral densities and
effective powers. We use the Wronskian-based procedure for the
systematic analysis below, while the horizon-series
procedure offers an alternative that does not require
the explicit construction of $g_d$.

\subsection{Weighted integrals for amplitude extraction}
\label{sec:lr-integrals}

To extract the amplitudes of the continuum solutions
from the original Chebyshev expansions, we use weighted
integrals over interior intervals rather than pointwise
evaluations.
This avoids the endpoint regions and reduces sensitivity
to rapidly oscillating numerical errors through
cancellation within the integrals.

We use the angular coordinate $\theta=\arccos(2z-1)$,
in which the Chebyshev polynomials take the simple form
$T_j(2z-1)=\cos(j\theta)$.
For an interior window $W=[a\pi,b\pi]\subset(0,\pi)$,
we introduce the integration variable $v\in[-1,1]$ through
\begin{equation}
 \theta_W(v)=\frac{\pi(a+b)}2+\frac{\pi(b-a)}2v.
\end{equation}
We choose the weight function
\begin{equation}
 w_m(v)=\cos^{2m}\left(\frac{\pi v}{2}\right),
\end{equation}
where $m$ is a positive integer determining the
concentration of the weight around the window center.
The weight vanishes at both ends of the window
and is set to zero outside it.

The normalized weighted integral of a function $q(z)$
is then defined as
\begin{align}
 \mathcal M_W[q]
 &:=
 \frac{\displaystyle\int_{-1}^{1}
 w_m(v)\,
 q\!\left(\frac{1+\cos\theta_W(v)}2\right)\dd v}
 {\displaystyle\int_{-1}^{1}w_m(v)\dd v}
 \nonumber\\
 &=
 \frac{\displaystyle\int_{-1}^{1}
 w_m(v)\,
 q\!\left(\frac{1+\cos\theta_W(v)}2\right)\dd v}
 {\displaystyle\frac{2(2m)!}{4^m(m!)^2}}.
 \label{eq:lr-moment}
\end{align}
The normalization ensures $\mathcal M_W[1]=1$.
We write $q^W:=\mathcal M_W[q]$ for the normalized weighted
integral of a function $q$. For a physical radial field $y$ we define
\begin{equation}
 \begin{aligned}
 y^{L,W}&:=\mathcal M_W[y/b_\omega],\\
 y^{R,W}&:=\mathcal M_W[y/D_\omega].
 \end{aligned}
\end{equation}
The superscripts $L$ and $R$ distinguish the left and right
normalization factors, respectively; $W$ specifies the window.
Thus, for example, $f_{\rm in}^{L,W}$ and $f_{\rm in}^{R,W}$
are different weighted integrals of the same physical solution.
The frequency argument is suppressed when fixed.

For a finite Chebyshev expansion,
$q_N(z)=\sum_{j=0}^{N-1}c_jT_j(2z-1)$,
linearity gives
\begin{equation}
 \mathcal M_W[q_N]
 =\sum_{j=0}^{N-1}c_j\nu_{Wj},
 \qquad
 \nu_{Wj}:=\mathcal M_W[T_j(2z-1)].
\end{equation}
Since $w_m(v)$ is even, only the cosine part of
$\cos(j\theta_W(v))$ contributes to the integral.
The resulting coefficients are obtained analytically as
\begin{align}
 \nu_{Wj}
 &=\cos\!\left[\frac{\pi j(a+b)}2\right]
 \frac{\Gamma(m+1)^2}
 {\Gamma(m+1+u_j)\Gamma(m+1-u_j)},
 \nonumber\\
 u_j&=\frac{j(b-a)}2.
 \label{eq:lr-exact-moments}
\end{align}
For integer $u_j>m$, the coefficient is exactly zero.
These cases are evaluated directly to avoid evaluating
the gamma function at its poles.

Thus, the weighted integrals of the original left and
right polynomials can be evaluated exactly from their
Chebyshev coefficients, without numerical spatial
integration:
\begin{equation}
 \begin{aligned}
 \widetilde{\Lambda}_{k,N}^W
 &:=\mathcal M_W[\widetilde{\Lambda}_{k,N}]=\sum_{j=0}^{N-1}\kappa_j(\mathbf U_k^\dagger)_j\nu_{Wj},\\
 \tPhi_{k,N}^W&:=\mathcal M_W[\tPhi_{k,N}]=\sum_{j=0}^{N-1}C_{jk}\nu_{Wj}.
 \end{aligned}
 \label{eq:lr-stored-moments}
\end{equation}

In the numerical calculations, we choose $m$ as the
largest positive integer satisfying
\begin{equation}
 2m^2<\left[\frac{(N-1)(b-a)}2\right]^2.
\end{equation}
We use three interior windows,
\begin{equation}
 \begin{gathered}
 W_1=\pi[1/12,7/12],\quad W_2=\pi[1/8,5/8],\\
 W_3=\pi[1/12,2/3].
 \end{gathered}
 \label{eq:lr-windows}
\end{equation}
As described below, $W_3$ is used for the main left
reconstruction, while $W_1$ and $W_2$ are used for
the two-solution amplitude extraction.

The corresponding weighted integrals of the continuum
solutions are evaluated by refined numerical quadrature.
Numerical accuracy and amplitude stability are tested
with respect to working precision, quadrature resolution,
and the choice of integration window.

\subsection{Left-factor reconstruction}
\label{sec:lr-left}

We first extract the physical left amplitude by
projecting onto $f_{\rm in}$ using a single weighted
integral. We then examine its stability against
two-window fits that allow an additional homogeneous
direction.

\subsubsection{Single-window projection}
According to Eq.~\eqref{eq:lr-continuum-factorization},
the reconstructed left factor must be proportional to
$f_{\rm in}$.
We determine its amplitude by requiring that the
weighted integral of the corresponding polynomial
representation agrees with that of the original
left polynomial:
\begin{align}
 \mathcal M_W\left[
 \frac{\Lambda^{(W)}_{k,N}}{b_{\omega_k}}\right]
 &=\mathcal M_W[\widetilde{\Lambda}_{k,N}],\nonumber\\
 a_{f,k,N}^{L,W}f_{\rm in}^{L,W}
 &=\widetilde{\Lambda}_{k,N}^W.
\end{align}
Solving for the amplitude gives
\begin{align}
 a_{f,k,N}^{L,W}&=
 \frac{\widetilde{\Lambda}_{k,N}^W}{f_{\rm in}^{L,W}},\nonumber\\
 \Lambda^{(W)}_{k,N}(x')&=
 a_{f,k,N}^{L,W}f_{\rm in}(x',\omega_k).
 \label{eq:lr-left-projection}
\end{align}
For a nonzero denominator, this defines a linear
projection onto the space spanned by $f_{\rm in}$,
preserving the chosen weighted integral.
In particular, a left factor already proportional
to $f_{\rm in}$ remains unchanged under this projection.
We use $W_3$ for the main reconstruction and $W_1,W_2$
to examine its sensitivity to the choice of window.
The superscript $L$ labels the left factor, the subscript $f$
indicates the retained $f_{\rm in}$ amplitude, and $W$ identifies
the single-window estimate. We suppress the pole indices where
no ambiguity arises. The extracted amplitude is independent of the
subsequent choice of source coordinate $x'$ and initial data.

\subsubsection{Two-window projection tests}
For comparison with the main projection, we use the boundary
solutions already defined in Sec.~\ref{sec:lr-boundary-basis}.
The first control uses the mixed basis
$\{f_{\rm in},\widetilde g_d\}$ to test for an additional fitted
decaying contribution in the left factor.
With the weighted-integral notation of
Sec.~\ref{sec:lr-integrals}, the fitted left amplitudes
$a_f^{L,(d)}$ and $a_d^{L,(d)}$ satisfy
\begin{equation}
 \begin{gathered}
 \begin{pmatrix}
 f_{\rm in}^{L,W_1}&\widetilde g_d^{L,W_1}\\
 f_{\rm in}^{L,W_2}&\widetilde g_d^{L,W_2}
 \end{pmatrix}
 \begin{pmatrix}a_f^{L,(d)}\\a_d^{L,(d)}\end{pmatrix}
 =\begin{pmatrix}
 \widetilde{\Lambda}_{k,N}^{W_1}\\
 \widetilde{\Lambda}_{k,N}^{W_2}
 \end{pmatrix},\\
 \Lambda^{(d)}=a_f^{L,(d)}f_{\rm in}.
 \end{gathered}
 \label{eq:lr-left-two-moment}
\end{equation}
The superscript $(d)$ identifies the two-window control in
$\{f_{\rm in},\widetilde g_d\}$; the subscripts $f$ and $d$ identify its
two fitted components. The additional fitted left contribution is
$a_d^{L,(d)}\widetilde g_d$, not the physical decaying content
already present in the retained $f_{\rm in}$.
The $W_3$ weighted integral is withheld from this fit. If
$\Lambda^{\rm raw}=a_f^{L,(d)}f_{\rm in}+a_d^{L,(d)}\widetilde g_d+E_L$, the two left
amplitudes obey the exact diagnostic relation
\begin{equation}
 a_f^{L,W_3}-a_f^{L,(d)}
 =a_d^{L,(d)}\frac{\widetilde g_d^{L,W_3}}{f_{\rm in}^{L,W_3}}
  +\frac{E_L^{L,W_3}}{f_{\rm in}^{L,W_3}}.
 \label{eq:lr-left-difference}
\end{equation}
Consequently their numerical agreement is informative but not an
identity: $W_3$ does not in general annihilate $\widetilde g_d$. The comparison
tests the combined contribution of the fitted decaying direction and
the remainder under an independent integral. We accept the two-integral control only when the determinant
magnitude, normalized by the larger magnitude of its two
terms, exceeds $10^{-28}$, and the fitted and original
$W_3$ moments differ by at most $10^{-4}$ relative to
their larger magnitude. Failure of that
control is recorded separately from the main single-integral reconstruction.

For a horizon-basis control, we instead use
$\{f_{\rm in},f_{\rm out}\}$ in the same
two-window fit, replacing the second column
of Eq.~\eqref{eq:lr-left-two-moment}.
This provides a complementary representation
of the left factor, whose relation to the
mixed-basis projection is examined in the
following subsection.

\subsection{Consistency of left-amplitude projections}
\label{sec:lr-left-duality}

The preceding construction provides two strategies for
extracting the physical left amplitude: a single-window
projection onto $f_{\rm in}$ and a two-window fit allowing
an additional homogeneous direction.
For the latter, we consider both $f_{\rm out}$ and
$\widetilde g_d$, giving three amplitude estimates in total.
These estimates are not identical by construction:
their projection kernels have the same unit response to
$f_{\rm in}$ but can differ in how they sample the
remaining components of the raw left factor.
We now examine why their amplitudes can nevertheless
agree closely, using the amplitude kernels and the
discrete left-eigenvalue relation.

\subsubsection{Normalized amplitude kernels}

Consider the two-window fit in the basis $\{f_{\rm in},u\}$,
where $u=f_{\rm out}$ or $\widetilde g_d$.
For simplicity, write
\begin{align}
 F_i&=f_{\rm in}^{L,W_i},\qquad H_i=u^{L,W_i},\nonumber\\
 L_i&=\widetilde\Lambda_N^{W_i}
     =\int\Lambda^{\rm raw}k_{W_i}\,\dd x,
\end{align}
where $k_W$ is the compact weight kernel representing
$y^{L,W}=\int yk_W\,\dd x$.
All pairings below are bilinear, without complex
conjugation.

The fitting equation takes the form
\begin{equation}
M_u\begin{pmatrix}a\\b\end{pmatrix}:=\begin{pmatrix}
 F_1&H_1\\
 F_2&H_2
 \end{pmatrix}
 \begin{pmatrix}a\\b\end{pmatrix}
 =
 \begin{pmatrix}L_1\\L_2\end{pmatrix}.
\end{equation}
For nonsingular $M_u$, the coefficient of $f_{\rm in}$
can be expressed as a single weighted integral:
\begin{align}
 a
 &=(1,0)M_u^{-1}
   \begin{pmatrix}L_1\\L_2\end{pmatrix}
 =\int\Lambda^{\rm raw}K_u\,\dd x,\nonumber\\
 K_u&:=(1,0)M_u^{-1}
   \begin{pmatrix}k_{W_1}\\k_{W_2}\end{pmatrix}.
\end{align}

By construction, the kernel $K_u$ satisfies
\begin{align}
 &\left(
 \int f_{\rm in}K_u\,\dd x,\,
 \int uK_u\,\dd x
 \right)\nonumber\\
 &=(1,0)M_u^{-1}
 \begin{pmatrix}
 F_1&H_1\\
 F_2&H_2
 \end{pmatrix}
 =(1,0).
 \label{eq:lr-left-dual-kernel}
\end{align}
Thus, for any homogeneous field
$\Lambda=af_{\rm in}+bu$, we have
\begin{equation}
 \int\Lambda K_u\,\dd x
 =a\int f_{\rm in}K_u\,\dd x
 +b\int uK_u\,\dd x=a.
\end{equation}
The kernels $K_h:=K_{f_{\rm out}}$ and
$K_d:=K_{\widetilde g_d}$ therefore annihilate different solutions while giving the same unit response
on $f_{\rm in}$.

Similarly, the single-window projection can be written as
\begin{align}
 a_f^{L,W_3}
 &=\frac{\widetilde\Lambda_N^{W_3}}
         {f_{\rm in}^{L,W_3}}
 =\int\Lambda^{\rm raw}K_s\,\dd x,\nonumber\\
 K_s&:=\frac{k_{W_3}}{f_{\rm in}^{L,W_3}}.
\end{align}
All three amplitude kernels therefore satisfy
\begin{equation}
 \int f_{\rm in}K_i\,\dd x=1,
 \qquad i\in\{s,h,d\}.
\end{equation}
For any pair of these kernels, defining
$\delta k:=K_i-K_j$ gives
\begin{align}
 \int f_{\rm in}\delta k\,\dd x&=0,\nonumber\\
 \delta a_f^L:=a_i-a_j
 &=\int\Lambda^{\rm raw}\delta k\,\dd x.
 \label{eq:lr-appendix-normalization}
\end{align}
The first relation follows from the common normalization.
We now examine why the second integral can also be small,
even when $\Lambda^{\rm raw}$ differs strongly from
$f_{\rm in}$.

\subsubsection{Construction of a regular test function}

Recalling that
$\Lambda^{\rm raw}
=b_\omega\mathbf U^\dagger\mathbf t_N$,
the amplitude difference can be written as
\begin{equation}
 \delta a_f^L
 =\mathbf U^\dagger
   \int b_\omega\mathbf t_N\delta k\,\dd x.
\end{equation}
The discrete left-null relation,
\begin{equation}
 \mathbf U^\dagger\beta_{2,N}^{-1}Q_N=0,
\end{equation}
motivates expressing $\delta k$ in the form
\begin{equation}
 \delta k=\mathcal L_\omega(D_\omega\psi_\delta),
\end{equation}
where $\mathcal L_\omega=\partial_x^2+\omega^2-V_{\rm eff}$
and $\psi_\delta$ is a regular test function.
Using Eqs.~\eqref{eq:operator-conjugation}
and \eqref{eq:source-normalization}, we then obtain
\begin{align}
 \delta a_f^L
 &=\mathbf U^\dagger
   \int b_\omega\mathbf t_N
   \mathcal L_\omega(D_\omega\psi_\delta)\,\dd x
   \nonumber\\
 &=\mathbf U^\dagger
   \int_0^1\mathbf t_N
   \frac{Q\psi_\delta}{\beta_2}w_C\,\dd z
   \nonumber\\
 &=\int_0^1\widetilde\Lambda_N
   \frac{Q\psi_\delta}{\beta_2}w_C\,\dd z.
 \label{eq:lr-left-normalized-test}
\end{align}
If this continuous pairing is accurately represented
by the discrete operator acting on a polynomial
approximation of $\psi_\delta$ with coefficient vector
$\mathbf p_N$, then
\begin{equation}
 \delta a_f^L
 \approx
 \underbrace{
 \mathbf U^\dagger\beta_{2,N}^{-1}Q_N
 }_{=0}\mathbf p_N
 =0.
\end{equation}

To establish the existence of such a regular test
function, we solve $\mathcal L_\omega u_\delta=\delta k$
by variation of parameters:
\begin{align}
 I_v(x)&=\int_x^\infty v(s)\delta k(s)\,\dd s,
 \quad v=f_{\rm in},f_{\rm out},\nonumber\\
 u_\delta
 &=\frac{f_{\rm in}I_{f_{\rm out}}
         -f_{\rm out}I_{f_{\rm in}}}{2\ii\omega},
 \nonumber\\
 \psi_\delta&=D_\omega^{-1}u_\delta.
 \label{eq:lr-appendix-inverse-test}
\end{align}
Here $\mathcal W_x(f_{\rm in},f_{\rm out})=2\ii\omega$,
and direct differentiation gives
$\mathcal L_\omega u_\delta=\delta k$.

Since $\delta k$ has compact interior support,
both integrals vanish near infinity.
Near the horizon, the common normalization
in Eq.~\eqref{eq:lr-appendix-normalization} gives
\begin{equation}
 I_{f_{\rm in}}(x)
 =\int_{-\infty}^{\infty}
 f_{\rm in}(s)\delta k(s)\,\dd s=0.
\end{equation}
Consequently,
\begin{equation}
 u_\delta
 =\frac{I_{f_{\rm out}}}{2\ii\omega}f_{\rm in}
 \propto f_{\rm in}.
\end{equation}
Thus $\psi_\delta$ is regular at the nonresonant
horizon and vanishes near infinity.

The common normalization of the amplitude kernels
therefore ensures the existence of a regular inverse
test and establishes the exact continuous identity
in Eq.~\eqref{eq:lr-left-normalized-test}.
The remaining question is how accurately this
pairing is represented by the discrete operator.

\subsubsection{Discrete left-null relation and finite-resolution errors}

Although the discrete left-null relation is exact,
the corresponding continuous pairing need not vanish
at finite $N$.

Let $p_N$ be a polynomial of degree less than $N$
approximating $\psi_\delta$, with $p_N(0)=0$,
and let $\mathbf p_N$ be its Chebyshev coefficient vector.
Polynomial approximation and Chebyshev--Gauss
quadrature give
\begin{align}
 \delta a_f^L
 &=\mathbf U^\dagger
   \int_0^1\mathbf t_N
   \frac{Q\psi_\delta}{\beta_2}w_C\,\dd z
   \nonumber\\
 &\approx\mathbf U^\dagger
   \int_0^1\mathbf t_N
   \frac{Qp_N}{\beta_2}w_C\,\dd z
   \nonumber\\
 &\approx\mathbf U^\dagger\frac1N
   \sum_i\mathbf t_N(z_i)
   \frac{(Qp_N)(z_i)}{\beta_2(z_i)}
   \nonumber\\
 &=\mathbf U^\dagger
   \beta_{2,N}^{-1}Q_N\mathbf p_N
   =0.
 \label{eq:lr-appendix-discrete-null}
\end{align}
The final equality follows exactly from the discrete
left-null relation.

Using $\widetilde\Lambda_N=\mathbf U^\dagger\mathbf t_N$
and subtracting the vanishing discrete pairing, we obtain
\begin{align}
 \delta a_f^L
 &=\int_0^1\widetilde\Lambda_N
   \frac{Q(\psi_\delta-p_N)}{\beta_2}
   w_C\,\dd z
   \nonumber\\
 &\quad+
 \left[
 \int_0^1\widetilde\Lambda_N
 \frac{Qp_N}{\beta_2}w_C\,\dd z
 \right.\nonumber\\
 &\qquad\left.
 -\frac1N\sum_i\widetilde\Lambda_N(z_i)
 \frac{(Qp_N)(z_i)}{\beta_2(z_i)}
 \right].
 \label{eq:lr-appendix-left-identity}
\end{align}
This exact identity separates the polynomial
approximation error from the Gauss quadrature error.
The former can be small because the inverse test has
regular endpoint behavior and inherits high
differentiability from the window weights.
For $p_N(0)=0$, endpoint compatibility removes the
singularity at $z=0$ in $Qp_N/\beta_2$.
Gauss quadrature integrates its polynomial part
paired with $\widetilde\Lambda_N$ exactly, leaving
only the rational remainder.
Both errors depend on the magnitude of the left row
and the conditioning of the measurements.

When these errors are sufficiently small, different
projection kernels yield nearly identical left
amplitudes despite strong pointwise oscillations
of the raw left factor.
This agreement is governed by the common normalization
on $f_{\rm in}$ and the discrete left-null relation,
rather than by the choice of additional homogeneous
direction.
The physical normalization and convergence of the
reconstructed cut density are tested separately below.

\subsection{Right-factor reconstruction}
\label{sec:lr-right}
For the right factor, we seek a projection onto
$f_{\rm in}$ that preserves the growing amplitude
of the homogeneous fit at infinity.
We first establish this radiation-preserving condition
and then implement the projection using two weighted
integrals.

\subsubsection{Radiation-preserving projection}

Equation~\eqref{eq:lr-continuum-factorization} fixes the
spatial form of each reconstructed cut factor to be a
constant multiple of $f_{\rm in}$, but leaves its amplitude
undetermined. For the right factor, we additionally require
preservation of the fitted growing amplitude.
At fixed $\omega=-\ii\sigma$, define
\begin{align}
 \mathcal A_\infty[u]&:=\lim_{x\to+\infty}e^{-\sigma x}u(x),\nonumber\\
 \mathcal A_\infty[f_{\rm in}]&=A_g^{\rm in},\qquad
 \mathcal A_\infty[f_{\rm out}]=A_g^{\rm out},\nonumber\\
 \mathcal A_\infty[\widetilde g_d]&=\mathcal A_\infty[g_d]=0.
\end{align}
The corresponding continuum radiation density
is derived in Sec.~\ref{sec:lr-radiation}.

Using Eq.~\eqref{eq:lr-decaying-direction}, a homogeneous
fit to the numerical right factor takes the form
\begin{align}
 Y_{\rm fit}&=a_{\rm in}^Rf_{\rm in}+a_{\rm out}^Rf_{\rm out}\nonumber\\
 &=a_f^Rf_{\rm in}+a_d^R\widetilde g_d,\nonumber\\
 a_f^R&:=a_{\rm in}^R+\gamma a_{\rm out}^R,\qquad
 a_d^R:=a_{\rm out}^R.
\end{align}
Here $R$ labels the right factor, and lowercase $a$ denotes fitted
amplitudes rather than continuum connection coefficients $A$.
The pole indices $k,N$ are suppressed.
Since $\mathcal A_\infty[\widetilde g_d]=0$, the fit has radiation
amplitude
\begin{equation}
 \mathcal A_\infty[Y_{\rm fit}]
 =A_g^{\rm in}a_{\rm in}^R+A_g^{\rm out}a_{\rm out}^R
 =A_g^{\rm in}a_f^R.
 \label{eq:lr-right-growing-coefficient}
\end{equation}
For $A_g^{\rm in}\ne0$, the unique projection onto $f_{\rm in}$
that preserves this amplitude is $Y_{\rm proj}=a_f^Rf_{\rm in}$.
It removes $a_d^R\widetilde g_d$, not the physical decaying
component already contained in $a_f^Rf_{\rm in}$.
No QNM condition $A_d^{{\rm in},\pm}=0$ is imposed.

Radiation-amplitude preservation is an additional reconstruction
condition, not a consequence of continuum factorization alone.
It applies to the homogeneous fit, not directly to the raw field:
\begin{equation}
 e^{-\sigma x}\rvar^{\rm raw}
 =\frac{(1-z)^{-2\sigma}}{z}\,\tPhi_{k,N}(z)
\end{equation}
need not have a finite or accurate limit as $z\to0$ at finite $N$.
The physical accuracy of the retained amplitude must therefore
be tested independently.

\subsubsection{Two-window amplitude extraction}

We implement the radiation-preserving projection using two weighted integrals
of the original right polynomial:
\begin{equation}
 \underbrace{\begin{pmatrix}
 f_{\rm in}^{R,W_1}&f_{\rm out}^{R,W_1}\\
 f_{\rm in}^{R,W_2}&f_{\rm out}^{R,W_2}
 \end{pmatrix}}_{M_R}
 \begin{pmatrix}a_{\rm in}^R\\a_{\rm out}^R\end{pmatrix}
 =\begin{pmatrix}
 \tPhi_{k,N}^{W_1}\\\tPhi_{k,N}^{W_2}
 \end{pmatrix}.
 \label{eq:lr-right-moments}
\end{equation}
For a nonsingular fitting matrix $M_R$, these coefficients
match the two integrals, not the field pointwise.
Using $f_{\rm out}=\gamma f_{\rm in}+\widetilde g_d$, we write
\begin{align}
 \rvar^{\rm raw}_{k,N}
 &=a_{\rm in}^Rf_{\rm in}+a_{\rm out}^Rf_{\rm out}+E_R\nonumber\\
 &=a_f^Rf_{\rm in}+a_d^R\widetilde g_d+E_R,
\end{align}
where $E_R$ is the remainder of the homogeneous fit.
The right reconstruction is therefore
\begin{equation}
 \rvar^{\rm proj}_{k,N}(x)
 =a_f^Rf_{\rm in}(x,\omega_k).
 \label{eq:lr-right-projection}
\end{equation}
Equivalently, one can solve directly in the mixed basis
$\{f_{\rm in},\widetilde g_d\}$ using the same two integrals.
The complete $f_{\rm in}$ solution is retained, with the fitted
radiation amplitude preserved according to
Eq.~\eqref{eq:lr-right-growing-coefficient}.

The local residual analysis in Sec.~\ref{sec:lr-right-residual}
motivates the retained amplitude but does not, by itself, provide
an error bound for the two-window fit. Accuracy of the fitted
amplitudes and the reconstructed spectral weights is tested
independently. Reference-solution errors and numerical cancellation
require separate control; in particular, for fixed horizon-basis
coefficients, $\delta a_f^R=a_{\rm out}^R\delta\gamma$.

Since $\mathcal L_\omega E_R=\mathcal E_R$, where the raw right
residual $\mathcal E_R:=\mathcal L_\omega\rvar^{\rm raw}$ is analyzed
in Sec.~\ref{sec:lr-right-residual}, simply subtracting
$a_d^R\widetilde g_d$ leaves the off-grid remainder:
\begin{equation}
 \underbrace{\rvar^{\rm raw}-a_d^R\widetilde g_d}_{\mathclap{\rvar^{\rm sub}}}
 -\rvar^{\rm proj}=E_R.
 \label{eq:lr-right-subtraction-identity}
\end{equation}
The projection removes both the additional fitted direction
and this remainder. It restores the prescribed homogeneous
shape; the accuracy of its amplitude is tested by the
independent numerical comparisons.

\subsection{Continuous residual and sensitivity of the right amplitude}
\label{sec:lr-right-residual}

We next examine why the radiation-preserving
amplitude is less sensitive to certain effects
of the continuous collocation residual.

At a nonresonant cut frequency, sufficient horizon
regularity selects a multiple of $f_{\rm in}$ for
an exact homogeneous solution.
A finite Chebyshev eigenfunction, however, satisfies
the radial equation only at the collocation points.

Suppressing the pole indices, Eqs.~\eqref{eq:smooth-gauss-defect}
and \eqref{eq:operator-conjugation} give, for an exact
collocation eigenpair,
\begin{align}
 \mathcal L_\omega\rvar^{\rm raw}
 &=\mathcal E_R,\nonumber\\
 \mathcal E_R
 &=-(1-z)e^{\sigma h_0}
   \bigl[a_N+2(2z-1)a_{N+1}\bigr]
   \nonumber\\
 &\qquad\times T_N(2z-1).
 \label{eq:lr-right-alias-forcing}
\end{align}
Here $a_N$ and $a_{N+1}$ are the highest-degree
coefficients of the continuous polynomial residual.
An approximate eigenpair also contributes its
transformed interpolated nodal residual.
The forcing $\mathcal E_R$ is a discretization
residual, not a physical source.

With unit horizon normalizations,
$\mathcal W_x(f_{\rm in},f_{\rm out})=2\ii\omega$.
Define the local coefficients
\begin{align}
 \alpha_R(x)
 &=\frac{\mathcal W_x(\rvar^{\rm raw},f_{\rm out})}
         {2\ii\omega},\nonumber\\
 \beta_R(x)
 &=\frac{\mathcal W_x(f_{\rm in},\rvar^{\rm raw})}
         {2\ii\omega}.
 \label{eq:lr-right-local-amplitudes}
\end{align}
At every interior position, the raw field admits
the exact algebraic representations
\begin{align}
 \rvar^{\rm raw}
 &=\alpha_R(x)f_{\rm in}+\beta_R(x)f_{\rm out}\nonumber\\
 &=[\alpha_R(x)+\gamma\beta_R(x)]f_{\rm in}
   +\beta_R(x)\widetilde g_d.
\end{align}
Unlike the coefficients of a homogeneous solution,
these local coefficients need not be constant.

For any two sufficiently differentiable functions,
\begin{equation}
 \partial_x\mathcal W_x(u,v)
 =uv''-u''v
 =u\mathcal L_\omega v-v\mathcal L_\omega u.
\end{equation}
Since
$\mathcal L_\omega f_{\rm in}
=\mathcal L_\omega f_{\rm out}=0$,
the continuous residual gives
\begin{align}
 \partial_x\alpha_R
 &=-\frac{\mathcal E_Rf_{\rm out}}{2\ii\omega},
 \nonumber\\
 \partial_x\beta_R
 &=\frac{\mathcal E_Rf_{\rm in}}{2\ii\omega},
 \nonumber\\
 \partial_x(\alpha_R+\gamma\beta_R)
 &=-\frac{\mathcal E_R\widetilde g_d}{2\ii\omega}.
 \label{eq:lr-right-residual-transfer}
\end{align}
In particular,
\begin{equation}
 \frac{\partial_x(\alpha_R+\gamma\beta_R)}
      {\partial_x\alpha_R}
 =\frac{\widetilde g_d}{f_{\rm out}},
 \qquad \partial_x\alpha_R\ne0.
 \label{eq:lr-right-residual-ratio}
\end{equation}
Both coefficients respond to exactly the same
residual. Their different variations arise solely
from the solutions multiplying that residual.

At fixed $\sigma>0$, the asymptotic behaviors are
$\widetilde g_d=O(e^{-\sigma x})$ and
$f_{\rm out}\sim A_g^{\rm out}e^{\sigma x}$
for $A_g^{\rm out}\ne0$. Therefore,
\begin{equation}
 \frac{\widetilde g_d}{f_{\rm out}}
 =O(e^{-2\sigma x})\longrightarrow0,
 \qquad x\to+\infty.
\end{equation}
For fixed $N$, the polynomial part of
Eq.~\eqref{eq:lr-right-alias-forcing} is bounded
near $z=0$. Since $h_0-x\to0$,
$\mathcal E_R=O(e^{\sigma x})$, and hence
\begin{align}
 \mathcal E_R\widetilde g_d&=O(1),\nonumber\\
 \mathcal E_Rf_{\rm out}
 &=O(e^{2\sigma x}),
 \qquad x\to+\infty.
 \label{eq:lr-right-exponential-cancellation}
\end{align}
Thus the local coefficient associated with the
radiation-preserving projection avoids the
exponential amplification present in the
$f_{\rm out}$ transfer kernel.
The residual itself is unchanged.
These estimates are upper bounds; they neither
require the growing contribution to be nonzero
nor establish a small integrated amplitude error.

At low frequency and fixed interior radius, the
horizon-normalized static limits give
$f_{\rm out}=f_0+O(\sigma)$ and
$\widetilde g_d=-4\sigma q_0+o(\sigma)$, where
$f_0=rP_\ell(2r-1)$ and $q_0=rQ_\ell(2r-1)$.
Since $2\ii\omega=2\sigma$,
\begin{align}
 -\frac{f_{\rm out}}{2\ii\omega}
 &=-\frac{f_0}{2\sigma}+O(1),\nonumber\\
 -\frac{\widetilde g_d}{2\ii\omega}
 &=2q_0+o(1),\qquad \sigma\to0^+.
 \label{eq:lr-right-static-response}
\end{align}
Thus the transfer kernel for $\alpha_R$ grows as $1/\sigma$,
whereas that for $\alpha_R+\gamma\beta_R$ remains finite at
fixed interior radius. The expansion is not uniform as $z\to0$.

For an exact collocation polynomial and $0<\sigma<1/2$,
the horizon limits are $\alpha_R\to a_H^R$ and $\beta_R\to0$,
where $a_H^R=e^{2\sigma}\tPhi_{k,N}(1)$.
Integrating Eq.~\eqref{eq:lr-right-residual-transfer} gives
\begin{align}
 \alpha_R(x)-a_H^R
 &=-\frac{1}{2\ii\omega}
 \int_{-\infty}^{x}\mathcal E_R(s)f_{\rm out}(s)\,\dd s,
 \nonumber\\
 [\alpha_R+\gamma\beta_R](x)-a_H^R
 &=-\frac{1}{2\ii\omega}
 \int_{-\infty}^{x}\mathcal E_R(s)\widetilde g_d(s)\,\dd s.
 \label{eq:lr-right-horizon-integrals}
\end{align}
Outside the stated convergence range, the corresponding
identities use an interior reference point.

These identities describe local, position-dependent amplitudes,
not the constant coefficients obtained from the weighted fit in
Sec.~\ref{sec:lr-right}. Suppressing the response kernel does not
by itself bound the residual, the accumulated amplitude error,
or the conditioning of the window fit. Unlike the left-map agreement
in Sec.~\ref{sec:lr-left-duality}, this reduction in local
sensitivity comes from the boundary-solution structure of the
right residual transfer. The physical accuracy of the resulting
weights is tested independently below.

\subsection{Reconstruction of the spectral residues}
\label{sec:lr-residues}

Restoring the pole indices, the main left estimate
$a_{f,k,N}^{L,W_3}$ and the retained right amplitude $a_{f,k,N}^R$
now determine both spatial factors:
\begin{align}
 \Lambda^{\rm proj}_{k,N}(x')&=a_{f,k,N}^{L,W_3}f_{\rm in}(x',\omega_k),\nonumber\\
 \rvar^{\rm proj}_{k,N}(x)&=a_{f,k,N}^Rf_{\rm in}(x,\omega_k).
\end{align}
Substitution into the physical residue formula gives
\begin{align}
\RR^{\rm LR}_{k,N}(x,x')
&=-\ii\,\rvar^{\rm proj}_{k,N}(x)
       \Lambda^{\rm proj}_{k,N}(x') \nonumber\\
&=-\ii a_{f,k,N}^{L,W_3}a_{f,k,N}^R
 f_{\rm in}(x,\omega_k)f_{\rm in}(x',\omega_k).
\label{eq:lr-main-mass}
\end{align}
To distinguish the effects of the two projections, the comparison also uses
\begin{align}
 \text{Raw:}\qquad
 &-\ii\rvar^{\rm raw}(x)\Lambda^{\rm raw}(x'),\nonumber\\
 \text{Left only:}\qquad
 &-\ii\rvar^{\rm raw}(x)a_f^{L,W_3}f_{\rm in}(x'),\nonumber\\
 \text{Right only:}\qquad
 &-\ii a_f^Rf_{\rm in}(x)\Lambda^{\rm raw}(x').
\end{align}
This factorial comparison assigns changes to the two corrections
separately. Rescaling an original
eigenpair as $\mathbf C_k\to a\mathbf C_k$ and
$\mathbf U_k^\dagger\to a^{-1}\mathbf U_k^\dagger$ leaves
Eq.~\eqref{eq:lr-main-mass} unchanged. A nonzero rescaling of any boundary solution also cancels between its fitted coefficient and spatial value.
The boundary solutions enforce the continuum spatial structure,
but both scalar amplitudes in Eq.~\eqref{eq:lr-main-mass} are
measurements of the original eigenvectors. In contrast to a direct
continuum Wronskian calculation of $C_\ell$, no continuum cut
amplitude enters the reconstructed mass. This complements the direct
Smooth6 recovery, which does not construct boundary solutions at all.
Neither method fits an expected exponent. The original pole frequencies and biorthogonal normalization are retained.
We next apply this same two-point reconstruction to the radiation field
at future null infinity. Numerical residual tests and the optional
interpolation of reference coefficients are described in
Sec.~\ref{sec:lr-diagnostics}.

\subsection{Radiation-field normalization and the null-infinity mass}
\label{sec:lr-radiation}
We now extend the reconstructed spectral measure
from fixed-radius observations to future null infinity.
To this end, we derive the radiation-field normalization,
determine its asymptotic amplitude through the Wronskian,
and construct the corresponding spectral masses using
the same left and right amplitudes.

\subsubsection{Radiation field at fixed retarded time}

The LR reconstruction in Eq.~\eqref{eq:lr-main-mass} provides a
boundary-conditioned two-point spectral mass at fixed observation
and source positions. Its spatial factors are solutions of the continuous radial
equation, so the same reconstruction also defines a radiation-field
mass at future null infinity, $\mathcal I^+$. No extrapolation of
the finite-degree right eigenfunction to $z=0$ is required.

Recall the scalar separation in Sec.~\ref{sec:physical},
$\Psi=e^{-\ii\omega t}f_{\rm in}(x,\omega)Y_{\ell m}/r$
for the horizon-ingoing radial solution. The radial factor $1/r$
has already been removed in the physical field $f_{\rm in}$.
To observe the outgoing radiation, introduce the retarded time
$u=t-x$ and write $t=u+x$. The same separated radial field becomes
\begin{align}
 e^{-\ii\omega t}f_{\rm in}(x,\omega)
 =e^{-\ii\omega u}
   \left[e^{-\ii\omega x}f_{\rm in}(x,\omega)\right].
\end{align}
The quantity in brackets is the spatial amplitude when the time
dependence is expressed in terms of $u$. Accordingly, at any finite
radius we define
\begin{equation}
 f_{\rm rad}(r,\omega)
 :=e^{-\ii\omega x(r)}f_{\rm in}(r,\omega).
 \label{eq:lr-radiation-factor}
\end{equation}
This is a change from the fixed-$t$ radial amplitude to the
fixed-$u$ radiation amplitude; it is not a second boundary condition
on $f_{\rm in}$. The observation coordinate is transformed, while
the source point $x'$ remains fixed. For a cut frequency
$\omega=-\ii\sigma$, the multiplying factor is $e^{-\sigma x}$.

\subsubsection{Growing amplitude and its Wronskian normalization}

To determine the radiation limit, we use the
connection formula in Eq.~\eqref{eq:lr-physical-infinity-mixture}
and the unit-normalized asymptotic behaviors
$g_\pm\sim e^{\sigma x}$ and $g_d\sim e^{-\sigma x}$.
Multiplication by the radiation factor gives
\begin{align}
 e^{-\sigma x}f_{\rm in}
 &=A_g^{\rm in}\bigl(e^{-\sigma x}g_\pm\bigr)
   +A_d^{{\rm in},\pm}\bigl(e^{-\sigma x}g_d\bigr),\nonumber\\
 e^{-\sigma x}g_\pm&\longrightarrow1,\qquad
 e^{-\sigma x}g_d\longrightarrow0.
\end{align}
Thus the radiation limit is the \emph{absolute growing coefficient}
of the horizon-ingoing solution,
\begin{equation}
 \lim_{r\to\infty}f_{\rm rad}(r,-\ii\sigma)
 =A_g^{\rm in}(\sigma).
\end{equation}
This limit is taken at fixed $\sigma>0$; it does not assert
uniformity as $\sigma\to0^+$.

The coefficient can be obtained at a finite matching point by a
Wronskian. Since the physical radial equation contains no first
$x$ derivative, $\mathcal W_x$ is independent of $x$ for any pair
of exact homogeneous solutions. The infinity normalizations above
give
\begin{align}
 \mathcal W_x(g_\pm,g_d)
 &\longrightarrow
 e^{\sigma x}(-\sigma e^{-\sigma x})
 -(\sigma e^{\sigma x})e^{-\sigma x}\nonumber\\
 &=-2\sigma.
\end{align}
By linearity and $\mathcal W_x(g_d,g_d)=0$,
\begin{align}
 \mathcal W_x(f_{\rm in},g_d)
 &=A_g^{\rm in}\mathcal W_x(g_\pm,g_d)\nonumber\\
 &=-2\sigma A_g^{\rm in}.
\end{align}

The growing amplitude at infinity can therefore be expressed
either through the Wronskian or as the radiation-field limit:
\begin{equation}
 \begin{aligned}
 A_g^{\rm in}(\sigma)
 &=-\frac{\mathcal W_x(f_{\rm in},g_d)}{2\sigma}\\
 &=\lim_{r\to\infty}
 e^{-\sigma x(r)}f_{\rm in}(r,-\ii\sigma).
 \end{aligned}
 \label{eq:lr-null-amplitude}
\end{equation}
The factor $-2\sigma$ follows from the unit normalization
of the leading exponential terms at infinity.

We evaluate $A_g^{\rm in}$ using the boundary
solutions constructed in Sec.~\ref{sec:lr-gamma}.
To control exponentially large or small values
during numerical continuation, the solutions may
be rescaled. For example, writing
$g_d(x)=e^{-\sigma x}h_d(x)$ gives
\begin{equation}
 \begin{aligned}
 \mathcal W_x(f_{\rm in},g_d)\big|_{x_m}
 =e^{-\sigma x_m}\bigl[
 f_{\rm in}(h_d'-\sigma h_d)
 -f_{\rm in}'h_d\bigr]_{x_m}.
 \end{aligned}
\end{equation}
The exponential factors introduced by such rescalings
are retained when evaluating the absolute amplitude.

This Wronskian-based procedure does not require
closed-form radial solutions and can also be applied
to numerically specified radial potentials, provided
the relevant asymptotic boundary conditions and
normalizations are available.

\subsubsection{Radiation-normalized spectral masses and asymptotic limits}

Apply the factor in Eq.~\eqref{eq:lr-radiation-factor} to the
observation coordinate of each reconstructed pole mass in
Eq.~\eqref{eq:lr-main-mass}. At finite radius this gives
\begin{equation}
 \begin{aligned}
 \RR^{\rm rad,LR}_{k,N}(r;x')
 &:=e^{-\ii\omega_k x(r)}
    \RR^{\rm LR}_{k,N}(x(r),x')\\
 &=-\ii a_{f,k,N}^{L,W_3}a_{f,k,N}^R
   f_{\rm rad}(r,\omega_k)
   f_{\rm in}(x',\omega_k).
 \end{aligned}
 \label{eq:lr-finite-radiation-mass}
\end{equation}
The right and left amplitudes have already been determined from
the original eigenvectors. Taking the observation point to
$\mathcal I^+$ at each fixed pole frequency therefore yields
\begin{equation}
 \RR^{\mathcal I^+}_{k,N}(x')
 =-\ii a_{f,k,N}^{L,W_3}a_{f,k,N}^R
   A_g^{\rm in}(\sigma_{k,N})
   f_{\rm in}(x',\omega_k).
 \label{eq:lr-null-mass}
\end{equation}
Thus the fixed-radius and direct-null masses use the same pole
frequencies, source normalization, and biorthogonal amplitude
measurements; only the observation factor changes. In particular,
the source point is not moved to infinity, and no expected Price
exponent or continuum cut amplitude is inserted.

The corresponding continuum radiation density follows by applying
the same observation-point limit to
Eq.~\eqref{eq:lr-continuum-factorization}:
\begin{equation}
 \rho_\ell^{\mathcal I^+}(\sigma;x')
 =C_\ell(\sigma)A_g^{\rm in}(\sigma)
   f_{\rm in}(x',-\ii\sigma).
 \label{eq:lr-continuum-null}
\end{equation}
Here $C_\ell$ is the continuum coefficient defined by
Eq.~\eqref{eq:lr-continuum-coefficient}. It provides an independent
normalization reference for the radiation-field reconstruction,
not an input to its spectral masses.

For a pole sum at fixed radius, the time factor changes according
to $e^{-\sigma_k t}=e^{-\sigma_k u}e^{-\sigma_k x(r)}$.
The radiation factor must therefore be included \emph{pole by pole}
before summing in $u$, or before forming radiation spectral densities
and logarithmic slopes. The fixed-radius and null-infinity limits
probe different low-frequency regimes. For the scalar Schwarzschild
problem their known reference powers are
\begin{align}
 \rho_\ell(\sigma;x,x')&\propto\sigma^{2\ell+2}
   &&\text{(fixed $x,x'$)},\nonumber\\
 \rho_\ell^{\mathcal I^+}(\sigma;x')&\propto\sigma^{\ell+1}
   &&\text{(fixed $x'$)}.
\end{align}
Their Laplace transforms have respective late-time powers
$t^{-(2\ell+3)}$ and $u^{-(\ell+2)}$, when the corresponding
leading coefficients are nonzero. These exponents are theoretical
references, not inputs to either residue reconstruction.

The operation $r\to\infty$ at fixed retarded time is distinct from
the late-time limit at fixed radius, and the limits need not
commute. At finite frequency, varying $\sigma r$ probes the
spatial approach to the radiation regime; time-domain sums can
instead be compared using $u/r$. Neither comparison alone
establishes a uniform interchange of the low-frequency,
large-radius, and late-time limits. Their numerical behavior is examined in Sec.~\ref{sec:radiation}
after the spectral-density comparisons, while the corresponding
Green-function tests are presented in Sec.~\ref{sec:green}.

\begin{table}[htbp]
\centering

\caption{Number of retained poles and minimum positive
decay rates for $\ell=0$ and $6$ at five spectral resolutions.
Pole counts include frequencies $0<\sigma_{k,N}<6$.
For $\ell=1,\ldots,5$, only $N=500$ is used, with
111, 111, 110, 109, and 109 retained poles, respectively.}

\label{tab:lr-coverage}
\begin{tabular}{r rr rr}
\toprule
& \multicolumn{2}{c}{$\ell=0$}
& \multicolumn{2}{c}{$\ell=6$} \\
\cmidrule(lr){2-3}\cmidrule(lr){4-5}
$N$ & Poles & $\sigma_{\min}$ & Poles & $\sigma_{\min}$ \\
\midrule
100 & 32 & $3.880\times10^{-4}$ & 30 & $1.059\times10^{-3}$ \\
200 & 56 & $9.699\times10^{-5}$ & 53 & $2.648\times10^{-4}$ \\
300 & 76 & $4.311\times10^{-5}$ & 73 & $1.177\times10^{-4}$ \\
400 & 94 & $2.425\times10^{-5}$ & 91 & $6.620\times10^{-5}$ \\
500 & 111 & $1.552\times10^{-5}$ & 108 & $4.237\times10^{-5}$ \\
\bottomrule
\end{tabular}
\end{table}

\newpage

\section{Numerical setup and validation}
\label{sec:numerics}
The central numerical question is whether the
spectral weights extracted from the original
pseudospectral eigenpairs recover the physically
normalized continuum branch-cut measure.
To address this question, we establish a validation
framework at three complementary levels:
spatial consistency with the continuous radial
equation, numerical stability under refinement,
and quantitative agreement with the independent
continuum spectral density in both amplitude and
phase.
We also establish criteria for identifying stable
spectral plateaus independently of the theoretical
Price-law exponents.

The final subsection applies these diagnostics to the
unfiltered data, establishing the baseline for the
reconstruction results that follow.

\subsection{Data, boundary solutions, and continuum reference}

We use scalar Schwarzschild eigenpairs with $2M=1$.
Kernel results use $z'=0.9$, with $z=0.2$ at fixed radius.
Figure~\ref{fig:poles} shows the pole distributions for all
35 combinations of $\ell=0,\ldots,6$ and
$N=100,200,300,400,500$.
For the LR reconstruction, we use all five resolutions for
$\ell=0,6$ and $N=500$ for $\ell=1,\ldots,5$.
Table~\ref{tab:lr-coverage} lists the retained pole counts
and minimum decay rates for the two resolution sequences.
Altogether, these 15 datasets contain 1274 reconstructed
residues with $0<\sigma_{k,N}<6$.
The original pole frequencies and biorthogonal normalization
are preserved. The eigenpairs are computed with Mathematica's
\texttt{Eigensystem}, using matrix precision $P_s=N$ digits.
We retain damped frequencies satisfying
$|\operatorname{Re}\omega|\leq10^{-30}$.
Biorthogonal normalization and companion-block consistency
are checked to $10^{-10}$.

The basis-transformation coefficient $\gamma$ is evaluated using the Wronskian
method described in Sec.~\ref{sec:lr-gamma},
with boundary solutions computed from local series expansions
followed by numerical continuation.
The equivalent horizon-ratio method provides an independent
check of $\gamma$, while the radiation-field normalization
at null infinity is determined using
Eq.~\eqref{eq:lr-null-amplitude}.

For LR, the nominal boundary and eigenvector-moment
precisions are $\min(75,\lfloor P_k\rfloor-10)$ and
$\min(200,\lfloor P_k\rfloor-10)$ decimal digits,
where $P_k$ is the minimum stored precision of the
frequency and both eigenvector coefficient blocks.
Boundary continuation uses 40 additional guard digits.
The base calculation uses 180-term horizon expansions
and quadrature orders 96 and 128.
At pole ranks $k=1,9,17,\ldots$ and the last retained pole,
we add 20 digits, use 220 terms and quadrature orders
128 and 160, and require relative complex-mass changes
no greater than $10^{-8}$.
Quadrature and radial-equation tolerances are
$10^{-8}$ and $10^{-10}$, respectively, and retained
masses must carry at least 20 precision digits.
Eigenvector moments use analytic Chebyshev integrals.
Boundary coefficients are computed directly at every
retained pole.

We independently evaluate $C_\ell(\sigma)$ from
Eq.~\eqref{eq:lr-continuum-coefficient}.
The unit-normalized outgoing expansion is initialized
at negative $z$, where $e^{\sigma x}$ decays, and
continued by local Taylor expansions above and below
$z=0$ to obtain $g_\pm$.
The horizon-ingoing solution follows from its Frobenius
expansion.
Checks at 180 and 210 digits vary the starting points,
expansion orders, contours, and matching points
($z_m=1/2,1/5$).
We require relative refinement differences below
$10^{-15}$ for $C_\ell$ and the density, normalized
radial-equation residuals below $10^{-16}$, and
consistent complex conjugacy. All reference evaluations passed these checks.
No discrete eigenvectors, reconstructed amplitudes,
or assumed tail exponent enter this
calculation~\cite{Leaver1986,Casals2013,Casals2015}.

\subsection{Residuals and interpolation tests}
\label{sec:lr-diagnostics}

\begin{figure*}[tp]
\centering
\includegraphics[width=0.98\textwidth]{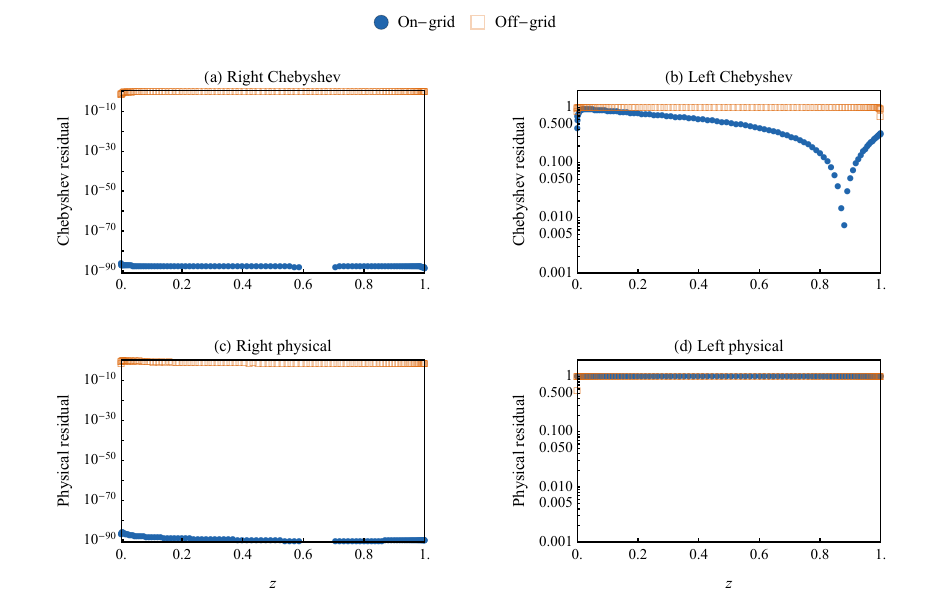}
\caption{On-grid and off-grid residuals from the original
eigenvectors at the first nonzero imaginary-axis pole
for $\ell=0$ and $N=100$.
Panels (a) and (b) show the normalized Chebyshev residuals,
while panels (c) and (d) show the corresponding physical
residuals. Filled circles and open squares denote
collocation and interlaced points, respectively.
Numerically zero residuals are omitted from the
logarithmic plots.
For the right eigenfunction, on-grid residuals are much
smaller than off-grid values, whereas the physical
left residual remains near unity in both cases.
These results show that satisfying the discrete eigenvalue
equations does not necessarily ensure that the reconstructed
spatial factors satisfy the continuous homogeneous
radial equation.}
\label{fig:raw-residual}
\end{figure*}

We evaluate the spatial consistency of the raw and reconstructed
radial functions using the pointwise off-grid residual
\begin{equation}
 \epsilon[y](z)=
 \frac{|y_{,xx}+(\omega_k^2-V)y|}
 {|y_{,xx}|+|(\omega_k^2-V)y|}.
 \label{eq:lr-point-residual}
\end{equation}
The residuals are evaluated at selected finite radial positions.
For the raw functions, derivatives are computed directly from
the stored Chebyshev representation and its physical dressing;
for the projected functions, they are obtained from independently
continued boundary solutions. The radial equation is not used
to replace the second derivatives in this test.
Since the projected functions are constructed from homogeneous
solutions, their small residuals confirm spatial consistency
but do not independently validate the reconstructed amplitudes.
The latter are tested through comparisons with the continuum
spectral density and Green-function integrals.

An optional interpolation of the boundary-response
coefficients was also tested against directly computed
ODE solutions, but is not used in the reported LR
calculations. Interpolation of the reconstructed spectral
densities and slopes is used only for common-frequency
comparisons, leaving the original pole masses unchanged.

\subsection{Spectral slopes and common-frequency comparisons}
\label{sec:lr-slopes}

\begin{figure*}[tp]
\centering
\includegraphics[width=1.0\textwidth]{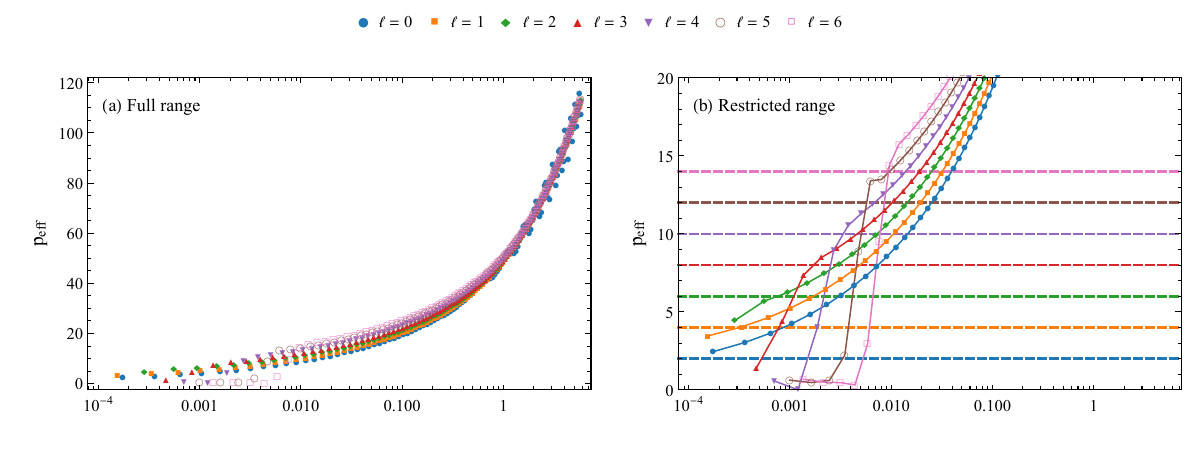}
\caption{Fixed-radius logarithmic spectral slopes obtained
directly from the original eigenpairs for $\ell=0,\ldots,6$
at $N=500$ and $(z,z')=(0.2,0.9)$.
Panel (a) shows the full range of the computed slopes,
while panel (b) restricts the vertical range to
$0\leq p_{\rm eff}\leq20$.
Colors and markers distinguish the multipoles.
The colored horizontal dashed lines in panel (b)
indicate the analytically predicted fixed-radius
spectral powers $2\ell+2$.
All computed slopes are shown regardless of the phase
test in Eq.~\eqref{eq:lr-phase-criterion}.
Most slope estimates in the low-frequency region
fail this test.}
\label{fig:raw-slopes}
\end{figure*}

The discrete spectral density is defined by
Eq.~\eqref{eq:discrete-density}, using the centered cell width
\begin{equation}
 \Delta_{k,N}
 =\frac{\sigma_{k+1,N}-\sigma_{k-1,N}}{2}.
 \label{eq:lr-width}
\end{equation}
Cell widths are determined from the full positive-axis pole
sequence before imposing the frequency cutoff.
The first and last poles lack centered widths and are
excluded from density estimates; three-pole slopes thus
exclude the first and last two poles.
All retained pole masses remain in the Green-function sums,
and the density retains its complex phase.

To characterize the local spectral scaling, we estimate
the logarithmic magnitude slope
\begin{equation}
 p_{\rm mag}(\sigma)=
 \frac{d\log|\rho_{\ell,N}(\sigma)|}
 {d\log\sigma},
 \label{eq:lr-slope}
\end{equation}
where the reconstruction superscript is suppressed.
The same estimator is used for raw, Smooth6, and
boundary-reconstructed densities.
At each interior pole, the slope is estimated by
differentiating a quadratic interpolant through three
adjacent nonzero log-density samples, accounting for
their nonuniform spacing in $\log\sigma$.
We denote its phase-admissible values by
$p_{\rm eff}=p_{\rm mag}$.

To test the phase continuity of the complex
spectral density, we require
\begin{equation}
\left|\arg\left(
\frac{\rho_{j+1,N}}{\rho_{j,N}}
\right)\right|\leq 0.1
\label{eq:lr-phase-criterion}
\end{equation}
for each adjacent pair in a three-pole stencil.
A local slope is accepted only when both
adjacent pairs satisfy this criterion and
all three poles are valid and consecutive.
This tests the local phase continuity of the
discrete spectral density, rather than its
phase agreement with the continuum reference.

Accepted slopes are linearly interpolated in
$\log\sigma$ for comparisons at common frequencies,
with adjacent two-point secant slopes providing
an independent consistency check. When rejected values
are retained in a diagnostic plot, they represent
magnitude slopes only; the caption or line style
identifies this convention.

For common-frequency comparisons of the complex density,
we interpolate its logarithmic amplitude and unwrapped
phase locally. Quadratic and linear interpolations are
compared to examine sensitivity. This enables direct
comparisons of both amplitude and phase with the
independently computed continuum reference.

\subsection{Identification of stable spectral plateaus}

Stable intervals are selected independently of the
predicted Price-law exponents.
We require at least four neighboring-pole slopes and
four common-frequency probes, spanning a frequency
ratio of at least two, with a slope range at most $0.05$.
Stability is tested against two-point secant slopes,
interpolation methods, reconstruction windows, and cutoffs.
The all-multipole plateau survey uses $N=500$;
resolution dependence is examined separately for
$\ell=0,6$.

We select the widest eligible frequency interval
$[\sigma_a,\sigma_b]$ in logarithmic scale
and take its median slope $\widehat p$.
The uncertainty $\delta p$ reflects the largest
variation under numerical consistency tests,
measuring systematic sensitivity rather than
statistical confidence.

Finally, the reconstructed complex density is compared
with the independent continuum reference at the
endpoints and geometric midpoint of each plateau.
These comparisons test the spectral-weight accuracy
at sampled frequencies, without implying a uniform
error bound.

\subsection{Residuals and spectral slopes of the original eigenpairs}
\label{sec:raw-diagnostics}

Before examining the reconstructed spectral densities,
we investigate the spatial and spectral properties
obtained directly from the original eigenpairs.
Figure~\ref{fig:raw-residual} shows the Chebyshev-space
and physical residuals for the first nonzero imaginary-axis pole
at $\ell=0$ and $N=100$.
In the Chebyshev representation, we evaluate
$Q\tPhi_{k,N}$ for the right factor and
$Q^{\rm T}[(w_C/\beta_2)\widetilde{\Lambda}_{k,N}]$
for the left factor, where $Q^{\rm T}$ denotes the
bilinear formal transpose of $Q$.
Each residual is normalized by the sum of the absolute
values of its differential terms, following the same
prescription as Eq.~\eqref{eq:lr-point-residual}.
The residuals are evaluated at the Chebyshev--Gauss nodes
and at the interlaced interior points
$z_j=[1-\cos(j\pi/N)]/2$, $j=1,\ldots,N-1$.

The right residuals at the collocation points are many
orders of magnitude smaller than those between them,
consistent with the Gauss-aliasing mechanism described
in Sec.~\ref{sec:smooth}.
In contrast, the physical left residual remains near
unity both on and off the grid.
These results demonstrate that the spatial factors
constructed directly from the original eigenvectors
need not accurately satisfy the continuous radial
equation, even when the discrete eigenvalue equations
are satisfied.

Figure~\ref{fig:raw-slopes} shows the fixed-radius
magnitude slopes obtained from the original eigenpairs
at $N=500$ for $\ell=0,\ldots,6$.
The two panels display the same data over different
ordinate ranges.
The initially smooth frequency dependence becomes
increasingly irregular as $\ell$ increases.
Although the slopes pass through the expected
values $2\ell+2$ at certain frequencies, they do not
exhibit stable, phase-admissible low-frequency plateaus.

Together with the finite-resolution effects discussed
in the preceding sections, including Gauss aliasing,
endpoint leakage, and departures from the physical
boundary-solution structure, these numerical results
motivate the two complementary reconstruction approaches.
We first examine the effectiveness of smooth coefficient
filtering and subsequently investigate the reconstruction
based on physical boundary solutions.

\begin{figure*}[tp]
\centering
\includegraphics[width=1.0\textwidth]{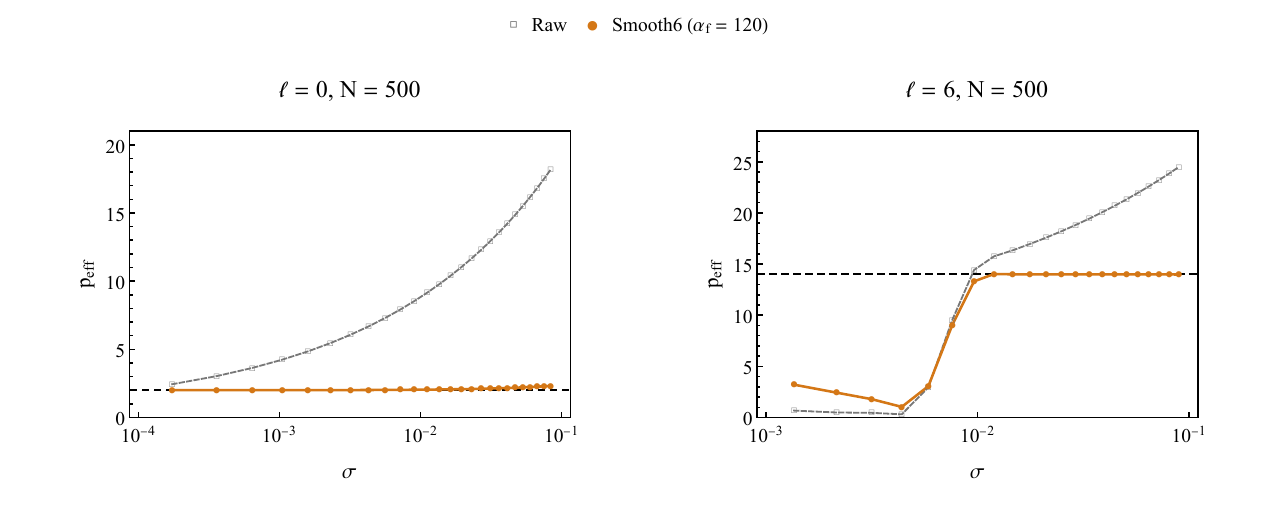}
\caption{Direct comparison of logarithmic spectral slopes
from the original eigenpairs (Raw) and Smooth6, overlaid
at $N=500$ and $(z,z')=(0.2,0.9)$ for $\ell=0$ (left)
and $\ell=6$ (right).
Gray open squares represent Raw, while orange filled
circles represent Smooth6 with $\alpha_{\rm f}=120$.
The black horizontal dashed lines indicate the
analytically predicted fixed-radius spectral powers
$2\ell+2$.
All slopes are shown regardless of phase admissibility.
The comparison highlights the substantial raw variations
and the broad frequency interval over which Smooth6
recovers the expected spectral scaling.}
\label{fig:smooth-slopes}
\end{figure*}
\begin{figure*}[tp]
\centering
\includegraphics[width=1.0\textwidth,height=0.60\textheight,keepaspectratio]{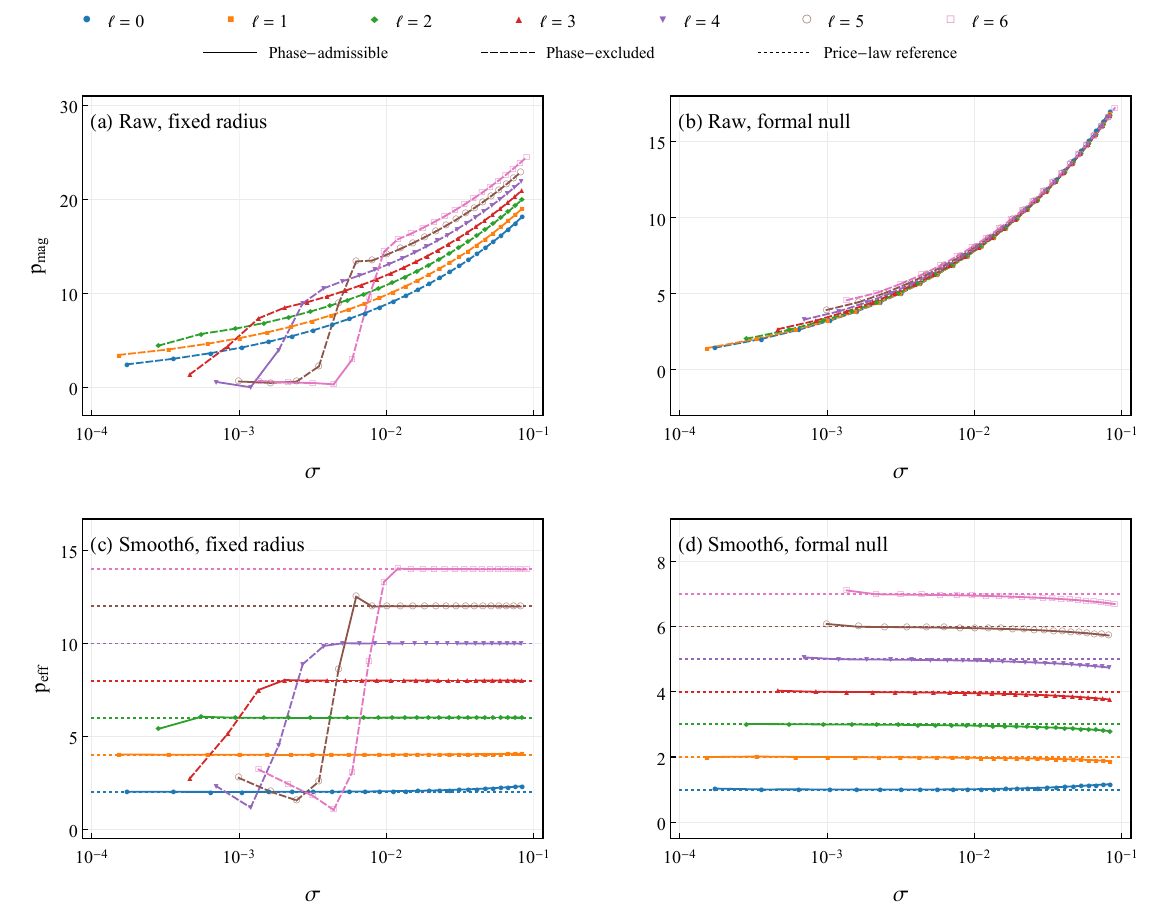}

\caption{Fixed-radius and formal-null spectral slopes
obtained from the original eigenpairs (upper row)
and the Smooth6 reconstruction (lower row) for
$\ell=0,\ldots,6$ at $N=500$.
The left panels correspond to fixed-radius observations
at $(z,z')=(0.2,0.9)$, while the right panels correspond
to formal-null observations at $z'=0.9$, using the
endpoint derivative defined in Sec.~\ref{sec:smooth-null}.
Smooth6 uses $\alpha_{\rm f}=120$.
Colors and markers distinguish the multipoles.
Solid and dashed segments indicate slopes accepted
and rejected by the phase test, respectively.
The colored horizontal dotted lines in panels (c)
and (d) indicate the analytically predicted spectral
powers $2\ell+2$ and $\ell+1$, respectively.
Smooth6 substantially improves phase consistency
and recovers the expected spectral scaling.
At lower frequencies, its curves depart from this
scaling in phase-rejected (dashed) segments.
The breakdown occurs at frequencies comparable
to those of the raw results for each $\ell$.}
\label{fig:smooth-all-ell}
\end{figure*}

\section{Reconstructed spectral densities and Price-law scaling}
\label{sec:results}

\begin{figure*}[tp]
\centering
\includegraphics[width=1.0\textwidth]{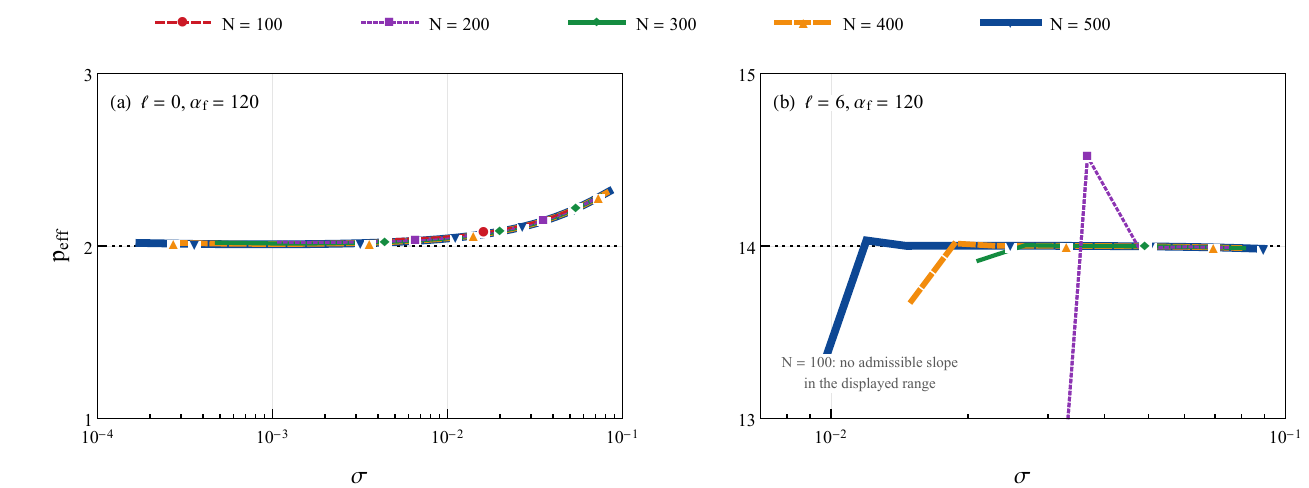}
\caption{Resolution dependence of the fixed-radius
Smooth6 spectral slopes for (a) $\ell=0$ and
(b) $\ell=6$, with $\alpha_{\rm f}=120$ and
$(z,z')=(0.2,0.9)$. Colors and markers distinguish
$N=100,200,300,400,500$ as indicated in the legend.
Only phase-admissible slopes are shown, with lines
connecting consecutive accepted poles.
Horizontal dotted lines mark $2\ell+2=2$ and $14$.
The displayed frequency ranges begin at $10^{-4}$ in
(a) and $7\times10^{-3}$ in (b), and end at $10^{-1}$.
The $\ell=0$ curves nearly coincide. For $\ell=6$,
increasing resolution extends the accepted range toward
lower frequencies; no phase-admissible $N=100$ slope
lies in the displayed range.}
\label{fig:smooth-resolution}
\end{figure*}

The numerical diagnostics and raw baseline
in Sec.~\ref{sec:numerics} provide the basis for
evaluating the two complementary reconstructions.
We first compare Smooth6 with the raw eigenpairs,
examining spectral slopes, spatial consistency,
and resolution and filter-strength dependence.
We then examine the separate left and right corrections,
compare the reconstructed complex densities with
the continuum reference, and recover the fixed-radius
and null-infinity Price-law powers.
Together, these results show how both
reconstructions recover the spectral information
encoded in the original pseudospectral eigenpairs.

\subsection{Direct spectral recovery with Smooth6}
\label{sec:smooth-benchmark}

We compare the raw and Smooth6 reconstructions using
the same original eigenpairs at $N=500$ and
$(z,z')=(0.2,0.9)$. The comparison covers
$0<\sigma<0.1$, with local slopes evaluated from
the discrete spectral densities without frequency averaging.
Figure~\ref{fig:smooth-slopes} shows the magnitude slopes
for $\ell=0$ and $6$, including values rejected by
the phase test. This allows the effect of filtering
to be examined independently of phase-based selection.

\begin{table}[htbp]
\centering
\caption{Smooth6 local powers and absolute continuum
agreement at $N=500$, $\alpha_{\rm f}=120$,
$z=0.2$, and $z'=0.9$. The unfitted complex-density
error is $\epsilon_\rho=|\rho_N-\rho_{\rm cont}|/
|\rho_{\rm cont}|$.
Powers use the phase-admissible slopes of
Sec.~\ref{sec:lr-slopes}; densities use its local
quadratic interpolation and linear companion.
Dashes indicate that no phase-admissible comparison
is reported. The remaining entries satisfy the
phase criterion (0.1 rad) and the interpolation
criterion (1\% relative difference).}
\label{tab:smooth-continuum}
\begin{tabular}{ccrc}
\toprule
$\ell$ & $\sigma$ & $p_{\rm eff}$ & $\epsilon_\rho$\\
\midrule
0 & 0.005 & 2.023507 & $2.676\times10^{-3}$\\
0 & 0.020 & 2.084056 & $1.059\times10^{-3}$\\
0 & 0.050 & 2.201422 & $6.198\times10^{-4}$\\
\midrule
6 & 0.005 & \multicolumn{1}{c}{---} & ---\\
6 & 0.020 & 14.001779 & $1.027\times10^{-3}$\\
6 & 0.050 & 13.997642 & $5.714\times10^{-4}$\\
\bottomrule
\end{tabular}
\end{table}

\begin{figure*}[p]
\centering
\includegraphics[width=1.0\textwidth,height=0.46\textheight,keepaspectratio]{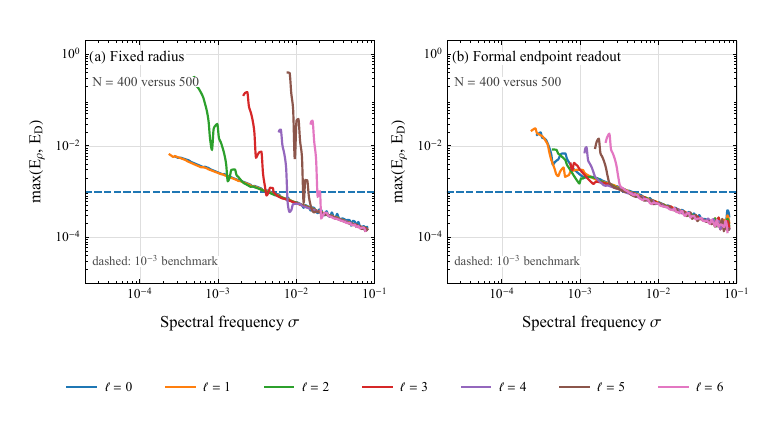}
\caption{Complex resolution differences for Smooth6 at
$N=400,500$ and $\alpha_{\rm f}=120$.
The ordinate is $\max(E_\rho,E_D)$, with
$E_X=|X_{500}-X_{400}|/\max(|X_{500}|,|X_{400}|)$
and $D=\rho\kappa$. Here $\kappa$ interpolates the
discrete derivative of $\log\rho$ with respect to
$\log\sigma$; it is not obtained by differentiating
the density interpolant.
Panels use $z=0.2$ and the formal endpoint, with $z'=0.9$. Curves are restricted to common local support,
and the dashed $10^{-3}$ line is a reference level.}
\label{fig:smooth-sigma-resolution}
\end{figure*}

For $\ell=0$, Smooth6 recovers a slope close to the
fixed-radius reference $2\ell+2=2$ at low frequencies.
For $\ell=6$, Smooth6 recovers a plateau near the
fixed-radius spectral power $2\ell+2=14$ over
approximately $0.015\lesssim\sigma\lesssim0.08$,
corresponding to the expected temporal decay
$t^{-15}$. In contrast, the raw slopes exhibit
substantial variations, particularly at higher
multipoles, without a comparably extended plateau.

Since Smooth6 acts directly on the source-side
Chebyshev coefficients without using continuum
boundary solutions, this comparison demonstrates
that regularizing the finite point-source representation
can recover the expected spectral scaling from the
original eigenpairs.

\begin{figure*}[tp]
\centering
\includegraphics[width=0.98\textwidth]{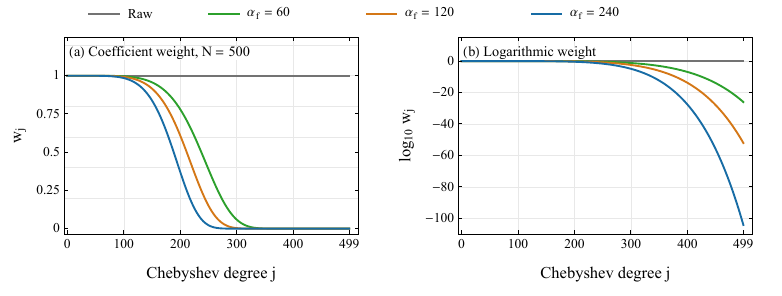}

\par\vspace{3pt}

\includegraphics[width=0.98\textwidth]{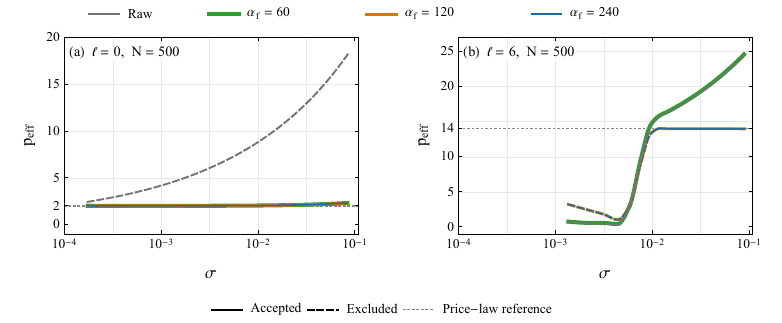}
\caption{Filter-strength dependence at $N=500$.
Upper: Smooth6 coefficient weights
$F_{N,j}=\exp[-\alpha_{\rm f}(j/(N-1))^6]$ for
$\alpha_{\rm f}=60,120,240$, on linear and logarithmic
scales; the raw reconstruction has $F_{N,j}=1$.
Lower: the corresponding fixed-radius spectral slopes
for $\ell=0,6$ at $(z,z')=(0.2,0.9)$.
Solid and dashed segments distinguish phase-admissible
and excluded slope estimates.
Dotted lines mark the predicted fixed-radius
spectral powers $p=2\ell+2$, namely $2$ and $14$.
Only the source-side Chebyshev coefficients are filtered.}
\label{fig:smooth-alpha}
\vspace{5pt}
\end{figure*}

The agreement is not restricted to the exponent.
Table~\ref{tab:smooth-continuum} compares Smooth6 with the
independent continuum discontinuity, including its absolute
normalization. At $(\ell,\sigma)=(6,0.02)$, Smooth6 gives
$p_{\rm eff}=14.001779$ and a complex relative density error
$1.027\times10^{-3}$. At $\sigma=0.05$, the error is
$5.714\times10^{-4}$.
At $\sigma=0.005$, the Smooth6 slope is rejected by the
phase test, indicating a limit of its resolved
low-frequency support. The finite-frequency drift for
$\ell=0$ is retained rather than removed by forcing
the slope to its asymptotic reference.

\begin{table}[htbp]
\centering
\footnotesize
\setlength{\tabcolsep}{2.6pt}
\renewcommand{\arraystretch}{1.10}
\caption{Raw and Smooth6 spectral slopes at $N=500$,
$\sigma=0.020$, and $\ell=0,\ldots,6$.
The fixed-radius observation uses $(z,z')=(0.2,0.9)$,
while the formal-endpoint slopes are computed using
Eq.~\eqref{eq:smooth-formal-null-mass} at $z'=0.9$.
Raw slopes $p_{\rm mag}$ fail the phase test ($\dagger$),
whereas Smooth6 slopes $p_{\rm eff}$ with
$\alpha_{\rm f}=120$ pass it.}
\label{tab:smooth-fixed-formal-null}
\begin{tabular}{@{}rrrrr@{}}
\toprule
& \multicolumn{2}{c}{Fixed radius}
& \multicolumn{2}{c}{Formal endpoint} \\
\cmidrule(lr){2-3}\cmidrule(l){4-5}
$\ell$ & Raw & Smooth6 & Raw & Smooth6 \\
\midrule
0 & $11.122298^{\dagger}$ & $2.084056$ & $10.072897^{\dagger}$ & $1.034655$ \\
1 & $12.112239^{\dagger}$ & $4.023126$ & $10.047284^{\dagger}$ & $1.958171$ \\
2 & $13.133567^{\dagger}$ & $6.009403$ & $10.059108^{\dagger}$ & $2.934944$ \\
3 & $14.174309^{\dagger}$ & $8.004883$ & $10.093444^{\dagger}$ & $3.924018$ \\
4 & $15.232490^{\dagger}$ & $10.003125$ & $10.146773^{\dagger}$ & $4.917407$ \\
5 & $16.307112^{\dagger}$ & $12.002273$ & $10.217495^{\dagger}$ & $5.912656$ \\
6 & $17.397436^{\dagger}$ & $14.001779$ & $10.304568^{\dagger}$ & $6.908911$ \\
\bottomrule
\end{tabular}
\end{table}

\begin{figure}[!t]
\centering
\includegraphics[width=0.98\columnwidth,trim={20pt 0pt 30pt 0pt},clip]{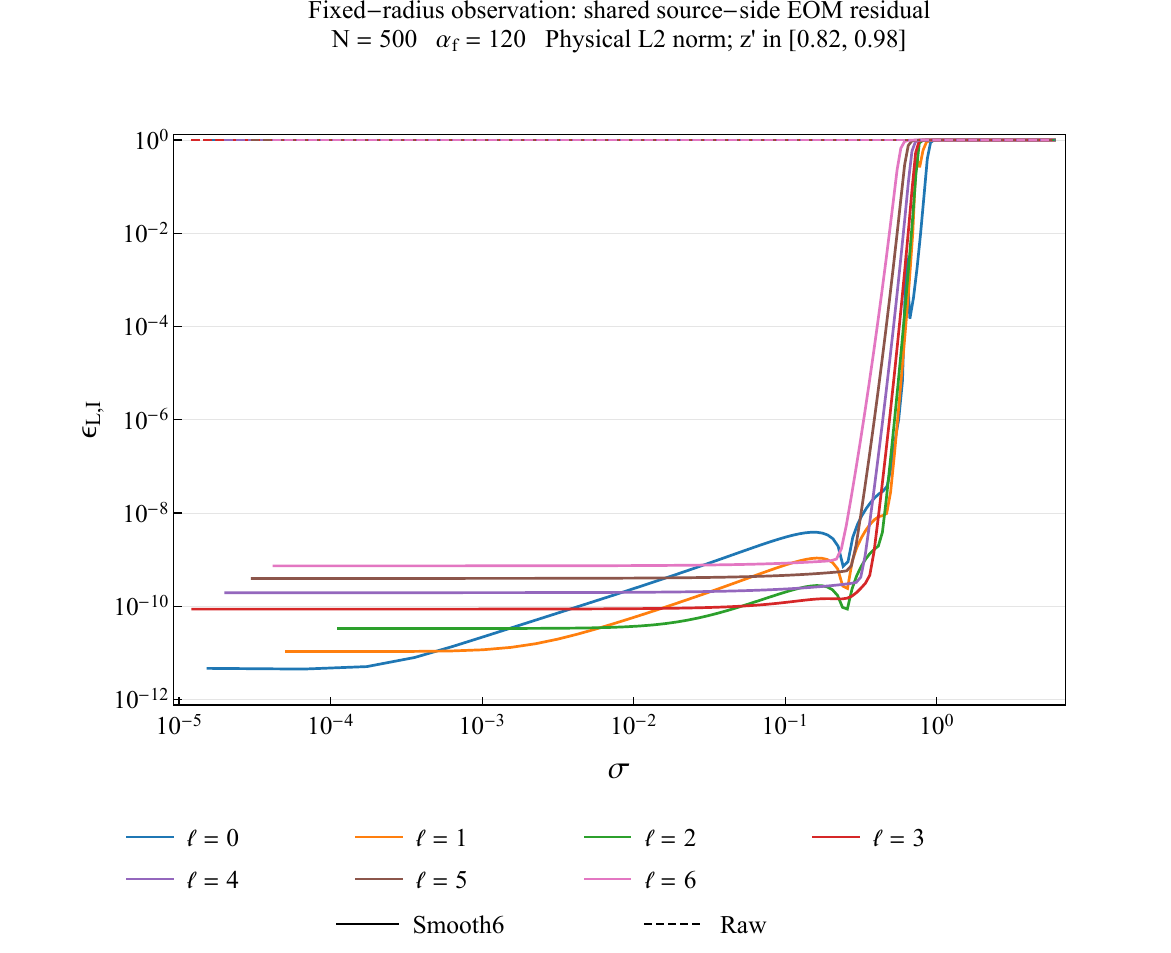}
\caption{Physical left-factor residual $\epsilon_{L,I}$
from Eq.~\eqref{eq:smooth-historical-residual}
at $N=500$, $\ell=0,\ldots,6$, and
$z'\in[0.82,0.98]$.
Dashed curves show the raw fields, whose residuals
remain near unity and overlap along the upper
$10^0$ boundary of the plot.
Solid curves show Smooth6 with $\alpha_{\rm f}=120$.
Smooth6 greatly reduces the residuals across
all multipoles for $0<\sigma<0.1$, while
larger residuals appear at higher frequencies.
The diagnostic is independent of the observation point.}
\label{fig:smooth-left-eom-finite}
\vspace{6pt}
\end{figure}

Figure~\ref{fig:smooth-all-ell} extends the raw--Smooth6
comparison to $\ell=0,\ldots,6$ at $N=500$.
At fixed radius, the raw slopes vary strongly with
frequency, whereas Smooth6 produces broad plateaus
near the expected powers $2\ell+2$.
The low-frequency breakdown becomes more pronounced
as $\ell$ increases.
The formal-null observation uses the endpoint derivative  $\partial_z\tPhi_{k,N}(0)$ from
Sec.~\ref{sec:smooth-null}, combined with the source
factor in Eq.~\eqref{eq:smooth-formal-null-mass}.
Raw formal-null slopes in the upper row nearly overlap
across multipoles and increase with frequency, whereas
Smooth6 separates them into nearly flat curves
near $\ell+1$ in the lower row.
Dashed segments retain phase-excluded magnitude slopes.
In both Smooth6 panels, these segments become prominent
near the low-frequency breakdown, while the solid
segments trace the recovered spectral powers.

Table~\ref{tab:smooth-fixed-formal-null} compares
the fixed-radius and formal-endpoint slopes at
$\sigma=0.02$. All fixed-radius Smooth6 slopes
are phase-admissible and close to the predicted
powers, whereas the raw slopes fail the phase test.
At the formal endpoint, raw slopes remain close to 10
across multipoles, while Smooth6 slopes follow
approximately the expected $\ell+1$ dependence,
revealing the multipole scaling obscured in the raw data.

\begin{figure*}[tp]
\centering
\includegraphics[width=0.86\textwidth]{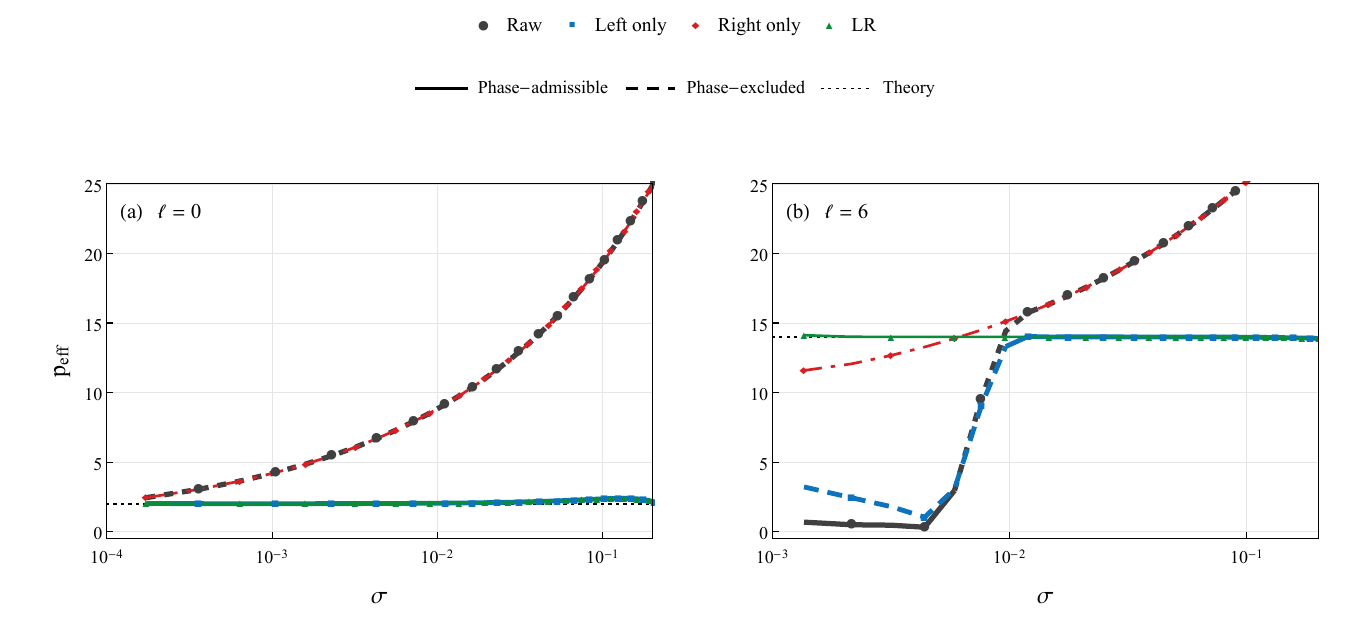}
\caption{Effects of the left and right corrections on
the fixed-radius spectral slopes at $N=500$ and
$(z,z')=(0.2,0.9)$, for (a) $\ell=0$ and
(b) $\ell=6$. Gray circles, blue squares, red diamonds,
and green triangles denote raw, left-only, right-only,
and joint LR reconstructions, respectively.
Solid segments indicate phase-admissible slopes,
while dashed segments retain phase-excluded
magnitude slopes. Black dotted lines mark the
predicted fixed-radius spectral powers $2\ell+2$,
namely $2$ and $14$.
The curves include both accepted $p_{\rm eff}$
and excluded $p_{\rm mag}$ estimates.
For $\ell=0$, raw and right-only curves nearly overlap,
as do left-only and LR curves.
For $\ell=6$, right-only shows no clear breakdown
but fails to develop a plateau near $14$.
Left-only develops a near-reference plateau
with a low-frequency breakdown, whereas LR
extends the phase-admissible plateau to lower frequencies.}
\label{fig:lr-ablation}
\end{figure*}

\begin{figure*}[tp]
\centering
\includegraphics[width=0.86\textwidth]{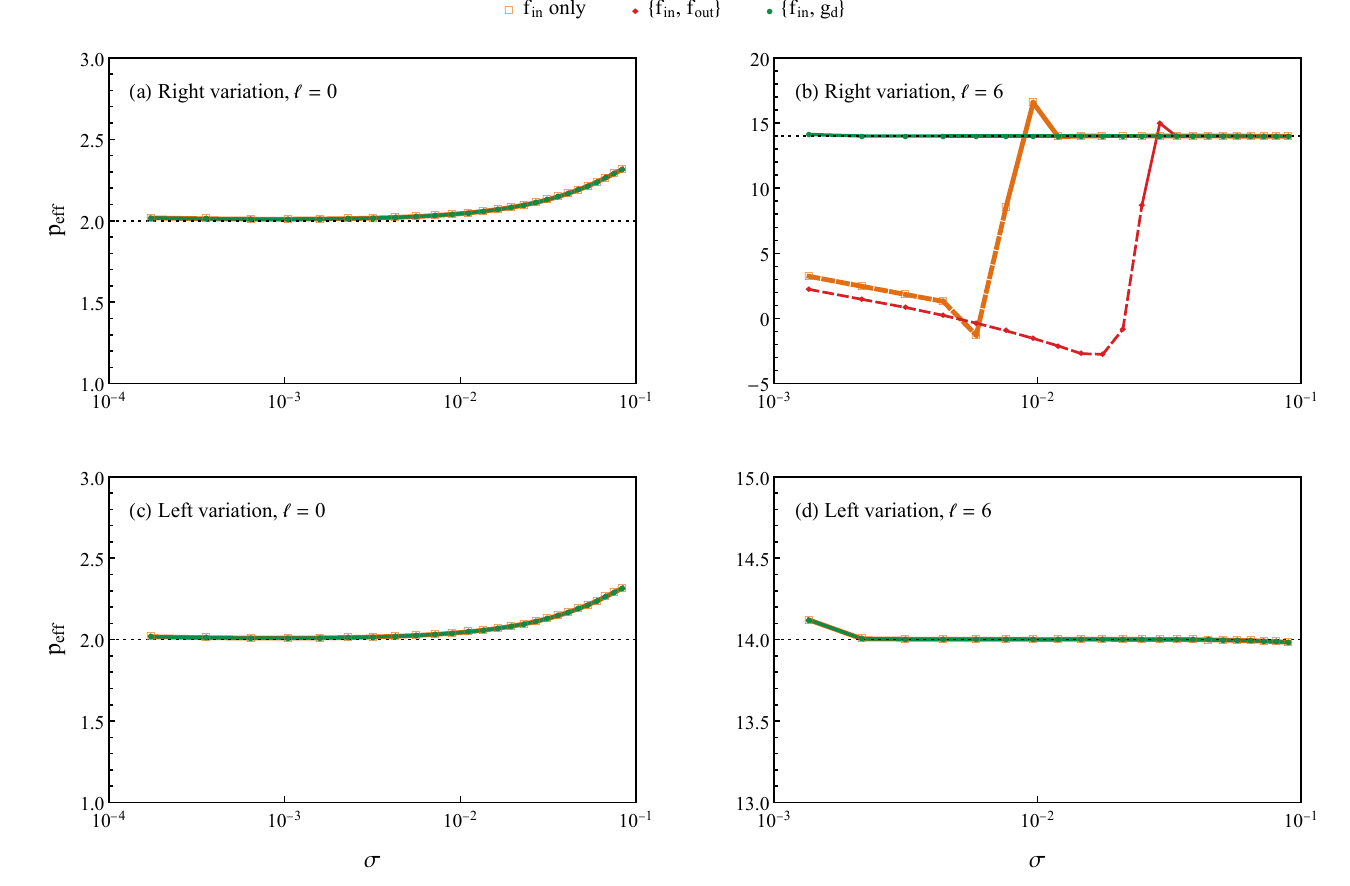}
\caption{Dependence of the fixed-radius spectral slopes on
projection basis at $N=500$ and $(z,z')=(0.2,0.9)$.
Panels (a,b) vary the right reconstruction, holding the
left factor fixed; panels (c,d) vary the left reconstruction,
holding the right factor fixed. The left column shows
$\ell=0$ and the right column $\ell=6$.
Open squares, diamonds, and filled circles denote projection
onto $f_{\rm in}$ alone and two-solution fits in
$\{f_{\rm in},f_{\rm out}\}$ and $\{f_{\rm in},g_d\}$,
respectively. Dotted lines mark the predicted fixed-radius
powers $2\ell+2$. For $\ell=6$, the right fit using the
decaying direction preserves the near-reference plateau,
while the three left projections nearly coincide.}
\label{fig:lr-projection-bases}
\end{figure*}

\subsection{Resolution and filter-strength dependence of Smooth6}
\label{sec:smooth-resolution}

Figure~\ref{fig:smooth-resolution} shows the
resolution dependence of Smooth6 for
$N=100,\cdots ,500$ at $\ell=0,6$,
with $\alpha_{\rm f}=120$ and the same
slope and phase criteria as Fig.~\ref{fig:smooth-slopes}.
For $\ell=0$, the curves nearly coincide across
resolutions, including their gradual rise at higher
frequencies. For $\ell=6$, increasing $N$ progressively
extends the phase-admissible $p_{\rm eff}(\sigma)$ curves
toward lower frequencies, while their overlapping
portions approach a common frequency-dependent shape.
The lowest accepted slope center moves from
$\sigma\simeq0.0340644$ at $N=100$ to
$\sigma\simeq0.00962678$ at $N=500$, with intermediate
values $0.0274414$, $0.0211195$, and $0.0150475$
at $N=200,300,400$.
These values mark the limits of phase-admissible
support, not Price-law plateau boundaries.
The results thus show that increasing resolution
extends the resolved slope curve while preserving
its behavior over the common frequency range.

\Needspace{8\baselineskip}
To examine resolution dependence beyond the real
slope of Eq.~\eqref{eq:lr-slope}, we introduce
the complex logarithmic derivative
\begin{equation}
 \kappa_{\ell,N}(\sigma)
 =\frac{\dd\log\rho_{\ell,N}}{\dd\log\sigma},
 \qquad
 p_{\rm mag}=\operatorname{Re}\kappa_{\ell,N},
\end{equation}
where reconstruction superscripts are suppressed
and $p_{\rm eff}=p_{\rm mag}$ on phase-admissible support.
We interpolate $\kappa_{\ell,N}$ as in
Sec.~\ref{sec:lr-slopes} and define
\begin{equation}
 D_{\ell,N}(\sigma)
 =\rho_{\ell,N}(\sigma)\kappa_{\ell,N}(\sigma).
\end{equation}
For $X=\rho,D$, we compare $N=400,500$ through
\begin{equation}
 E_X(\sigma)=
 \frac{|X_{\ell,500}-X_{\ell,400}|}
 {\max(|X_{\ell,500}|,|X_{\ell,400}|)}.
 \label{eq:smooth-resolution-error}
\end{equation}

\begin{figure*}[tp]
\centering
\includegraphics[width=1.0\textwidth]{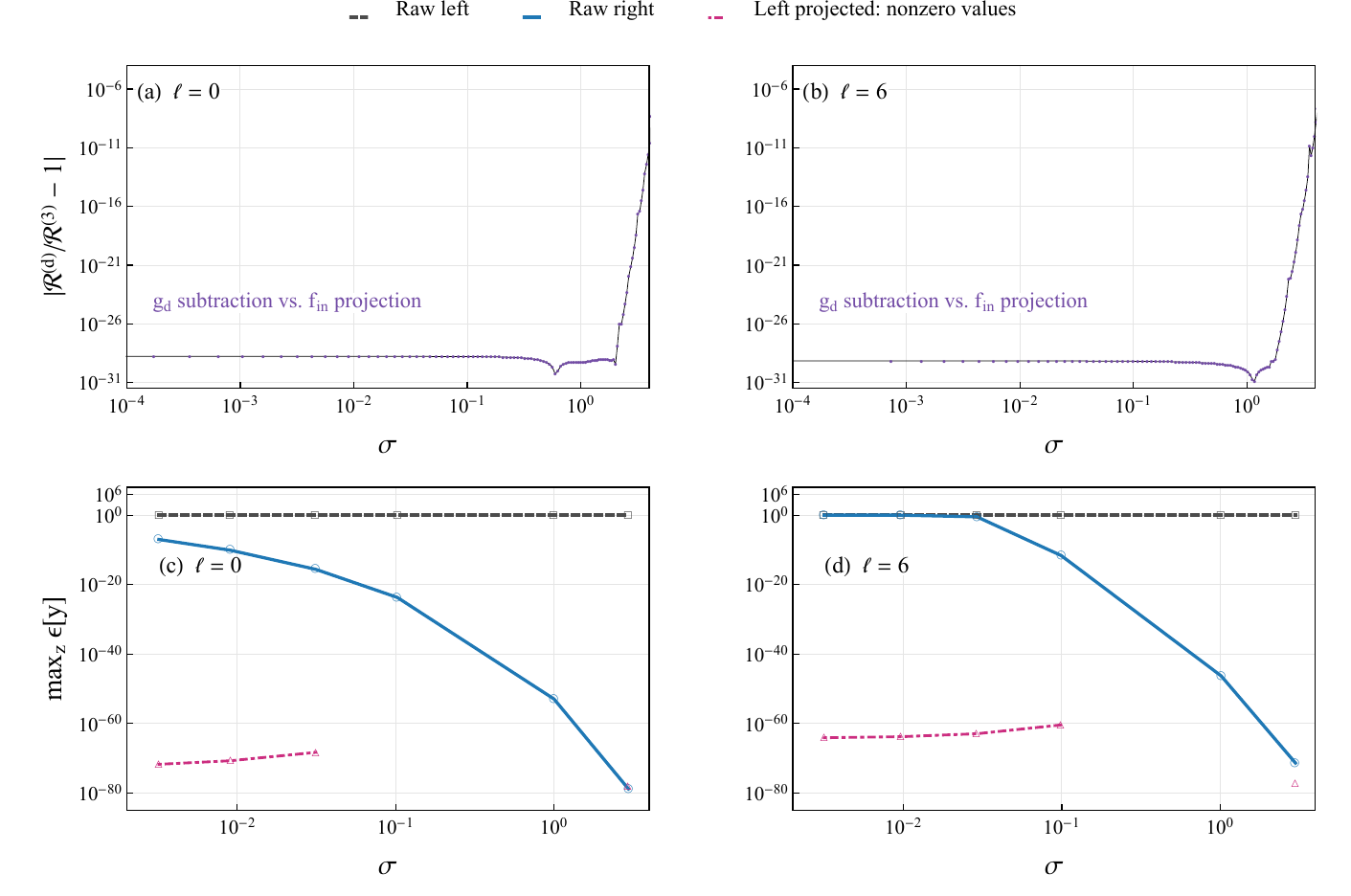}
\caption{Left-amplitude agreement and
radial-equation residuals at $N=500$ for
$\ell=0$ (left) and $\ell=6$ (right).
Top: relative difference
$|\mathcal R^{(d)}/\mathcal R^{(3)}-1|$
between the single-window $W_3$ projection
and the two-window fit including $\widetilde g_d$.
Here $\mathcal R$ denotes the complex pole mass
of Eq.~\eqref{eq:lr-main-mass}. Both methods
use the same LR-reconstructed right factor,
so the ratio measures the relative left-amplitude
difference. Their close agreement supports
the simpler single-window projection.
Bottom: maximum relative off-grid residuals
of the continuous radial equation for the
raw left (gray squares), raw right (blue circles),
and projected left (magenta triangles) factors.
Raw left residuals remain near unity, while
raw right residuals approach unity at low
frequencies for $\ell=6$.
The nonzero projected left residuals reflect
numerical truncation and precision errors.
Both LR-reconstructed factors are proportional
to $f_{\rm in}$ and therefore satisfy the
continuous radial equation exactly in principle.}
\label{fig:lr-boundary}
\end{figure*}

Figure~\ref{fig:smooth-sigma-resolution} shows
$\max(E_\rho,E_D)$ over the common phase-admissible
support. At higher frequencies, the differences
generally fall below the $10^{-3}$ reference level
and decrease toward the $10^{-4}$ scale.
Toward lower frequencies, larger deviations and
narrow peaks appear, particularly at higher $\ell$
in the fixed-radius results.
The formal-endpoint curves exhibit a more similar
frequency dependence across multipoles.
Original amplitudes and phases are retained without
alignment. At $\sigma=0.005$, no common fixed-radius
support exists for $\ell=4,5,6$.

Figure~\ref{fig:smooth-alpha} compares Smooth6
coefficient weights and fixed-radius spectral slopes
for $\alpha_{\rm f}=60,120,240$ at $N=500$.
Increasing $\alpha_{\rm f}$ suppresses high-degree
coefficients more strongly while largely preserving
the low-degree contributions.
For $\ell=6$, the weaker filter shows larger
deviations from the expected scaling, whereas
$\alpha_{\rm f}=120$ and $240$ yield nearly identical
slopes over their common phase-admissible range.
Their maximum differences are $8.9\times10^{-13}$
for $\ell=0$ and $9.0\times10^{-11}$ for $\ell=6$.
We therefore adopt $\alpha_{\rm f}=120$ as the
less aggressive of these two stable choices,
avoiding unnecessary additional filtering.

Figure~\ref{fig:smooth-left-eom-finite} tests
the Smooth6 left factor against the continuous
radial equation using the physical $L^2$ residual
$\epsilon_{L,I}$ of
Eq.~\eqref{eq:smooth-historical-residual}.
At $N=500$, residuals for $\ell=0,\ldots,6$
are evaluated over $z'\in[0.82,0.98]$.
For $0<\sigma<0.1$, raw residuals remain near
unity, while Smooth6 reduces them to
$4.47\times10^{-12}$--$2.81\times10^{-9}$.
Filtered residuals remain small across multipoles
but generally increase with $\ell$.
At higher frequencies, they rise sharply,
although some points lack verified quadrature
convergence. Since the left factor depends only
on the source coordinate, this test is
independent of the observation point.

These tests show that Smooth6 recovers
stable spectral scaling and improves
left-factor consistency with the continuous
radial equation without imposing boundary
solutions. The unchanged right factor
motivates reconstructing both spatial factors.

\subsection{Effects of the left and right corrections in LR}
\label{sec:lr-ablation-results}

We now turn to the independent boundary-solution
reconstruction of Sec.~\ref{sec:filter}.
Figure~\ref{fig:lr-ablation} compares the raw,
left-only, right-only, and joint LR spectral slopes
at $N=500$ for $\ell=0$ and $6$.
Solid and dashed segments indicate phase-admissible
and excluded slopes, respectively, while horizontal
dotted lines mark the expected powers $2\ell+2$.

For $\ell=0$, the raw and right-only curves nearly
coincide and increase strongly with frequency.
In contrast, the left-only and LR curves overlap
near the predicted power $p=2$.
This indicates that correcting the left factor
accounts for most of the improvement at $\ell=0$.

For $\ell=6$, the left-only reconstruction develops
a plateau near $p=14$, followed by a sharp departure
and phase rejection toward lower frequencies.
This resembles the plateau and low-frequency
breakdown observed with Smooth6 in Fig.~\ref{fig:smooth-all-ell}.
Both methods correct the source-side factor,
although Smooth6 suppresses high-degree Chebyshev
coefficients, whereas the left correction projects
the original left eigenvector onto the physical
$f_{\rm in}$ solution through a weighted integral.
The resulting improvement reveals the expected
spectral scaling, but the uncorrected right factor
still limits its low-frequency accuracy.

\begin{figure*}[tp]
\centering
\includegraphics[width=0.98\textwidth,height=0.60\textheight,keepaspectratio]{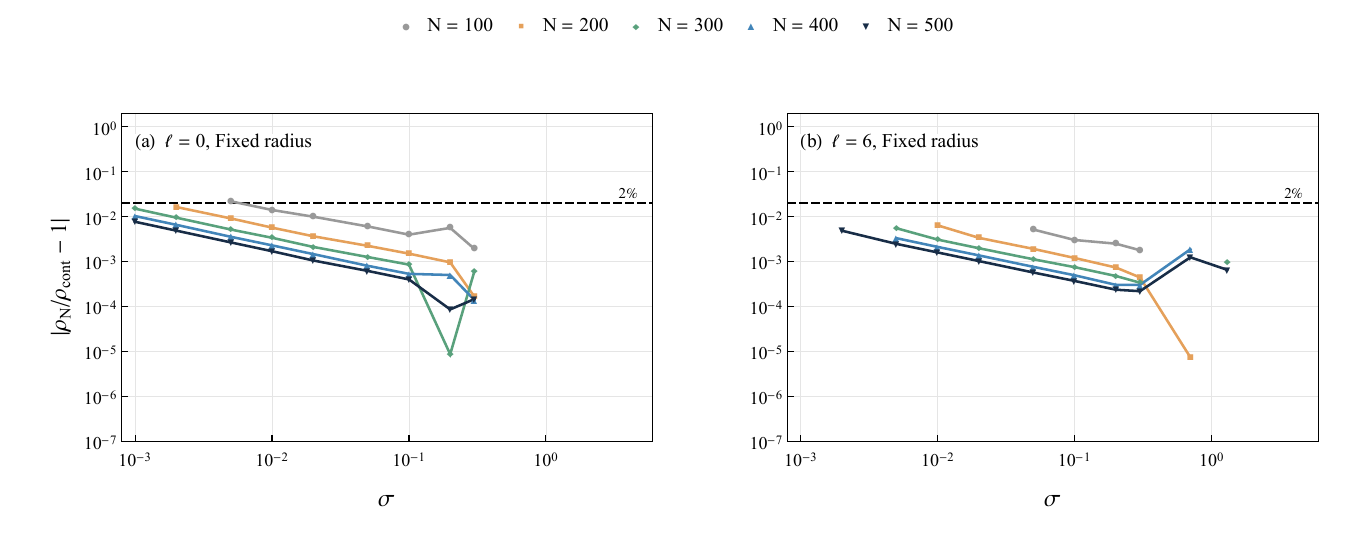}
\caption{Comparison of the LR-reconstructed complex
spectral density with the independent continuum
reference at $(z,z')=(0.2,0.9)$
for $\ell=0$ (left) and $\ell=6$ (right),
with $N=100,\ldots,500$.
The relative complex-density error measures
differences in both magnitude and phase.
The continuum reference is computed independently
from the branch-cut discontinuity of the
frequency-domain Green function.
As $N$ increases, agreement improves and extends
toward lower frequencies, demonstrating the
recovery of continuum spectral weights over
the resolved frequency range.
The horizontal dashed line marks the $2\%$
accuracy criterion. Only points passing the
local density-interpolation consistency checks
are shown.}
\label{fig:lr-continuum}
\end{figure*}

The right-only reconstruction behaves differently.
Its slopes show no comparable low-frequency
breakdown, but neither do they develop a stable
plateau near the predicted power.
Although the right correction removes the additional
decaying component and off-grid remainder, the
strongly oscillating original left factor remains
unchanged. Consequently, the smooth variation of
the right-only slopes does not indicate reliable
spectral scaling or phase consistency.

Combining both corrections removes these separate
sources of error. The LR reconstruction retains
the near-reference plateau and extends its
phase-admissible range toward lower frequencies,
particularly for $\ell=6$.
For $\ell=0$, the right correction has little
additional effect on the spectral slope.

Figure~\ref{fig:lr-projection-bases} examines how
projection-basis choices affect the extracted
spectral slopes within the LR reconstruction.
In the upper panels, we vary only the right-factor
projection while retaining the standard LR-reconstructed
left factor. Conversely, in the lower panels,
we vary only the left-factor projection while
retaining the standard LR-reconstructed right factor.
For the varied factor, we compare a single
projection onto $f_{\rm in}$ with two-solution
fits in $\{f_{\rm in},f_{\rm out}\}$ and
$\{f_{\rm in},g_d\}$.

For $\ell=0$, the three left-factor projections
give nearly identical slopes, consistent with
the stability of the reconstructed left amplitude.
The right-factor choices also agree because
the raw right factor shows no pronounced
low-frequency breakdown in this case.
All curves follow the reference power $p=2$
at low frequencies and exhibit the same gradual
rise at higher frequencies. At $\ell=6$, however,
the right-factor results differ substantially.
Projection onto $f_{\rm in}$ alone and fitting in
$\{f_{\rm in},f_{\rm out}\}$ produce strong
low-frequency departures from $p=14$, whereas
the decaying-direction fit suppresses this
breakdown and extends the near-reference
plateau toward lower frequencies.

This distinction reflects the radiation-preserving
condition derived in Sec.~\ref{sec:lr-right}.
Since $f_{\rm out}$ also carries a growing
component at infinity, retaining only its fitted
$f_{\rm in}$ coefficient changes that amplitude.
The correct coefficient is instead
$a_f^R=a_{\rm in}^R+\gamma a_{\rm out}^R$, as in
Eq.~\eqref{eq:lr-right-growing-coefficient}.
Fitting in $\{f_{\rm in},g_d\}$ isolates a purely
decaying direction whose removal preserves
the growing amplitude.

By contrast, the three left-factor projections
nearly coincide even for $\ell=6$, consistent
with the discrete left-eigenvector relation
in Sec.~\ref{sec:lr-left-duality}.
Together, these comparisons provide numerical
support for the LR reconstruction developed in
Sec.~\ref{sec:filter}: the left amplitude is
robust against the tested basis choices, while
preserving the growing amplitude in the right
projection resolves the observed low-frequency
breakdown.

Having compared the projection bases through
their spectral slopes in
Fig.~\ref{fig:lr-projection-bases}, we now
examine the left-amplitude agreement directly.
The upper panels of Fig.~\ref{fig:lr-boundary}
compare the single-window projection using
$W_3$ with the two-window fit including
$\widetilde g_d$. Here $\mathcal R^{(3)}$
and $\mathcal R^{(d)}$ are the complex pole
masses of Eq.~\eqref{eq:lr-main-mass}, obtained
with the respective left amplitudes and the
same LR-reconstructed right factor.
Their relative difference,
$|\mathcal R^{(d)}/\mathcal R^{(3)}-1|$,
therefore measures the left-amplitude agreement
and, with identical pole spacings, also the
relative spectral-density difference.

For $\ell=0$ and $6$, the median relative
differences are $1.624\times10^{-29}$ and
$6.612\times10^{-30}$, respectively, with
maxima of $2.983\times10^{-5}$ and
$6.451\times10^{-6}$ among validated poles.
The differences remain extremely small over
most frequencies, increasing mainly at higher
frequencies. This confirms quantitatively the
left-projection agreement seen above and supports
the simpler single-window method, consistent
with Sec.~\ref{sec:lr-left-duality}.

The lower panels provide a complementary test
of spatial consistency, comparing maximum
off-grid radial-equation residuals for the raw
left, raw right, and projected left factors.
Raw left residuals remain near unity, whereas
raw right residuals are generally smaller,
with medians of $1.10\times10^{-18}$ and
$5.41\times10^{-8}$ for $\ell=0$ and $6$.
For $\ell=6$, however, the raw right residual
approaches unity at low frequencies, coinciding
with the sharp turnover of the raw and
left-only slopes in Fig.~\ref{fig:lr-ablation}. The projected left residual falls to the level
of numerical truncation and precision errors.
Since the LR-reconstructed right factor is also
proportional to the same $f_{\rm in}$, both
factors satisfy the continuous radial equation
exactly in principle.

\begin{table*}[!p]
\centering
\footnotesize
\setlength{\tabcolsep}{2.6pt}
\renewcommand{\arraystretch}{1.08}
\caption{Spectral-slope plateaus at $N=500$, selected
independently of the theoretical powers $p_0$.
The blocks use $z=0.2$ and $\mathcal I^+$, with $z'=0.9$.
The spread $\delta p$ reflects variations across the
interval, slope estimators, and projection windows.
Density error is the maximum relative complex-density
error against the continuum reference, evaluated at
the interval endpoints and geometric midpoint.}
\label{tab:lr-plateau}

\begin{minipage}[t]{0.49\textwidth}
\centering
\begin{tabular}{@{}r rr rr r r@{}}
\toprule
\multicolumn{7}{c}{\emph{Fixed radius}} \\
\midrule
& \multicolumn{2}{c}{Frequency interval}
& \multicolumn{2}{c}{Slope} & & \\
\cmidrule(lr){2-3}\cmidrule(lr){4-5}
$\ell$ & $\sigma_a$ & $\sigma_b$
& $\widehat p$ & $\delta p$ & $p_0$
& \shortstack{Density\\error (\%)} \\
\midrule
0 & $1.78\times10^{-4}$ & $1.33\times10^{-2}$ & 2.01389  & 0.02370 & 2  & 2.379 \\
1 & $1.58\times10^{-4}$ & $6.31\times10^{-2}$ & 4.01048  & 0.02432 & 4  & 2.454 \\
2 & $2.99\times10^{-4}$ & $1.00\times10^{-1}$ & 6.00679  & 0.01140 & 6  & 1.533 \\
3 & $5.01\times10^{-4}$ & $1.00\times10^{-1}$ & 8.00401  & 0.02466 & 8  & 0.928 \\
4 & $9.44\times10^{-4}$ & $1.00\times10^{-1}$ & 10.00281 & 0.02524 & 10 & 0.772 \\
5 & $1.50\times10^{-3}$ & $1.00\times10^{-1}$ & 12.00227 & 0.02016 & 12 & 0.570 \\
6 & $2.00\times10^{-3}$ & $1.00\times10^{-1}$ & 14.00194 & 0.02328 & 14 & 0.488 \\
\bottomrule
\end{tabular}
\end{minipage}\hfill
\begin{minipage}[t]{0.49\textwidth}
\centering
\begin{tabular}{@{}r rr rr r r@{}}
\toprule
\multicolumn{7}{c}{\emph{Null infinity, $\mathcal I^+$}} \\
\midrule
& \multicolumn{2}{c}{Frequency interval}
& \multicolumn{2}{c}{Slope} & & \\
\cmidrule(lr){2-3}\cmidrule(lr){4-5}
$\ell$ & $\sigma_a$ & $\sigma_b$
& $\widehat p$ & $\delta p$ & $p_0$
& \shortstack{Density\\error (\%)} \\
\midrule
0 & $1.78\times10^{-4}$ & $2.66\times10^{-2}$ & 1.00706 & 0.02407 & 1 & 2.380 \\
1 & $1.88\times10^{-4}$ & $1.33\times10^{-2}$ & 1.99665 & 0.02477 & 2 & 2.225 \\
2 & $5.62\times10^{-4}$ & $1.26\times10^{-2}$ & 2.98872 & 0.02435 & 3 & 1.071 \\
3 & $8.41\times10^{-4}$ & $1.19\times10^{-2}$ & 3.98448 & 0.02493 & 4 & 0.809 \\
4 & $1.19\times10^{-3}$ & $1.12\times10^{-2}$ & 4.98080 & 0.02460 & 5 & 0.642 \\
5 & $1.78\times10^{-3}$ & $1.19\times10^{-2}$ & 5.97493 & 0.02456 & 6 & 0.490 \\
6 & $2.24\times10^{-3}$ & $1.19\times10^{-2}$ & 6.97100 & 0.02431 & 7 & 0.431 \\
\bottomrule
\end{tabular}
\end{minipage}
\end{table*}

\begin{figure*}[!p]
\centering
\includegraphics[width=0.97\textwidth,height=0.60\textheight,keepaspectratio]{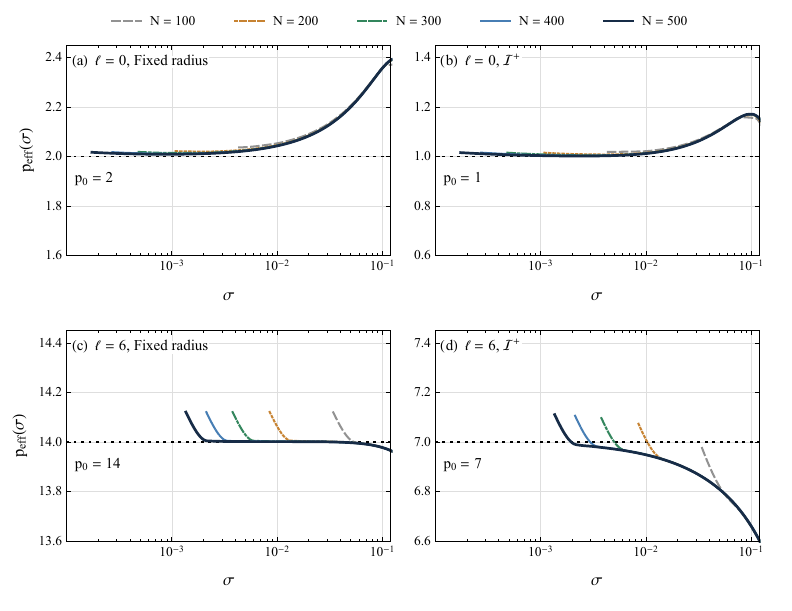}
\caption{Resolution dependence of effective spectral power
for $\ell=0$ (top) and $6$ (bottom), at $z=0.2$
(left) and $\mathcal I^+$ (right), with $z'=0.9$
and $N=100,\ldots,500$.
Horizontal dotted lines indicate the theoretical
Price-law exponents $p_0=2\ell+2$ at fixed radius
and $p_0=\ell+1$ at null infinity.
As $N$ increases, the curves converge toward
a common frequency-dependent behavior, while
the region near $p_{\rm eff}=p_0$ extends toward
lower frequencies. For $\ell=6$, the low-frequency
upturn shifts toward smaller $\sigma$ with
increasing resolution. 
At higher frequencies, convergence away from $p_0$
indicates higher-order continuum corrections
rather than numerical errors.
Smooth curves are used only for visualization
of the three-point slope estimates.}
\label{fig:lr-N}
\end{figure*}

\subsection{Accuracy and convergence of the LR spectral density}

The preceding results showed that the right
projection preserves the growing amplitude
and resolves the low-frequency breakdown,
while the left projection remains stable.
Both reconstructed factors also satisfy the
continuous radial equation. We now test their
spectral weights against the continuum density
in magnitude and phase.

Figure~\ref{fig:lr-continuum} addresses this question
by comparing the reconstructed complex spectral
density with the independent continuum reference
defined by Eqs.~\eqref{eq:lr-continuum-factorization}
and \eqref{eq:lr-continuum-coefficient}.
At the original pole frequencies, the spatial
factors cancel in the LR-to-continuum density ratio:
\begin{equation}
\frac{\rho_{\ell,N}^{\rm LR}(\sigma_{k,N})}
      {\rho_{\rm cont}(\sigma_{k,N})}
 =
 \frac{-\ii a_{f,k,N}^{L,W_3}a_{f,k,N}^{R}}
      {\Delta_{k,N}C_\ell(\sigma_{k,N})}.
\end{equation}
The boundary solutions determine the spatial
dependence of the reconstructed kernel but do not
enforce agreement between these scalar spectral
weights. Consequently, the complex-density
comparison provides an independent test of the
information extracted from the original eigenvectors.
Since the same ratio also applies at null infinity,
the figure focuses on the fixed-radius comparison.
At $N=500$, the relative complex-density
differences for $\ell=0,6$ are below
$7.70\times10^{-3}$ at the accepted
common-frequency comparison points in
Fig.~\ref{fig:lr-continuum}.
These points pass the local density-interpolation
consistency checks.
The continuum errors at the endpoints and
geometric midpoints of the separately selected
plateau intervals for $\ell=0,\ldots,6$ are
reported in Table~\ref{tab:lr-plateau}.

\begin{figure*}[p]
\centering
\includegraphics[width=0.98\textwidth,height=0.865\textheight,keepaspectratio]{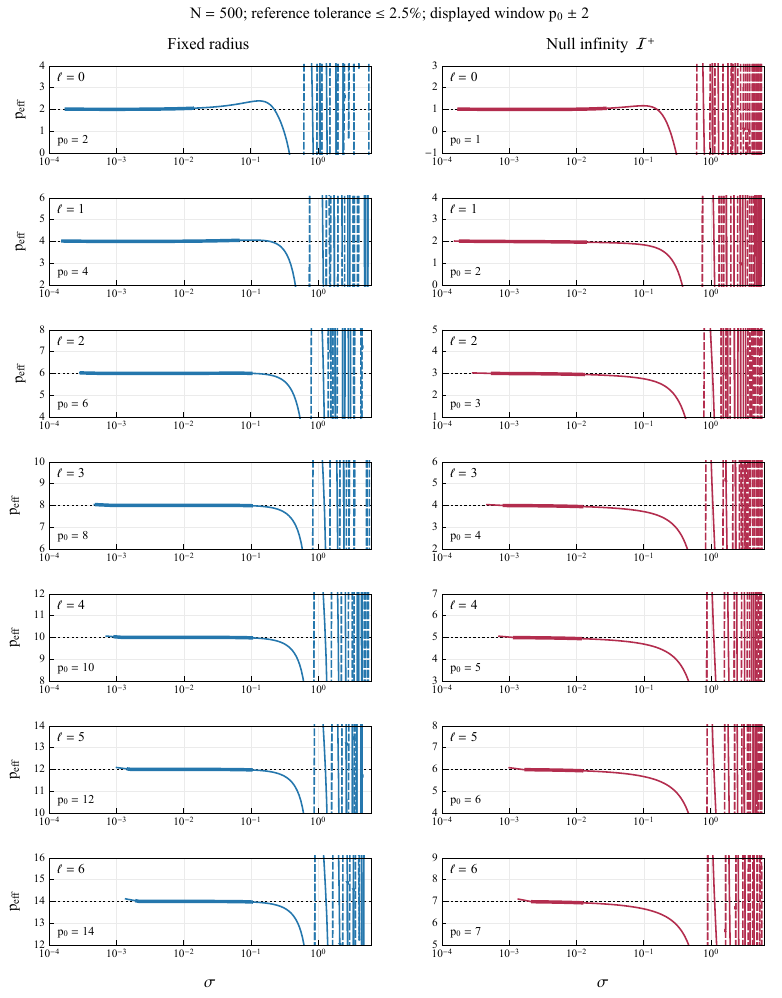}
\caption{Reconstructed spectral slopes and
Price-law plateaus at $N=500$ for
$\ell=0,\ldots,6$.
The columns show $z=0.2$ (left) and direct-null
results (right), both at $z'=0.9$.
Thick segments indicate the numerically
identified plateau intervals, selected
independently of the theoretical exponents.
Horizontal dotted lines mark the predicted
Price-law powers, $p_0=2\ell+2$ at fixed radius
and $p_0=\ell+1$ at null infinity.
The reconstructed plateaus closely agree
with these predictions across all multipoles.
Solid and dashed segments distinguish slope estimates
accepted and rejected by the phase and local
interpolation consistency checks, respectively.
The plateau estimates and their complex-density
errors relative to the continuum reference
are summarized in Table~\ref{tab:lr-plateau}.}
\label{fig:lr-all}
\end{figure*}

Since the continuum spectral amplitude is used
only for validation, this agreement demonstrates
that the original eigenpairs contain sufficient
information to recover the physical branch-cut
spectral weights, not merely the expected spatial
structure or Price-law exponent.
As $N$ increases, the agreement extends toward
lower resolved frequencies, supporting the
reconstruction of the continuum spectral density
from the discrete pole residues.

Figure~\ref{fig:lr-N} examines how the reconstructed
spectral slopes change with increasing resolution.
Over the resolved frequency range, the curves
approach a common frequency-dependent function,
rather than a constant equal to the leading
Price-law exponent $p_0$. This behavior is expected
because $p_0$ describes the asymptotic low-frequency
limit, whereas the continuum density contains
subleading corrections.
Writing $\rho(\sigma)=C\sigma^{p_0}H(\sigma)$ gives
\begin{equation}
 p_{\rm eff}^{\rm cont}(\sigma)
 =p_0+\operatorname{Re}
 \frac{\sigma H'(\sigma)}{H(\sigma)}.
 \label{eq:lr-curvature}
\end{equation}
Thus, deviations from $p_0$ at finite frequency
need not indicate numerical errors.
Such behavior is consistent with the subleading
power and logarithmic corrections known for
Schwarzschild perturbations~\cite{Casals2015,Rosato2026}.

Figure~\ref{fig:lr-N} also shows that increasing $N$
extends the nearly constant $p_{\rm eff}\simeq p_0$
region toward lower frequencies at both fixed radius
and null infinity. Near the lowest resolved frequencies,
however, the slopes turn upward, particularly for
$\ell=6$. As $N$ increases, this upturn shifts toward
smaller $\sigma$, while the region consistent with
the asymptotic Price-law exponent becomes wider.
Its resolution dependence suggests that the upturn
arises from finite spectral sampling and local
slope estimation rather than the continuum
low-frequency behavior. This interpretation is
consistent with Fig.~\ref{fig:lr-continuum}, where
agreement with the independent continuum density
also extends toward lower frequencies as $N$ increases.

\subsection{Recovery of Price-law scaling across multipoles}

The preceding analysis established that the
reconstructed complex spectral density agrees
with the independent continuum reference and
that increasing resolution extends the resolved
low-frequency range. We now examine whether
the expected Price-law scaling emerges
systematically across multipoles, without
imposing the theoretical exponents in the
plateau selection.

Figure~\ref{fig:lr-all} presents the reconstructed
spectral slopes for all $\ell=0,\ldots,6$ at $N=500$,
with fixed-radius and null-infinity results shown
separately.
Table~\ref{tab:lr-plateau} summarizes the $N=500$ plateau intervals and their
corresponding slope estimates.
The results closely reproduce the predicted
exponents $p_0=2\ell+2$ at fixed radius and
$p_0=\ell+1$ at null infinity, demonstrating
that the reconstructed spectral weights recover
the expected Price-law scaling across the
multipoles considered.

These plateau estimates are obtained over finite
frequency intervals, whose low-frequency extent
is limited by the smallest available pole frequency
$\sigma_{\min,N}$ and the neighboring poles needed
for local slope estimates. Although the plateau
intervals generally narrow with increasing $\ell$,
Fig.~\ref{fig:lr-N} shows that higher resolution
extends them toward lower frequencies, suggesting
that wider plateaus for higher multipoles may be
resolved at larger $N$. The same figure shows that
the higher-frequency departure of $p_{\rm eff}$
from $p_0$ converges with increasing $N$,
consistent with higher-order corrections to the
continuum density rather than numerical errors.
This differs from the resolution-dependent
low-frequency upturn.

As noted above, Table~\ref{tab:lr-plateau}
reports the plateau estimates and their spread
$\delta p$, which quantifies variations across
frequency intervals and numerical choices rather
than deviations from $p_0$. The table also gives
the maximum relative complex-density errors at
the interval endpoints and geometric midpoint,
providing an independent check of the
reconstructed spectral weights.

\begin{figure*}[!t]
\centering
\includegraphics[width=0.9\textwidth,keepaspectratio]{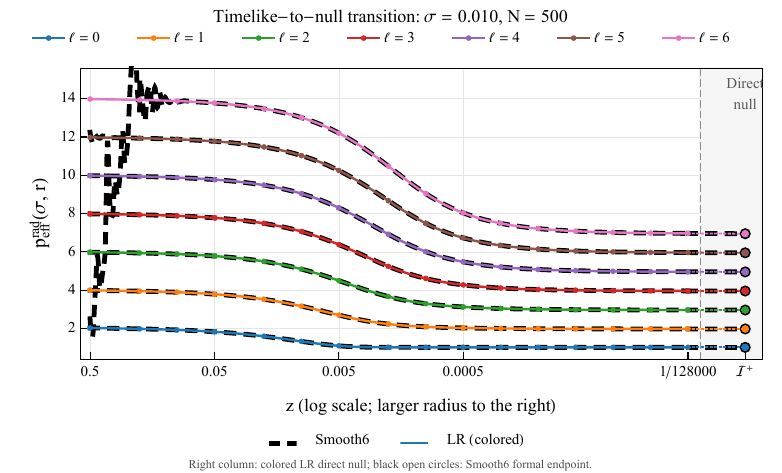}
\caption{Timelike--null spectral transition:
radiation-normalized effective slopes from Smooth6
(black dashed) and LR (colored solid) for
$\ell=0,\ldots,6$ at $\sigma=0.01$, $N=500$,
and $z'=0.9$. Decreasing $z$, corresponding to
increasing observation radius, runs to the right.
The two reconstructions closely agree over
the resolved finite-radius range, despite their
different treatments of the spatial eigenfunctions.
Smooth6 retains the original right eigenfunctions,
whereas LR reconstructs their spatial dependence
using the physical horizon-ingoing solution.
Colored circles at $\mathcal I^+$ show the
LR direct-null values obtained from the
Wronskian-normalized radiation amplitude;
black open circles show the Smooth6 formal
endpoint estimate.
Dotted connectors indicate comparisons rather
than extrapolated solutions.
The agreement provides independent evidence
that the original pseudospectral eigenpairs encode
the physical radial transition of the spectral measure.}
\label{fig:lr-transition}
\end{figure*}

\begin{figure*}[tp]
\centering
\includegraphics[width=0.96\textwidth,height=0.45\textheight,keepaspectratio]{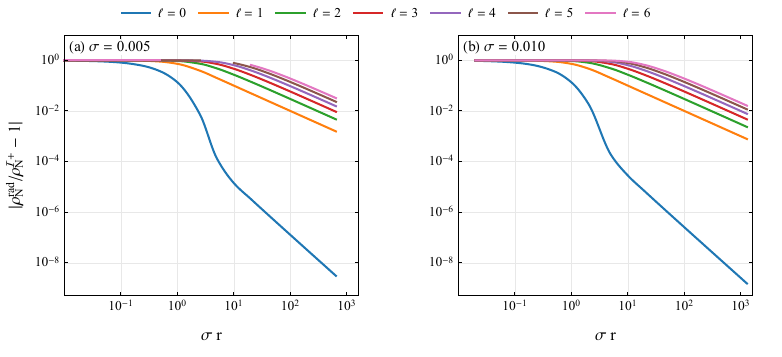}
\caption{Timelike--null spectral transition:
approach of the finite-radius radiation-normalized
complex spectral density to its direct-null value,
shown as a function of $\sigma r$ for
$\ell=0,\ldots,6$ at $N=500$ and $z'=0.9$.
The left and right panels correspond to
$\sigma=0.005$ and $0.01$, respectively.
The relative complex-density difference,
$\left|\rho_N^{\rm rad}(r,\sigma)/
\rho_N^{\mathcal I^+}(\sigma)-1\right|$,
accounts for both amplitude and phase differences.
The discrepancy decreases with increasing
$\sigma r$, while higher multipoles require
larger $\sigma r$ to approach the direct-null
limit with comparable agreement.}
\label{fig:lr-nullerror}
\end{figure*}

\section{Timelike--null spectral transition}
\label{sec:radiation}

\begin{figure*}[tp]
\centering
\includegraphics[width=1.0\textwidth,height=0.60\textheight,keepaspectratio]{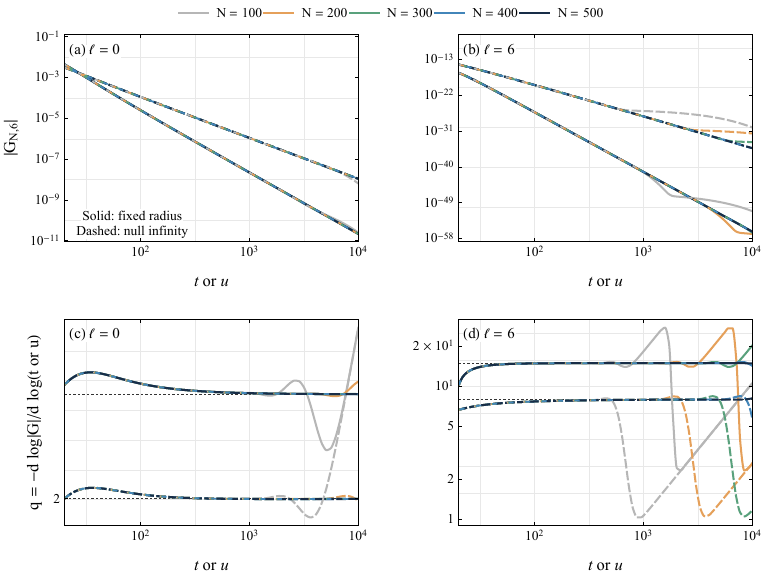}
\caption{Finite-cut Green-function sums for
$\ell=0,6$ at $N=100,200,300,400,500$ and $c=6$,
evaluated directly from the reconstructed complex
spectral masses.
For $z'=0.9$, solid curves show the Green function
at $z=0.2$ versus $t$; dashed curves show the
direct-null radiation Green function versus retarded time $u$.
The upper panels display the magnitudes
without additional amplitude rescaling,
and the lower panels show the corresponding
temporal decay powers $q$.
Horizontal dotted lines indicate the
expected Price-law exponents $2\ell+3$
and $\ell+2$, respectively.
The persistence of the power-law behavior
over the displayed time interval is consistent
with the small minimum decay rates at $N=500$.
At sufficiently late times, beyond the
resolved power-law regime, each finite pole
sum ultimately becomes dominated by its
smallest decay rate and approaches
exponential decay.}
\label{fig:lr-time}
\end{figure*}

We now compare the timelike--null transition in
the Smooth6 and LR spectral measures.
For both reconstructions, the source remains at
$z'=0.9$, and each finite-radius pole mass is
multiplied by $e^{-i\omega_k x(r)}=e^{-\sigma_{k,N}x(r)}$
before forming the radiation-normalized density
and its local slope, as in
Eq.~\eqref{eq:lr-finite-radiation-mass}.

Figure~\ref{fig:lr-transition} compares the two
reconstructions over $r=2$ to $r=128000$ for
$\ell=0,\ldots,6$ at $N=500$ and $\sigma=0.01$.
The Smooth6 and LR curves closely agree over
the displayed radial range.
The separate LR direct-null values use the
Wronskian-normalized amplitude in
Eq.~\eqref{eq:lr-null-amplitude}, through
Eq.~\eqref{eq:lr-null-mass}, without extrapolating
finite-radius data.
These local slopes $p_{\rm eff}^{\mathcal I^+}(0.01)$
can differ from $\ell+1$ because finite-frequency
corrections remain, as shown in Fig.~\ref{fig:lr-N}.
Dotted connectors compare these limits with the
largest finite-radius results without implying
radial extrapolation.

The two methods treat the spatial dependence differently.
In LR, the amplitudes extracted from the eigenpairs
remain fixed as the observer moves, so the radial
trend follows the prescribed factor
$e^{-\sigma x}f_{\rm in}$.
This radial trend alone therefore does not
independently test the spatial information in
the discrete eigenfunctions.
Smooth6 retains the original right eigenfunctions
and filters only the source-side coefficients,
without introducing continuum boundary solutions.
Their agreement provides evidence
that the original eigenpairs encode the physical
radial transition of the spectral measure.
This slope comparison complements the preceding
complex-density tests.

Figure~\ref{fig:lr-nullerror} examines
the LR complex-density difference between
finite-radius radiation and direct null infinity.
At each pole frequency, the common spectral weight
cancels, isolating the radial behavior of $f_{\rm in}$.
At fixed $\sigma>0$, the large-radius expansion gives
\begin{equation}
\frac{e^{-\sigma x(r)}f_{\rm in}(r,-i\sigma)}
     {A_g^{\rm in}(\sigma)}
=1-\frac{\ell(\ell+1)}{2\sigma r}
+O(r^{-2}),
\end{equation}
up to exponentially suppressed contributions.
For $\ell>0$, the leading difference scales as
$1/(\sigma r)$ with coefficient $\ell(\ell+1)/2$.
For $\ell=6$, $\sigma=0.01$, and $r=128000$,
the predicted $1.641\%$ is close to the numerical
$1.627\%$.
The behavior at both frequencies shows why lower
frequencies and higher multipoles require larger
observation radii to approach null infinity.

The distinct late-time decay rates at fixed radius
and null infinity were analyzed and confirmed
numerically by Gundlach, Price, and
Pullin~\cite{Gundlach1994}.
Using hyperboloidal evolution on Schwarzschild,
Zengino\u{g}lu demonstrated the observer-dependent
transition of local tail decay
rates~\cite{Zenginoglu2008}.
Zengino\u{g}lu and Tiglio subsequently studied
observer-dependent scalar tails on Kerr spacetime,
using angular pseudospectral collocation and
radial finite differences~\cite{ZenginogluTiglio2009}.
Rigorous late-time asymptotics at finite radius
and null infinity were established in
Refs.~\cite{Angelopoulos2018,Hintz2022}.

The present work complements these studies by
examining the transition directly through the
frequency-domain spectral measure.
Agreement between Smooth6 and LR connects the
observed radial transition to information contained
in the original pseudospectral eigenpairs,
while the LR complex-density comparison quantifies
the approach to the independently normalized
null-infinity limit.

\section{Time-domain Green-function tests and cutoff dependence}
\label{sec:green}

The preceding sections establish the recovery of
the continuum spectral density and its asymptotic
scaling. We now turn to the time domain and test
whether the spectral masses obtained from the
boundary-informed (LR) reconstruction collectively
reproduce the corresponding branch-cut Green function.
These tests focus on its temporal behavior,
frequency-cutoff dependence, and absolute complex
normalization.

\subsection{Finite-cutoff pole sums and temporal powers}

\begin{figure*}[tp]
\centering
\includegraphics[width=1.0\textwidth]{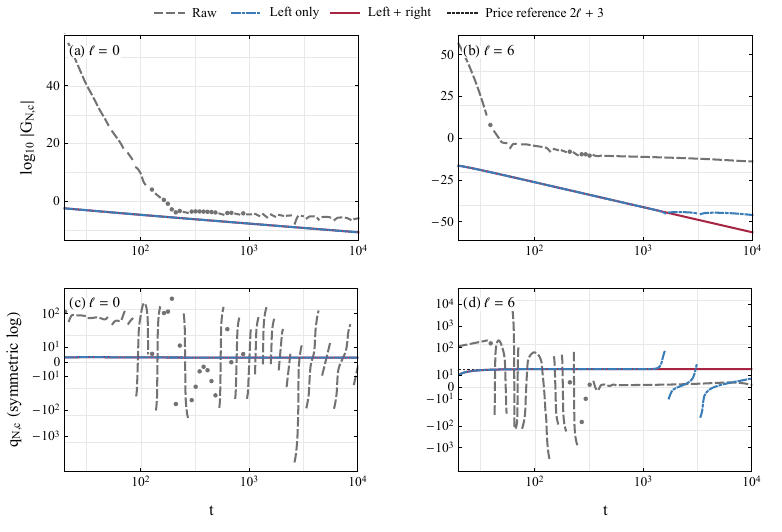}
\caption{Price-law time-domain comparison of the raw,
left-only, and LR reconstructions at $N=500$, $c=6$,
$z=0.2$, and $z'=0.9$.
Top: the absolute Green-function magnitude, without renormalization.
Bottom: the temporal logarithmic derivative $q$, with a symmetric
logarithmic vertical scale that retains large and negative raw
values. Dotted lines mark the fixed-radius reference $2\ell+3$.
Phase reversals between sampled times interrupt the curves;
interpolation never bridges a detected sign-changing zero.
All three sums contain only the computed branch band.}
\label{fig:lr-raw-time}
\end{figure*}

The discrete pole-sum representation was introduced
in Eq.~\eqref{eq:GB}. We now apply it to the
LR-reconstructed spectral masses of
Eq.~\eqref{eq:lr-main-mass}, retaining the original
pole frequencies and complex amplitudes:
\begin{equation}
 G^{\rm LR}_{N,c}(t)
 =\sum_{0<\sigma_{k,N}<c}
 e^{-\sigma_{k,N}t}\RR^{\rm LR}_{k,N}.
 \label{eq:lr-green-sums}
\end{equation}
This gives the fixed-radius branch contribution
over the retained frequency band.
At null infinity, the corresponding radiation
Green function uses the direct-null masses
$\RR^{\mathcal I^+}_{k,N}$ from
Eq.~\eqref{eq:lr-null-mass} and retarded time
$u$ in place of $t$.
No initial waveform or fitted overall amplitude
is introduced. We vary the upper cutoff $c$
to examine its effect on the temporal behavior
and convergence of these sums.

For either observation regime, let $\tau=t$
at fixed radius or $\tau=u$ at null infinity,
with $\RR_{k,N}$ denoting the corresponding
spectral mass. We define the temporal decay
power of a nonzero sum by
\begin{equation}
 q_{N,c}(\tau)=\operatorname{Re}
 \frac{\displaystyle
 \sum_{0<\sigma_{k,N}<c}
 \sigma_{k,N}\tau\,e^{-\sigma_{k,N}\tau}
 \RR_{k,N}}
 {\displaystyle
 \sum_{0<\sigma_{k,N}<c}
 e^{-\sigma_{k,N}\tau}\RR_{k,N}}.
 \label{eq:lr-time-power}
\end{equation}
Equivalently,
$q_{N,c}=-d\log|G_{N,c}|/d\log\tau$.

While the spectral slope $p_{\rm eff}(\sigma)$
characterizes the local frequency dependence
of the density, the temporal power $q_{N,c}(\tau)$
depends on the collective contribution of
the retained poles.
For a continuum density $\rho(\sigma)=A\sigma^p$
with $p>-1$, integration over the full positive
frequency axis gives $G(\tau)\propto\tau^{-(p+1)}$
and hence $q=p+1$.
At finite times, the Laplace weight
$e^{-\sigma\tau}$ suppresses high frequencies,
but contributions arise from a range of
frequencies determined by both the spectral
density and the observation time.
Finite-frequency corrections, the cutoff, and
cancellations among complex spectral contributions
can therefore modify the temporal power.
Consequently, $q_{N,c}(\tau)-1$ need not coincide
with the local spectral slope
$p_{\rm eff}(1/\tau)$.

Figure~\ref{fig:lr-time} compares the
fixed-radius (solid) and direct-null (dashed)
Green-function sums for $\ell=0,6$ at $c=6$.
The upper panels show their absolute magnitudes,
while the lower panels show the corresponding
temporal decay powers. Without any amplitude
rescaling, the LR sums reproduce intervals
consistent with the predicted Price-law powers:
$q=3$ and $2$ for $\ell=0$, and $q=15$ and $8$
for $\ell=6$, at fixed radius and null infinity,
respectively.

For both multipoles, the temporal powers approach
the predicted values over a resolved time interval,
but eventually depart from their plateaus.
At lower resolutions, the deviations include
oscillations and sharp variations, followed in
some cases by a steadily increasing temporal power.
As $N$ increases, these deviations shift toward
later times, extending the interval over which
the expected Price-law behavior is reproduced.
This trend is visible for both $\ell=0$ and $6$,
although the departures are more pronounced
for the higher multipole.

\begin{figure*}[tp]
\centering
\includegraphics[width=0.97\textwidth]{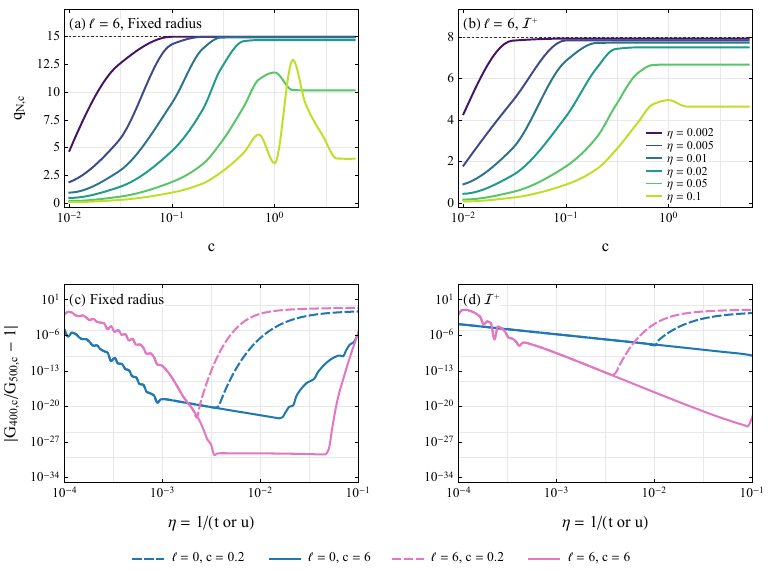}
\caption{Cutoff dependence of the reconstructed
Green-function sums.
The columns show $z=0.2$ (left) and direct-null
results (right), both at $z'=0.9$.
Top: temporal decay powers $q_{N,c}$ versus
the upper cutoff $c$ for $\ell=6$ and $N=500$
at six inverse times $\eta=1/t$ or $1/u$.
Horizontal dotted lines mark the predicted
Price-law powers $q=15$ and $8$.
Bottom: relative complex differences
$|G_{400,c}/G_{500,c}-1|$ versus $\eta$
for $\ell=0,6$, comparing $c=0.2$ (dashed)
and $c=6$ (solid).
Increasing the cutoff improves agreement
between the two resolutions and allows
the temporal powers to approach their
expected late-time values.
The comparison highlights the importance
of sufficient frequency coverage for
reconstructing the time-domain Green function.}
\label{fig:lr-cutoff}
\end{figure*}

The late-time increase is consistent with the
finite discrete representation of the branch cut.
At fixed $N$, the pole with the smallest positive
decay rate, $\sigma_{\min,N}$, eventually dominates
the sum because all other contributions decay
more rapidly. In this limit,
\begin{equation}
 G_{N,c}(\tau)
 \sim \RR_{\min,N}
 e^{-\sigma_{\min,N}\tau},
 \qquad
 q_{N,c}(\tau)\sim\sigma_{\min,N}\tau.
\end{equation}
Thus, the temporal power grows linearly with
time rather than approaching a constant.
The rising segments following the oscillations,
particularly for lower resolutions in
Fig.~\ref{fig:lr-time}(d), are consistent
with this single-pole behavior.
For example, at $\ell=6$ and $\tau=10^4$,
the predicted values are approximately
$q=10.59$ and $2.65$ for $N=100$ and $200$,
respectively, in agreement with the
corresponding late-time trends.

The time at which the curves depart from
the Price-law plateau is not determined
by $1/\sigma_{\min,N}$ alone.
It also depends on the relative complex
spectral masses and the separations between
neighboring poles. Cancellations among their
contributions can produce oscillations and
rapid changes in the logarithmic derivative
before the slowest-decaying pole becomes dominant.

As shown in Table~\ref{tab:lr-coverage},
the smallest positive pole frequencies decrease
with increasing $N$, extending the discrete
representation toward lower frequencies.
For $N=500$, the inverse decay scales
$1/\sigma_{\min,N}$ are approximately
$6.44\times10^4$ and $2.36\times10^4$
for $\ell=0$ and $6$, respectively,
both beyond the plotted time range.
These scales characterize the slowest-decaying
contributions but do not determine when the
Price-law plateaus end. The extension toward
lower frequencies is consistent with the
observed shift of late-time deviations to
later times as $N$ increases.

To examine the effect of the reconstruction
itself, we compare the raw, left-only, and LR
Green-function sums at fixed radius.
Figure~\ref{fig:lr-raw-time} shows the results
for $N=500$ and $c=6$, using the same original
pole frequencies without selecting an initial
waveform or fitting an overall amplitude.
The raw sums differ substantially from the
reconstructed results in absolute magnitude
and exhibit large, irregular variations in
their temporal decay powers.

For $\ell=0$, the left-only and LR sums
nearly coincide and reproduce the expected
temporal power $q=3$.
For $\ell=6$, the two reconstructions agree
at earlier times, but the left-only sum
develops significant late-time deviations
in both amplitude and temporal power.
In contrast, the LR sum maintains a stable
regime near the predicted value $q=15$.
This demonstrates the importance of the
additional right projection at higher multipoles,
consistent with the low-frequency spectral-slope
comparison in Fig.~\ref{fig:lr-ablation}.

The late-time deviations of the left-only sum
also reveal a limitation of correcting only
the source-side factor while leaving the
original right eigenfunction unchanged.
A similar structural limitation applies to
Smooth6, which regularizes the point-source
representation without correcting the right
factor. Consequently, recovering the expected
decay over a finite time interval does not
guarantee accurate behavior at arbitrarily
late times. Even for time evolution with
smooth initial data, residual errors in the
right factor may become important as the
dominant spectral contributions shift toward
lower frequencies. The present comparison
illustrates this potential limitation, rather
than establishing a corresponding late-time
breakdown for Smooth6.

At inverse time $\eta=0.0101206483$,
the raw and LR temporal powers are
$68.2878$ and $3.12755$ for $\ell=0$,
and $62.4578$ and $14.93604$ for
$\ell=6$, respectively, compared with
the theoretical values $3$ and $15$.
These are finite-time values rather
than strict late-time asymptotics.
At this time, the left-only reconstruction
yields nearly identical temporal powers
to LR, although their later-time behavior
differs for $\ell=6$.

Together, these comparisons demonstrate that
the LR reconstruction recovers the collective
time-domain behavior of the branch-cut spectral
measure, with the right-factor correction providing
a clear improvement at late times for higher
multipoles.

\begin{figure*}[tp]
\centering
\includegraphics[width=1.0\textwidth,height=0.48\textheight,keepaspectratio]{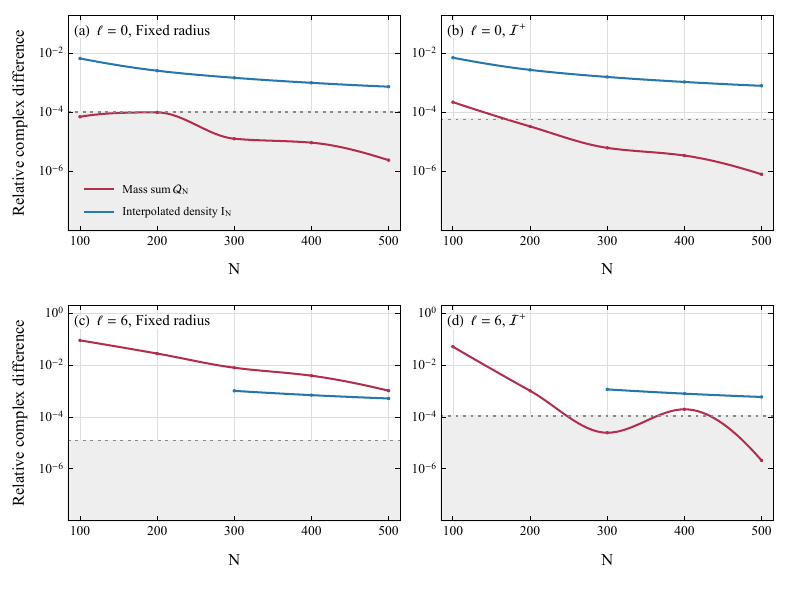}
\caption{Weighted pole sums $\mathcal Q_N$, interpolated-density
integrals $I_N$, and independent continuum estimates $C_{\rm cont}$
over $[0.004,0.08]$ at $\eta=0.01$ and $z'=0.9$,
for $z=0.2$ or $\mathcal I^+$.
Gray shading shows continuum sampling and interpolation
sensitivity, not a confidence interval.
Missing $\ell=6$, $N=100,200$ density integrals reflect
insufficient frequency coverage.}
\label{fig:lr-igreen}
\end{figure*}

\subsection{Resolution and frequency-cutoff dependence}

The local spectral slope and the time-domain
Green function respond differently to the upper
frequency cutoff. A local slope remains unchanged
once the neighboring poles required for its
evaluation are retained, whereas the Green-function
sum depends on the collective contributions of
all included spectral masses.

To quantify this dependence, consider increasing
the cutoff from $c_1$ to $c_2$, with $c_2>c_1$,
both within the computed frequency range.
The difference between the two fixed-radius sums
is the contribution from the newly included poles:
\begin{align}
 \delta G_N(t)
 &=G_{N,c_2}(t)-G_{N,c_1}(t)
 \nonumber\\
 &=\sum_{c_1\leq\sigma_{k,N}<c_2}
 e^{-\sigma_{k,N}t}\RR^{\rm LR}_{k,N},
 \nonumber\\
 |\delta G_N(t)|
 &\leq e^{-c_1t}
 \sum_{c_1\leq\sigma_{k,N}<c_2}
 |\RR^{\rm LR}_{k,N}|.
 \label{eq:lr-computed-shell}
\end{align}
The same relation applies at null infinity
with the direct-null masses and retarded time $u$.
The bound shows that contributions from the
additional frequency interval are exponentially
suppressed at late times, although it does not
constrain frequencies beyond the computed range.

Figure~\ref{fig:lr-cutoff} illustrates how the
cutoff affects the reconstructed temporal powers
and their resolution dependence.
The upper panels show $q_{N,c}$ as a function
of $c$ for $\ell=6$ and $N=500$, at six
inverse times $\eta=1/t$ or $1/u$.
At sufficiently late times, increasing $c$
brings the temporal powers close to the
expected fixed-radius and null-infinity values
$q=15$ and $8$, respectively.
For example, at $\eta=0.01$, the fixed-radius
power increases from $13.9381$ at $c=0.2$
to $14.9378$ at $c=6$.
At earlier times, the cutoff-saturated values
can differ from the asymptotic Price-law powers,
reflecting finite-time contributions from a
broader frequency range.

The lower panels compare the complex
Green-function sums at $N=400$ and $500$
for $c=0.2$ and $6$.
Increasing the cutoff substantially improves
the agreement between the two resolutions
over the relevant time intervals.
For $\ell=6$ at fixed radius and
$\eta=0.0101206483$, the relative complex
difference decreases from $2.043\times10^{-2}$
at $c=0.2$ to below $10^{-25}$ at $c=6$.
Thus, a restricted frequency band can produce
an apparent resolution dependence even when
the local spectral slopes are already stable.

These results explain the choice of $c=6$
in the preceding time-domain comparisons.
This cutoff retains the full computed
frequency band and avoids the substantial
truncation effects observed at smaller cutoffs,
allowing the resolution dependence and the
effects of the LR reconstruction to be examined
on a common basis.

The required frequency range also depends
on time. At late times, high-frequency
contributions are exponentially suppressed,
whereas at earlier times they can remain
significant. Because the spectral masses
are complex, contributions from different
frequency intervals may reinforce or cancel
one another. The Green-function sum and its
temporal power therefore need not vary
monotonically with the cutoff.

\subsection{Integrated continuum comparison of
reconstructed pole masses}
\label{sec:interpolated-green}

We now compare the collective contribution of
the reconstructed pole masses with an independent
continuum branch-cut integral over
$0.004<\sigma<0.08$.
Unlike the preceding spectral-slope and temporal-power
comparisons, this directly examines the integrated
spectral measure in both amplitude and phase.
The continuum density is obtained from the
Wronskian coefficient $C_\ell(\sigma)$ in
Eq.~\eqref{eq:lr-continuum-coefficient}, using
Eqs.~\eqref{eq:lr-continuum-factorization}
and \eqref{eq:lr-continuum-null} for fixed radius
and null infinity, respectively.

We introduce a smooth frequency window
\begin{equation}
 w(\sigma)=
 \left[\frac{4(\sigma-a)(b-\sigma)}{(b-a)^2}\right]^4,
 \qquad a<\sigma<b,
 \label{eq:lr-compact-window}
\end{equation}
with $(a,b)=(0.004,0.08)$ and $w(\sigma)=0$
outside this interval.
For $\eta=1/t$ at fixed radius or $\eta=1/u$
at null infinity, we compare
\begin{align}
 \mathcal Q_N(\eta)
 &=\sum_{a<\sigma_{k,N}<b}
 \RR_{k,N}w(\sigma_{k,N})
 e^{-\sigma_{k,N}/\eta},
 \nonumber\\
 I_N(\eta)
 &=\int_a^b \widetilde\rho_N(\sigma)
 w(\sigma)e^{-\sigma/\eta}\,\dd\sigma,
 \nonumber\\
 C_{\rm cont}(\eta)
 &=\int_a^b \widetilde\rho_{\rm cont}(\sigma)
 w(\sigma)e^{-\sigma/\eta}\,\dd\sigma.
 \label{eq:lr-interpolated-green}
\end{align}
Here $\RR_{k,N}$ denotes the corresponding
fixed-radius LR or direct-null spectral mass.
The direct sum $\mathcal Q_N$ requires no density
interpolation, whereas $I_N$ integrates the
interpolated reconstructed density.
The interpolation uses shape-preserving piecewise
cubics for the logarithmic amplitude and unwrapped
phase in $\log\sigma$.
The independent continuum reference
$\widetilde\rho_{\rm cont}$ is constructed from
33 Wronskian-based density samples.
All integrals are evaluated in $\log\sigma$
with the corresponding Jacobian, at
$\eta=0.005,0.01,0.02$.

Figure~\ref{fig:lr-igreen} shows the relative
complex differences of $\mathcal Q_N$ and $I_N$
from $C_{\rm cont}$ at $\eta=0.01$.
For $\ell=0$, the direct pole sums are closer
to the continuum reference than the interpolated
integrals across the displayed resolutions.
For $\ell=6$, the agreement generally improves
with increasing $N$, although the direct-sum
differences need not decrease monotonically.
The $N=100,200$ interpolated-density results
for $\ell=6$ are omitted because the available
density samples do not cover the full integration
interval.

Across the three inverse times, the relative
complex differences
$|\mathcal Q_N/C_{\rm cont}-1|$
at $N=500$ remain below $3.63\times10^{-3}$
in all twelve comparisons for $\ell=0,6$
at fixed radius and null infinity.
The largest difference occurs for $\ell=6$
at fixed radius and $\eta=0.02$.

The interpolated-density integrals provide a
complementary comparison.
Their maximum relative differences
$|I_N/C_{\rm cont}-1|$ over the three inverse
times decrease with increasing resolution,
reaching at most $9.84\times10^{-4}$ at $N=500$.
At this resolution, the relative difference
$|I_N/\mathcal Q_N-1|$ ranges from
$5.51\times10^{-4}$ to $4.12\times10^{-3}$.
The two representations therefore agree closely,
but interpolation does not systematically
improve agreement with the continuum reference.

The stability of $C_{\rm cont}$ is confirmed
by varying its frequency sampling and
interpolation method, with relative differences
below $1.19\times10^{-4}$.
The shaded regions in Fig.~\ref{fig:lr-igreen}
indicate the corresponding numerical sensitivity.
These comparisons establish the stability of
the independent continuum reference used to
evaluate the reconstructed spectral masses.

Together, these comparisons demonstrate that
the LR-reconstructed pole masses reproduce
the integrated continuum branch-cut contribution
in both amplitude and phase at fixed radius
and null infinity over the tested frequency
and time intervals.
Importantly, the direct pole sums achieve this
agreement without interpolating the discrete
spectral density, fitting an overall amplitude,
or introducing an initial waveform.
The results therefore establish consistency
not only at the level of local spectral densities
and Price-law exponents, but also in the
collective contribution of the discrete spectral
masses to the physical branch-cut Green function.

\section{Discussion and conclusions}
\label{sec:discussion}

Our results highlight three connected aspects of
pseudospectral branch-cut reconstruction.
\emph{Spectral information}: the original discrete
pole frequencies and biorthogonal residues contain
information about the frequency dependence and
complex spectral weights of the continuum branch cut.
\emph{Eigenfunction structure}: finite-resolution effects
obscure this information through endpoint leakage in
the point-source representation, off-grid ODE residuals,
and additional homogeneous components in the interior
fit of the numerical field.
\emph{Physical reconstruction}: coefficient-space
regularization suppresses endpoint leakage, while
boundary-informed reconstruction uses physical boundary
solutions to recover the required spatial structure.
Both approaches extract spectral amplitudes from the
original eigenpairs and recover complex spectral
densities consistent with independent continuum
calculations over their respective resolved bands.

The two approaches provide complementary evidence for
this picture. The coefficient-space regularization,
implemented here as the Smooth6 filter, acts directly
on the finite point-source coefficients without
constructing continuum boundary solutions.
It suppresses endpoint leakage and substantially
reduces the continuous left-factor residual while
leaving the right factor unchanged.
For $\ell=6$ at $N=500$, it recovers the expected
fixed-radius Price-law power over
$0.015\lesssim\sigma\lesssim0.08$, with complex
spectral densities consistent with the independently
normalized continuum result at selected frequencies.
Its extension to lower frequencies remains limited
by the phase-consistency and continuum density checks.

The boundary-informed approach, implemented here
as the left--right (LR) reconstruction, uses the
rank-one structure of the continuum cut kernel,
proportional to $f_{\rm in}(x)f_{\rm in}(x')$,
to reconstruct both spatial factors of the
discrete residues.
The corresponding amplitudes are extracted from the
original eigenvectors through weighted integrals,
rather than supplied by the continuum discontinuity.
For the left factor, different projections yield
nearly identical amplitudes despite strong pointwise
oscillations of the raw field.
Equation~\eqref{eq:lr-appendix-left-identity}
helps explain this agreement through the common
normalization of the projection kernels and the
discrete left-null relation.
The remaining differences arise from polynomial
approximation and quadrature errors, whose effects
also depend on the conditioning of the amplitude
extraction.
For the right factor, the mixed basis
$\{f_{\rm in},\widetilde g_d\}$ separates the additional
decaying direction
$\widetilde g_d=f_{\rm out}-\gamma f_{\rm in}$
from the physical solution.
Removing the additional fitted component preserves
the growing amplitude of the fit and the physical
decaying content of $f_{\rm in}$.
The continuous-residual analysis further explains
why this choice reduces the sensitivity of the retained
local amplitude to off-grid errors in the relevant
asymptotic regimes.

The two approaches are applied independently to
the same original eigenpairs rather than sequentially.
Both retain the original pole frequencies and
biorthogonal eigenpair normalization.
Neither requires initial data, a fitted
Price-law exponent, or an input continuum cut amplitude.
The boundary-informed reconstruction extends the
validated low-frequency range and enables the
direct-null and Green-function tests presented
above.

Besson and Jaramillo demonstrated the successful
``blind'' application of Keldysh expansions to the
discrete eigenvalues approximating the Schwarzschild
branch cut, recovering Price-law tails for prescribed
initial data~\cite{Besson2025}.
Although the finite-dimensional expansion represents
the discretized evolution, the relation between its
individual cut residues and the physical continuum
measure requires further examination.
Our results address this connection by identifying
finite-resolution effects in the eigenfunctions and
recovering the complex spectral weights from the
original eigenpairs.
Independent continuum comparisons validate their
absolute normalization and phase, beyond the
reproduction of a temporal decay exponent.

The success of direct cut-mode summation need not
require accurate pointwise reconstruction of every
individual residue.
Integration against smooth initial data may suppress
oscillatory spatial errors, while exponential
time-domain weights reduce contributions from larger
decay rates at late times.
These effects offer a possible explanation for the
recovery of Price-law tails despite inaccuracies in
individual eigenfunctions.
Our reconstruction instead resolves the underlying
spectral density before integration against initial data.

The numerical results provide complementary tests
of the reconstructed spectral measure.
For $\ell=0,6$, increasing the resolution from
$N=100$ to $500$ reveals a common frequency-dependent
behavior of $p_{\rm eff}(\sigma)$ over the resolved
bands, consistent with finite-frequency corrections
to the leading Price-law powers.
At $N=500$, the spectral slopes reproduce the expected
fixed-radius and null-infinity scaling across
$\ell=0,\ldots,6$.
More importantly, the reconstructed complex densities
agree with independent continuum calculations in both
amplitude and phase.
Direct summation of the pole masses obtained from
the boundary-informed reconstruction, without density
interpolation, also reproduces the corresponding
continuum branch-cut contribution over the tested
frequency interval.
The cutoff tests establish the stability of local
spectral slopes and time-domain sums over the reported
ranges, showing that an insufficient upper cutoff
can obscure convergence with spectral resolution.
These results validate the scaling, normalization,
and collective contribution of the reconstructed
spectral weights within the resolved frequency bands.

Radiation-field normalization extends the
boundary-informed reconstruction to null infinity
using the same spectral masses. At finite radii,
coefficient-space filtering yields the same transition
while retaining the original right eigenfunctions,
thereby testing their radial dependence.
The null limit holds cut frequency and source position
fixed without interchanging large-radius and
low-frequency limits. Both Price laws are thus
examined within a common reconstruction framework.

Although Schwarzschild provides our reference case,
both reconstruction approaches offer practical routes
to studying black-hole tails in other backgrounds
and theories of gravity.
Coefficient-space regularization can be adapted to
compatible pseudospectral discretizations without
constructing boundary solutions, while boundary-informed
reconstruction uses solutions obtainable through
numerical continuation rather than closed-form
expressions.
The underlying residue formulation and weighted projections
can be extended to suitable radial perturbation equations,
with appropriate field transformations, source
normalizations, and boundary conditions.
The resulting tail powers depend on the asymptotic
behavior of the radial potential~\cite{Ching1995}.

Future work includes extending the reconstruction
over the full branch-cut frequency range and
further studying its convergence, particularly
at low frequencies and large observation radii.
More broadly, our results demonstrate that
pseudospectral eigenpairs contain recoverable
information about the physically normalized
continuum branch-cut measure, even when
finite-resolution effects distort their spatial
structure.
Coefficient-space regularization and boundary-informed
reconstruction provide complementary frameworks for
extracting this information and studying black-hole
tails directly through their underlying spectral measure.
\vspace{6pt}

\begin{acknowledgments}
This work was supported by the National Research Foundation of Korea
(NRF), funded by the Ministry of Science and ICT (MSIT) of the
Republic of Korea (Grant Nos. RS-2025-00556091, RS-2025-00564350,
and RS-2026-25572374).
We thank the Asia Pacific Center for Theoretical Physics (APCTP),
Pohang, Republic of Korea, for its hospitality during
Programs APCTP-2026-T01 and APCTP-2026-S09,
from which this work greatly benefited.
\end{acknowledgments}

\end{document}